\documentclass[11pt,a4paper]{article}
\usepackage[a4paper,left=24mm,right=24mm,top=23mm,bottom=24mm]{geometry}
\usepackage[T1]{fontenc}
\usepackage{lmodern}
\usepackage[numbers,sort&compress]{natbib}

\usepackage[font=small,labelfont=bf]{caption}
\usepackage[section]{placeins}
\newcommand{\PaperTitle}{Kinetic relaxation and stationary transport in lattice Boltzmann models of stiff Darcy--Brinkman flow}
\newcommand{\PaperAuthor}{Soufiene Bettaibi}
\newcommand{\PaperAffiliation}{Renewable Energy and Advanced Materials Laboratory (LERMA),\\
International University of Rabat (UIR), Rocade Rabat-Sal\'e, 11100 Sala Al Jadida, Morocco}
\newcommand{\PaperHeader}[1]{%
\begin{center}
{\LARGE\bfseries #1\par}
\vspace{1em}
{\large \PaperAuthor\par}\vspace{0.4em}
{\small\itshape \PaperAffiliation\par}
\end{center}}

\usepackage{amsmath,amssymb,amsthm,bm,booktabs,graphicx}
\usepackage{microtype}
\usepackage{tikz}
\usetikzlibrary{arrows.meta,positioning,fit,calc,patterns}
\usepackage{algorithm}
\usepackage[noend]{algpseudocode}
\newtheorem{theorem}{Theorem}[section]
\newtheorem{proposition}[theorem]{Proposition}
\newtheorem{lemma}[theorem]{Lemma}
\newtheorem{corollary}[theorem]{Corollary}
\theoremstyle{definition}
\newtheorem{definition}[theorem]{Definition}
\newtheorem{assumption}[theorem]{Assumption}
\newtheorem{requirement}{Requirement}

\newtheorem{observation}[theorem]{Numerical observation}
\newtheorem{conjecture}[theorem]{Conjecture}
\theoremstyle{remark}
\newtheorem{remark}[theorem]{Remark}

\newcommand{\Hz}{\mathcal H}                 % H(z) = (z/2) coth(z/2)
\newcommand{\Th}{\Theta}                     % Theta(x) = (1+x)/(1-x)
\newcommand{\cs}{c_s^2}
\newcommand{\nuB}{\nu_{\mathrm B}}
\newcommand{\seff}{s_{\mathrm{eff}}}
\newcommand{\tL}{t_\Lambda}
\newcommand{\sref}{s_{\mathrm{ref}}}
\newcommand{\rkin}{\rho_{\mathrm{kin}}}
\newcommand{\Res}{\mathcal R}                % odd residual of the correction
\newcommand{\Ad}{\mathfrak A}                % admissible class of Section 3

\newcommand{\CoSR}{CoSR-LBM}

\newcommand{\expGuoPp}{expGuo-P$^{+}$}       % comparator of Section 8
\newcommand{\qstar}{q_\star}
\newcommand{\dd}{\mathrm d}
\newcommand{\ii}{\mathrm i}
\DeclareMathOperator{\tr}{tr}
\DeclareMathOperator{\diag}{diag}

\usepackage{xr-hyper}
\usepackage[hidelinks,unicode]{hyperref}
\hypersetup{pdfauthor={Soufiene Bettaibi},pdftitle={\PaperTitle}}
\newcommand{\SuppBlock}[2]{#2}

\newcommand{\InComplete}[1]{}
\newcommand{\AppRefLit}[1]{Section~#1 of the Supplemental Material}

\newcommand{\MatchObs}{\ref{obs:matching-main}}
\newcommand{\InSupplement}[1]{}
\begin{document}
% APS bibliography control entry. It sets the title style and has no citation number.
\makeatletter
\immediate\write\@auxout{\string\citation{PREtitles}}
\makeatother
\PaperHeader{\PaperTitle}
\begin{center}
\small Correspondence$\,\cdot\,$\href{mailto:soufiene.bettaibi@uir.ac.ma}{soufiene.bettaibi@uir.ac.ma}
\quad\href{mailto:Bettaibisoufiene@gmail.com}{Bettaibisoufiene@gmail.com}
\end{center}
\begin{abstract}
Under strong Darcy drag, lattice Boltzmann schemes can predict nearly
identical steady fluxes yet differ markedly in their relaxation after
start-up. We trace this difference to momentum and deviatoric stress
relaxation. For local, single-population D2Q9 collisions in a class with the
correct homogeneous Darcy response, we derive a sharp lower bound on the
largest modulus of these relaxation factors. At fixed isotropic stationary
Brinkman viscosity, the bound approaches unity as the dimensionless drag
stiffness $z$ increases. Consequently, the kinetic spectral radius tends to
one for every spectrally stable family in this class. Our co-streamed stress
relaxation method (CoSR-LBM) uses a second population to transport stress
information while preserving long-wavelength Darcy pressure mobility and
stationary Brinkman viscosity. For sufficiently large $z$ on the stiff
branch, the linearized two-step propagator restricted to the kinetic
subspace has norm $O(z^{-1})$ uniformly in wave number. In a force-driven,
16-layer channel at $z=300$, the flux stays within $0.1\%$ of its discrete
steady value from step 2 for CoSR-LBM, step 70 for viscosity-corrected
exponential forcing (expGuo-P$^{+}$), and step 278 for trapezoidal forcing
(TRT--Guo). All three steady fluxes exceed the continuum prediction by
approximately $0.22\%$. The comparison counts time steps. CoSR-LBM requires
more computing time per step in our implementation. Slow density relaxation
and unresolved moving-wall layers limit the gains in other flows.
\end{abstract}

\section{Introduction}
\label{sec:introduction}

The Darcy relaxation time $K/\nu$ in a porous medium of permeability $K$ and
kinematic viscosity $\nu$ can be much shorter than the time scales resolved
by a simulation. A time step $\Delta t$ that resolves the imposed driving
may therefore give a large dimensionless drag stiffness $z=\nu\Delta t/K$.
When a body force is switched on, a numerical scheme may reproduce the
steady discharge accurately and still sustain oscillations in the mass
transferred across a section. How much of this persistence is determined by
the momentum update, and how much by the stresses that set the stationary
Brinkman viscosity?

A previous study~\cite{Bettaibi2026expGuoP} related staggered momentum
damping to Darcy pressure mobility in two-relaxation-time (TRT) lattice
Boltzmann schemes. Here we allow the momentum relaxation factor to vary and
examine the response to stationary transverse forcing in arbitrary
directions. Requiring this response to yield an isotropic Brinkman viscosity
constrains the simultaneous relaxation of momentum and deviatoric stress
even at zero wave number. This constraint persists when the equilibrium
pressure coefficient is free to enforce the desired Darcy pressure mobility.
We derive its sharp bound for a specified class of single-population
collisions and use it to design a two-population method.

Stationary analyses of porous lattice Boltzmann schemes give exact
discrete recurrences, apparent viscosities and wall and interface
corrections~\cite{Ginzburg2008Brinkman,dHumieresGinzburg2009,GinzburgSilvaTalon2015,SilvaTalonGinzburg2017}.
Force-moment and time-splitting analyses
\cite{PostmaSilva2020,SuzukiInamuroYoshino2020,LiLiDuanShan2024,Dellar2013,Schiller2014}
and more recent volume-averaged formulations
\cite{LiuZhangMinWu2025,GusevKarlin2026} address complementary
consistency questions. Stiff drag also occurs in volume penalisation
\cite{CuiWangYaoLiuYu2022,KouEtAl2022,KouFerrer2023}.

Multiple-relaxation-time and regularised collisions offer control over
non-conserved moments~\cite{LallemandLuo2000,dHumieres2002MRT,LattChopard2006,Coreixas2017Recursive,CoreixasChopardLatt2019,WissocqCoreixasBoussuge2020,YuEtAl2025TRTRLB,YuEtAl2026PTRT}.
Rest populations and separate stress distributions have also been
used to represent viscoelastic effects
\cite{Giraud1997,Giraud1998,Dellar2014,Malaspinas2010}.
Here, the additional population carries the stress coupling through
streaming so that the stationary response and the kinetic eigenvalues
can be prescribed separately.

We distinguish two measurements of relaxation. The first is the time
needed for the mass flux in a channel to settle after an abrupt start
(Table~\ref{tab:V1}). The second isolates kinetic decay by removing
the density group from a prescribed perturbation
(Table~\ref{tab:V4a}). The distinction matters because pressure can
diffuse slowly even when kinetic perturbations decay rapidly.

The analysis gives three results.
\begin{enumerate}
\item In the admissible class $\Ad$ of local, single-population D2Q9
 collisions, the homogeneous Darcy response and isotropic stationary
 viscosity impose a minimax bound on the momentum and stress factors. For spectrally stable
 families, the kinetic spectral radius tends to one as $z$ grows
 (Theorem~\ref{thm:minimax}). The Supplemental Material~\cite{SupplementCoSR} gives a
 related bound for a reduced family with immobile auxiliary variables
 (Theorem~S1.3).
\item The inverse-designed co-streamed stress relaxation scheme
 (\CoSR{}) preserves the prescribed long-wave pressure mobility and
 isotropic stationary viscosity under the non-degeneracy conditions
 of Proposition~\ref{prop:bulk}. Its wall matching determines the
 parameters on locally unique branches at small and large stiffness.
\item On the stiff branch, the limiting kinetic symbol is nilpotent of
 order two. For sufficiently large $z$, the linearized symbol satisfies a uniform two-step
 damping bound of order $z^{-1}$ (Theorem~\ref{thm:damping}), and its
 kinetic spectral radius has order $z^{-1/2}$ for \CoSR{} v1.0
 (Corollary~\ref{cor:optimal}). The proof separates the kinetic
 subspace from the density branch.
\end{enumerate}

Section~\ref{sec:framework} defines the three requirements and
Section~\ref{sec:obstruction} proves the minimax bound.
Sections~\ref{sec:cosr} and~\ref{sec:macro} give the construction and
its macroscopic consistency. Section~\ref{sec:wall} determines the
wall parameters, which supply the stiff-branch asymptotics used in
Section~\ref{sec:spectral}. Section~\ref{sec:validation} tests the
stationary flow, the kinetic decay and the nonlinear response.
Section~\ref{sec:discussion} discusses the
limits and implications. Appendices~\ref{app:transverse}--\ref{app:matching}
give the angular response, the wall reduction and the regularity
arguments used in the construction.

% =====================================================================
\section{Mathematical framework and consistency requirements}
\label{sec:framework}
% =====================================================================

We distinguish three properties of a collision operator. Its homogeneous
forced equilibrium sets the response to a constant body force. Its
long-wavelength density and shear responses set the pressure mobility
and the stationary viscosity. Its kinetic spectrum determines which
other perturbations can persist after a change in forcing.

% ---------------------------------------------------------------------
\subsection{Governing equations and drag stiffness}
\label{subsec:governing}
% ---------------------------------------------------------------------

We consider the weakly compressible Darcy--Brinkman model
\begin{equation}
 \begin{aligned}
 \partial_t\rho+\nabla\!\cdot(\rho\bm u)&=0,\\
 \partial_t(\rho\bm u)+\nabla\!\cdot(\rho\bm u\otimes\bm u)
 &=-\nabla p+\nabla\!\cdot\!\bigl[\rho\nuB(\nabla\bm u+\nabla\bm u^{\mathsf T})\bigr]
 -\frac{\nu}{K}\rho\bm u+\rho\bm g_{\rm ext},
 \end{aligned}
 \label{eq:brinkman}
\end{equation}
with $p=\cs\rho$, permeability $K$, fluid viscosity $\nu$, Brinkman
(effective) viscosity $\nuB$ and external acceleration $\bm g_{\rm ext}$.
In the incompressible limit, $\nabla\!\cdot\bm u=0$ and
Eq.~\eqref{eq:brinkman} reduces to the unsteady Brinkman--Navier--Stokes
equations. We work in lattice units $\Delta x=\Delta t=1$, with reference density
$\rho_0=1$, and denote by $\bm g=\rho\bm g_{\rm ext}$ the external force
density in lattice units; in the linearised setting about $\rho_0=1$ it
coincides with the external acceleration. The drag acts at the rate
\begin{equation}
 z=\frac{\nu\,\Delta t}{K}
 \label{eq:z}
\end{equation}
per time step. With $N$ lattice spacings over a reference length $L$ and
$\mathrm{Da}=K/L^2$, substitution of $L=N\Delta x$ gives
$z=\nu/(\mathrm{Da}\,N^2)$ in lattice units. Two scales matter here.
The drag is \emph{temporally stiff} when $z\gg1$, i.e.\ when it relaxes
the momentum within a fraction of a time step; it occurs in
low-permeability layers resolved on hydrodynamic grids, for example
$z=40$ for $\nuB=\nu=0.1$, $N=50$ and $\mathrm{Da}=10^{-6}$. The
Brinkman layer, of thickness
\begin{equation}
 \delta=\sqrt{\nuB/z}
 \label{eq:brinkman-layer}
\end{equation}
in lattice spacings, is \emph{sub-grid} when $\delta\ll1$, i.e.\ when
$z\gg\nuB$, and \emph{resolved} when $\delta\gtrsim1$. At fixed $\nuB$
temporal stiffness implies a sub-grid layer, but not conversely: for
$\nuB=0.01$ and $z=0.1$ the layer is already $0.32$ cell thick while
the drag is not stiff. The spectral requirements below concern
$z\gg1$; the wall analysis concerns $\delta\lesssim1$. All statements below hold for a homogeneous
medium, i.e.\ for $z$ independent of position, unless stated otherwise.

% ---------------------------------------------------------------------
\subsection{D2Q9 lattice and moment representation}
\label{subsec:lattice}
% ---------------------------------------------------------------------

We use the standard D2Q9 lattice~\cite{Kruger2017}, with velocities
$\bm c_i=(c_{ix},c_{iy})$, $i=0,\dots,8$,
$c_{ix},c_{iy}\in\{-1,0,1\}$, weights $w_0=4/9$, $w_{1\ldots4}=1/9$,
$w_{5\ldots8}=1/36$, and $\cs=1/3$. For a population vector
$\bm f=(f_i)$ we use the raw moment basis
\begin{equation}
 \bm m=\mathsf M\bm f=
 \bigl(\rho,\;j_x,\;j_y,\;T,\;D,\;P_{xy},\;Q_x,\;Q_y,\;R\bigr)^{\mathsf T},
 \label{eq:moments}
\end{equation}
whose rows are, in this order, $1$, $c_{ix}$, $c_{iy}$,
$c_{ix}^2+c_{iy}^2$, $c_{ix}^2-c_{iy}^2$, $c_{ix}c_{iy}$,
$c_{ix}c_{iy}^2$, $c_{iy}c_{ix}^2$ and $c_{ix}^2c_{iy}^2$. Thus $T$ is the
trace and $(D,P_{xy})$ the deviatoric part of the second moment
$\bm\Pi=\sum_i\bm c_i\bm c_if_i$, $\bm Q=(Q_x,Q_y)$ collects the two
independent third moments that are not fixed by $\bm j$ (on D2Q9,
$c_{ix}^3=c_{ix}$), and $R$ is the fourth moment. The matrix $\mathsf M$
is invertible; populations are recovered as $\bm f=\mathsf M^{-1}\bm m$.
The moments $\rho,T,D,P_{xy},R$ are even and $\bm j,\bm Q$ are odd under
$\bm c_i\mapsto-\bm c_i$. The same basis and ordering are used in the
reference implementation (\AppRefLit{S9}).

Streaming on fluid--fluid links is $f_i(\bm x+\bm c_i,t+1)=f_i^\star(\bm x,t)$,
where the star denotes post-collision values. For a periodic homogeneous
medium and wavevector $\bm k$, one time step of a linear collision
$C$ followed by streaming is represented by the Fourier symbol
\begin{equation}
 G(\bm k)=S(\bm k)\,C,\qquad
 S(\bm k)=\diag\bigl(e^{-\ii\bm k\cdot\bm c_i}\bigr),
 \label{eq:symbol}
\end{equation}
written here for one population; for two co-streamed populations
(Section~\ref{sec:cosr}) the same $S(\bm k)$ acts on each of them. We
write $\bm k=k(\cos\phi,\sin\phi)$; the corners $(\pi,0)$ and $(\pi,\pi)$
of the Brillouin zone are referred to as Nyquist points.

% ---------------------------------------------------------------------
\subsection{Exact momentum relaxation and physical velocity}
\label{subsec:momentum}
% ---------------------------------------------------------------------

We define
\begin{equation}
 \begin{gathered}
 \Th(x)=\frac{1+x}{1-x},\qquad
 A(z)=e^{-z},\qquad
 B(z)=\frac{1-e^{-z}}{z},\\
 \Hz(z)=\frac z2\coth\frac z2=\frac z2\,\Th\bigl(A(z)\bigr),
 \end{gathered}
 \label{eq:ABH}
\end{equation}
with $B(0)=\Hz(0)=1$. The function $\Th$ is increasing from $(-1,1)$
onto $(0,\infty)$ and satisfies $\Th(-x)=1/\Th(x)$. All operators of this
work update the momentum of the physical population by
\begin{equation}
 \bm j^\star=A\,\bm j+B\,\bm g,\qquad
 \bm F=\bm j^\star-\bm j,\qquad
 \rho\bm U=\tfrac12(\bm j+\bm j^\star),
 \label{eq:momentum-update}
\end{equation}
where $\bm F$ is the total momentum exchange of the step (drag plus
force) and $\bm U$ is the physical velocity. For $A=e^{-z}$ this is the
exact solution over one step of $\dd\bm j/\dd t=-z\bm j+\bm g$; the
trapezoidal choice $A=R(z)=(1-z/2)/(1+z/2)$, $B=1/(1+z/2)$ of Guo et
al.~\cite{GuoZhengShi2002,GuoZhao2002} is recovered as a special case of
the same structure; the half-step momentum shift in~\eqref{eq:momentum-update}
admits the Strang-splitting interpretation of Dellar~\cite{Dellar2013}. The pressure observable is $p'=\cs\rho'$,
where $\rho'=\rho-\rho_0$. The coefficient $\cs$ in this observable
is fixed even when the equilibrium second moment varies with $z$.

\begin{lemma}[Exact drag identity]
\label{lem:drag-identity}
For $A=e^{-z}$, $B=(1-e^{-z})/z$ and any $\bm j$, $\bm g$,
\begin{equation}
 \bm g-z\rho\bm U=\Hz(z)\,\bm F .
 \label{eq:drag-identity}
\end{equation}
In particular the homogeneous forced fixed point is
$\bm j=\rho\bm U=\bm g/z$ exactly, for every $z>0$; in the linearised
setting, $\bm U=\bm g/z$.
\end{lemma}

\begin{proof}
From Eq.~\eqref{eq:momentum-update} and $zB=1-A$,
$\bm g-z\rho\bm U=\bm g-\tfrac z2[(1+A)\bm j+B\bm g]
=\tfrac{1+A}2(\bm g-z\bm j)$, while
$\Hz\bm F=\Hz[(A-1)\bm j+B\bm g]=\Hz\tfrac{1-A}z(\bm g-z\bm j)$.
The two prefactors coincide because $\Hz(1-A)/z=\tfrac12\coth(z/2)(1-e^{-z})=\tfrac12(1+e^{-z})$.
At the fixed point $\bm F=\bm 0$, hence $z\rho\bm U=\bm g$ and
$\bm j=\bm j^\star=\rho\bm U$.
\end{proof}

Equation~\eqref{eq:drag-identity} is the reason why the factor $\Hz$
appears in all the consistency conditions below: the momentum actually
exchanged during one step, $\bm F$, differs from the physical drag
balance $\bm g-z\rho\bm U$ by the factor $\Hz(z)$, which equals
$1+z^2/12+O(z^4)$ for small $z$ and grows like $z/2$ in the stiff
regime.

% ---------------------------------------------------------------------
\subsection{Stationary Darcy and Brinkman consistency}
\label{subsec:stationary-requirements}
% ---------------------------------------------------------------------

Let $C$ be a linear collision acting on one or several co-streamed
populations, of which only the physical one carries mass and momentum,
and let $G(\bm k)$ be its symbol~\eqref{eq:symbol}. Assume that
$G(\bm 0)$ has the simple eigenvalue $1$ associated with mass
conservation. Its analytic continuation $\lambda_\rho(\bm k)$ near
$\bm k=\bm 0$ is the \emph{density} (pressure) branch.

\begin{definition}[Long-wavelength observables]
\label{def:observables}
\leavevmode
\begin{enumerate}
\item The \emph{pressure mobility} $D_p$ is defined by
 $\lambda_\rho(\bm k)=1-D_pk^2+o(k^2)$.
\item For a unit vector $\bm p=(\cos\theta,\sin\theta)$ and the
 transverse wavevector $\bm k=k\bm n$, $\bm n\perp\bm p$, consider the
 stationary periodic solution forced by $\bm g(\bm x)=g\,\bm p\,
 e^{\ii\bm k\cdot\bm x}$, and its velocity component
 $U_p(k)=\bm p\cdot\bm U$. The \emph{stationary transverse shear
 coefficient} $\nu_{\rm stat}(\theta)$ is defined by
 \begin{equation}
  \frac{U_p(k)}{g}=\frac1{z+\nu_{\rm stat}(\theta)\,k^2}+O(k^4),
  \qquad k\to0 .
  \label{eq:nu-stat}
 \end{equation}
\end{enumerate}
\end{definition}

For the continuous model~\eqref{eq:brinkman} linearised about rest,
$D_p=\cs/z$ (Darcy pressure diffusion,
$\partial_t\rho'=(\cs/z)\nabla^2\rho'$, per unit time step) and
$\nu_{\rm stat}(\theta)=\nuB$ for every $\theta$. Definition~\ref{def:observables}(ii)
extends the axial response of Ref.~\cite{Bettaibi2026expGuoP}
to arbitrary orientations. This long-wavelength coefficient alone
does not determine the response at a finite wave number or the
flux near a wall~\cite{Ginzburg2008Brinkman,SilvaTalonGinzburg2017}.
The first two requirements are therefore:

\begin{requirement}[Darcy pressure mobility]
\label{req:Dp}
$D_p=\cs/z$ for every $z>0$.
\end{requirement}

\begin{requirement}[Isotropic stationary Brinkman viscosity]
\label{req:nu}
$\nu_{\rm stat}(\theta)=\nuB$ for every $\theta$ and every $z>0$.
\end{requirement}

The first requirement fixes the diffusion of a long-wavelength pressure
perturbation. The second fixes the leading shear correction to the
stationary Darcy response. For the single- and two-population operators
considered here, Lemma~\ref{lem:Dp} derives $D_p=(\eta/2)\Th(A)$ from
the momentum update and the isotropic equilibrium second moment
$\eta\rho'\bm I$. With $A=e^{-z}$,
Requirement~\ref{req:Dp} thus fixes
\begin{equation}
 \eta=\frac{\cs}{\Hz(z)} ,
 \label{eq:eta}
\end{equation}
which differs from the physical pressure coefficient $\cs$ whenever
$z>0$. Two further consistency properties are required but are not
design targets in the same sense: the stationary nonlinear (convective)
balance at finite $z$, which constrains the quadratic part of the
equilibrium and is treated in Section~\ref{sec:macro}, and the
hydrodynamic limit under diffusive scaling, also in
Section~\ref{sec:macro}.

\paragraph{Wall matching as a design constraint}
Requirements~\ref{req:Dp} and~\ref{req:nu} are bulk, long-wavelength
statements. Near a halfway bounce-back wall the stationary solution
also contains spatially decaying non-hydrodynamic modes, whose
amplitudes determine the transported wall flux. In the sub-grid regime,
none of the operators studied here, with halfway bounce-back closures,
reproduces both the integrated flux of the continuous Brinkman layer and
its nodal values (Section~\ref{sec:wall}); we do not claim this to be a
general impossibility.
We therefore impose, as an additional design constraint, that the
stationary flux deficit of a semi-infinite wall coincide with that of
the standard trapezoidal TRT scheme of Guo et al.\ with
$\Lambda=3/16$, for walls aligned with the lattice axes and with the
diagonals. This constraint is stated precisely in
Section~\ref{subsec:inverse-design} and solved in Section~\ref{sec:wall}.

% ---------------------------------------------------------------------
\subsection{Kinetic damping and spectral requirements}
\label{subsec:spectral-requirements}
% ---------------------------------------------------------------------

At $\bm k=\bm 0$ the eigenvalues of $G(\bm 0)=C$ other than the mass
eigenvalue $1$ are the decay factors of the non-conserved moments. In
the stiff regime the momentum itself is non-conserved: its factor is
$A(z)$, so that every mode except the density branch should
relax within a few steps if the time step is to resolve only the
physically slow dynamics. We formalise this as follows.

\begin{assumption}[Spectral separation of the density branch]
\label{ass:separation}
For the values of $z$ considered, there is $\gamma>0$ such that, for
every $\bm k$ in the Brillouin zone, the spectrum of $G(\bm k)$ splits
into a simple eigenvalue $\lambda_\rho(\bm k)$, continuous in $\bm k$,
and a remainder $\sigma_{\rm kin}(\bm k)$ with
$\operatorname{dist}\bigl(\lambda_\rho(\bm k),\sigma_{\rm kin}(\bm k)\bigr)\ge\gamma$.
\end{assumption}

Under Assumption~\ref{ass:separation} the Riesz projector onto
$\sigma_{\rm kin}(\bm k)$ depends smoothly on $\bm k$~\cite{Kato1995} and we define the
\emph{kinetic spectral radius}
\begin{equation}
 \rkin(z)=\sup_{\bm k}\;\max\bigl\{|\lambda|:\lambda\in\sigma_{\rm kin}(\bm k)\bigr\}.
 \label{eq:rho-kin}
\end{equation}

\begin{requirement}[Spectral stability and stiffness-robust kinetic damping]
\label{req:damping}
\leavevmode
\begin{enumerate}
\item[(a)] \emph{Spectral stability:} $\sup_{\bm k}\rho\bigl(G(\bm k)\bigr)\le1$
 for the parameters considered;
\item[(b)] \emph{Asymptotic kinetic damping:} $\rkin(z)\to0$ as $z\to\infty$.
\end{enumerate}
\end{requirement}

The two parts have a different status. Part~(b) is an asymptotic
statement that can be proven (Section~\ref{sec:spectral}); part~(a) is,
for the operators of this work, verified on sampled Brillouin zones
and parameter ranges, and no general proof of spectral stability is
claimed.

We exclude the density branch at every wave number. Its long-wave
part carries pressure diffusion. Its grid-scale part can persist even
when the kinetic subspace contracts rapidly, so we report it separately
in Section~\ref{sec:spectral}. Since the spectral radius alone does not
control transient amplification in a non-normal operator
\cite{Trefethen1997,TrefethenEmbree2005}, we also examine the norms of
$G(\bm k)^n$.

For trapezoidal forcing, the homogeneous momentum factor
$R(z)\to-1$ already rules out Requirement~\ref{req:damping}(b).
The exponential choice $A=e^{-z}$ suppresses that factor. To see
what happens to the stresses, Section~\ref{sec:obstruction} derives
the shear response without prescribing $A$. In particular, at
$\alpha=1/3$ the exponential, pressure-consistent TRT
scheme~\cite{Bettaibi2026expGuoP} with $\tau_+=1/2+3\nuB$ yields
$\nu_{\rm stat}=\Hz\nuB$. Choosing
$\tau_+=1/2+3\nuB/\Hz$ instead recovers $\nuB$, but then
$1-1/\tau_+\to-1$. We denote this viscosity-corrected comparator
by \expGuoPp{} and specify its full collision in
Section~\ref{subsec:complete}.

Table~\ref{tab:requirements} summarises the three requirements and the
wall constraint, together with the section where each is established
for the operator proposed here.

\begin{table}[t]
\centering
\small
\caption{Consistency requirements and their status for \CoSR{}.}
\label{tab:requirements}
\begin{tabular}{@{}llp{0.42\textwidth}l@{}}
\toprule
 & Statement & Status for \CoSR{} & Where\\
\midrule
\ref{req:Dp} & $D_p=\cs/z$ & proven for every $z$ at which the parameters satisfy the conditions of Prop.~\ref{prop:bulk} & Sec.~\ref{sec:macro}\\
\ref{req:nu} & $\nu_{\rm stat}(\theta)=\nuB$ & proven, every $\theta$, under the same conditions & Sec.~\ref{sec:macro}\\
\ref{req:damping}(a) & $\sup_{\bm k}\rho(G)\le1$ & verified numerically on sampled zones; no general proof & Sec.~\ref{sec:spectral}\\
\ref{req:damping}(b) & $\rkin(z)\to0$ & $\rkin\asymp z^{-1/2}$ proven for $z$ large on the stiff branch; Assumption~\ref{ass:separation} proven there (Thm.~\ref{thm:separation}) & Sec.~\ref{sec:spectral}\\
(W) & wall deficits of Guo/TRT & local branches proven; global branch supported numerically & Sec.~\ref{sec:wall}\\
\bottomrule
\end{tabular}
\end{table}

% =====================================================================
\section{Structural limitations of local collision operators}
\label{sec:obstruction}
% =====================================================================

The obstruction derived below already appears at $\bm k=\bm0$.
The earlier TRT analysis~\cite{Bettaibi2026expGuoP} concerned
wavenumber-independent corrections to an update with $A\to-1$.
Here the momentum factor may vary freely in $(-1,1)$. A constraint
on the response to stationary shear instead limits how rapidly
momentum and stress can both relax. This argument also covers
exponential momentum relaxation.

% ---------------------------------------------------------------------
\subsection{Admissible class of local collision operators}
\label{subsec:class}
% ---------------------------------------------------------------------

The class below contains the trapezoidal TRT schemes of Guo
type~\cite{GuoZhengShi2002,GinzburgVerhaegheDHumieres2008TRT}, the
exponential TRT collision and its viscosity-corrected variant
\expGuoPp{}, and the D2Q9 MRT
collisions~\cite{LallemandLuo2000} (see~\cite{dHumieres2002MRT} for the
general MRT framework) with an
exact-stationary Darcy update. Many collision models formulated in central
moments, cumulants or regularised form can be written as linear
collisions in a moment space~\cite{CoreixasChopardLatt2019}; linearised
about the rest state, they belong to $\Ad$ whenever they satisfy
(H1)--(H4). It is written for the linearised
collision about the rest state $\rho_0=1$, with $\rho'=\rho-1$.

\begin{definition}[Class $\Ad$]
\label{def:class-A}
A linear collision $C$ acting on one D2Q9 population, with force
$\bm g$, belongs to $\Ad$ if:
\begin{enumerate}
\item[(H1)] it is local and equivariant under the symmetry group $D_4$
 of the lattice, the force transforming as a vector;
\item[(H2)] it conserves mass, $\rho^\star=\rho$, and updates the
 momentum by $\bm j^\star=A\bm j+B\bm g$ with $A\in(-1,1)$ and
 $B=(1-A)/z$, so that the homogeneous forced fixed point is
 $\bm j=\bm g/z$ (exact stationary Darcy mobility);
\item[(H3)] its even equilibrium is linear in $\rho'$, with isotropic
 second moment $\eta\rho'\bm I$, $\eta>0$, and the deviatoric moments
 relax as $D^\star=s_\Delta D$, $P_{xy}^\star=s_{xy}P_{xy}$ with
 $s_\Delta,s_{xy}\in(-1,1)$; the scalar moments $T$ and $R$ relax towards
 their equilibria with arbitrary factors in $(-1,1)$;
\item[(H4)] its odd non-conserved moments are updated by
 $\bm Q^\star=\alpha\bm j^\star+t(\bm Q-\alpha\bm j)$ with $\alpha\in\mathbb R$
 and $t\in(-1,1)$.
\end{enumerate}
\end{definition}

The standard TRT specialization used here has
$s_\Delta=s_{xy}=s_T=s_R$, $\alpha=1/3$. In (H3) the deviatoric
relaxation is written in diagonal form; Lemma~\ref{lem:D4} shows that
this is not a restriction once (H1) holds. The coefficient $\alpha$ is the
stationary ratio $Q_x^\star/j_x^\star$ of the homogeneous forced state; it
equals $1/3$ for the standard equilibrium.

% ---------------------------------------------------------------------
\subsection{\texorpdfstring{$D_4$}{D4} symmetry and transverse stationary response}
\label{subsec:D4}
% ---------------------------------------------------------------------

\begin{lemma}[$D_4$ structure of D2Q9]
\label{lem:D4}
As a representation of $D_4$, the nine-dimensional population space
decomposes as $3A_1\oplus B_1\oplus B_2\oplus2E$, with $A_1$ spanned by
$(\rho,T,R)$, $B_1$ by $D$, $B_2$ by $P_{xy}$ and the two copies of $E$
by $\bm j$ and $\bm Q$. Consequently, any $D_4$-equivariant linear
collision maps $D$ and $P_{xy}$ to scalar multiples of themselves, and a
force, which transforms as $E$, cannot enter the deviatoric moments at
linear order.
\end{lemma}

\begin{proof}
The character of the permutation representation on the nine velocities
is $(9,1,1,3,3)$ on the classes
$(e,\,C_2,\,2C_4,\,2\sigma_v,\,2\sigma_d)$, where $\sigma_v$ are the
reflections across the lattice axes and $\sigma_d$ those across the
diagonals; the orthogonality relations give the multiplicities
$3,0,1,1,2$ of $A_1,A_2,B_1,B_2,E$. The moments listed span the corresponding isotypic
components. Since $B_1$ and $B_2$ have multiplicity one and are
inequivalent to every other component, Schur's lemma gives the remaining
statements.
\end{proof}

\begin{proposition}[Stationary transverse response in $\Ad$]
\label{prop:transverse}
Let $C\in\Ad$ and $z>0$. Define
\begin{equation}
 H_A=\frac z2\,\Th(A),\qquad
 \kappa_m=\tfrac12\Th(s_m)\quad(m\in\{xy,\Delta\}).
 \label{eq:HA-kappa}
\end{equation}
Then the stationary transverse shear coefficient of
Definition~\ref{def:observables} is
\begin{equation}
 \begin{gathered}
 \nu_{\rm stat}(\theta)=\nu_0\cos^22\theta+\nu_{45}\sin^22\theta,\\
 \nu_0=H_A\,\alpha\,\kappa_{xy},\qquad
 \nu_{45}=\tfrac12H_A\,(1-\alpha)\,\kappa_\Delta .
 \end{gathered}
 \label{eq:nu-angle}
\end{equation}
It does not depend on $\eta$, on $t$, or on the relaxation of $T$
and $R$.
\end{proposition}

The proof, given in Appendix~\ref{app:transverse}, expands the exact
stationary streaming relation to second order in $k$ and uses the
identity $\bm g-z\rho\bm U=H_A\bm F$, which generalises
Lemma~\ref{lem:drag-identity} to any $A$ with $B=(1-A)/z$. For the TRT
subclass ($\alpha=1/3$, $\kappa_{xy}=\kappa_\Delta=\tau_+-\tfrac12$),
Eq.~\eqref{eq:nu-angle} gives
$\nu_{\rm stat}=H_A(\tau_+-1/2)/3$ in every direction.
Here $H_A=\Hz(z)$ for $A=e^{-z}$ and $H_A=1$ for Guo's $A=R(z)$.

\SuppBlock{s3_obs_transverse}{Equation~\eqref{eq:nu-angle} was also checked against the full stationary
response, computed independently in raw moments, for 12\,960 parameter
combinations (Numerical Observation~S3.1 of the
Supplemental Material).
}
% ---------------------------------------------------------------------
\subsection{Compatibility relation for isotropic Brinkman viscosity}
\label{subsec:compatibility}
% ---------------------------------------------------------------------

\begin{corollary}[Compatibility relation]
\label{cor:compatibility}
For $C\in\Ad$,
\begin{equation}
 \frac{\nu_0}{\kappa_{xy}}+\frac{2\nu_{45}}{\kappa_\Delta}=H_A ,
 \label{eq:compatibility}
\end{equation}
independently of $\alpha$. In particular, Requirement~\ref{req:nu} holds
if and only if
\begin{equation}
 \Th(s_{xy})=\frac{2\nuB}{H_A\,\alpha},\qquad
 \Th(s_\Delta)=\frac{4\nuB}{H_A\,(1-\alpha)},
 \label{eq:iso-conditions}
\end{equation}
which requires $0<\alpha<1$, and then
\begin{equation}
 \frac{2}{\Th(s_{xy})}+\frac{4}{\Th(s_\Delta)}=\frac{z\,\Th(A)}{2\nuB}.
 \label{eq:iso-budget}
\end{equation}
For the TRT subclass, Eq.~\eqref{eq:iso-budget} reads
$\Th(s)\,\Th(A)=12\nuB/z$.
\end{corollary}

\begin{proof}
Eq.~\eqref{eq:compatibility} follows from Eq.~\eqref{eq:nu-angle}
because $\alpha+(1-\alpha)=1$. Requirement~\ref{req:nu} is
$\nu_0=\nu_{45}=\nuB$, i.e.\ Eq.~\eqref{eq:iso-conditions}, which needs
$\alpha>0$ and $1-\alpha>0$ since $\kappa_m>0$. Substituting
Eq.~\eqref{eq:iso-conditions} into Eq.~\eqref{eq:compatibility} with
$\kappa_m=\Th(s_m)/2$ gives Eq.~\eqref{eq:iso-budget}.
\end{proof}

The pressure mobility, by contrast, decouples from the viscosity.

\begin{lemma}[Pressure mobility]
\label{lem:Dp}
Let $C$ act on one physical D2Q9 population $\bm f$, possibly together
with auxiliary populations streamed by the same $S(\bm k)$, and assume:
(i) the mass of $\bm f$ is conserved and the auxiliary populations
carry no mass after collision, so that $\bm\ell=(\bm 1,\bm 0)$ is a
left eigenvector of $C$ for the eigenvalue $1$, and this eigenvalue of
$G(\bm 0)=C$ is simple; (ii) at $\bm g=\bm 0$ the momentum of $\bm f$ is
updated by $\bm j^\star=A\bm j$ with $A\neq1$, whatever the other
moments; (iii) the corresponding right eigenvector at $\bm k=\bm 0$ is
the linear equilibrium of $\bm f$ with $\rho'=1$, zero momentum and
isotropic second moment $\eta\bm I$, the auxiliary populations being
zero. Then
\begin{equation}
 D_p=\frac\eta2\,\Th(A).
 \label{eq:Dp-general}
\end{equation}
\end{lemma}

\begin{proof}
By (i) the density eigenvalue $\lambda_\rho(k\bm n)$ and its eigenvector
$\hat{\bm f}(k)$ are analytic near $k=0$; normalise $\hat\rho=1$ and
write $\lambda_\rho=1+\lambda_1k+\lambda_2k^2+O(k^3)$ and
$\hat{\bm j}=k\bm j_1+O(k^2)$, since $\hat{\bm j}(0)=\bm 0$ by (iii). The
zeroth and first moments of $\lambda_\rho\hat{\bm f}=S(k\bm n)\hat{\bm f}^\star$
give
\[
 \lambda_\rho=1-\ii k\,\bm n\cdot\hat{\bm j}^\star-\tfrac{k^2}2\,\bm n\cdot\hat{\bm\Pi}^\star\bm n+O(k^3),
 \qquad
 \lambda_\rho\hat{\bm j}=\hat{\bm j}^\star-\ii k\,\hat{\bm\Pi}^\star\bm n+O(k^2),
\]
where only moments of the physical population appear. With
$\hat{\bm j}^\star=A\hat{\bm j}$ by (ii) and $\hat{\bm\Pi}^\star=\eta\bm I+O(k)$
by (iii), the first relation gives $\lambda_1=0$, the second at order $k$
gives $\bm j_1=A\bm j_1-\ii\eta\bm n$, i.e.\ $\bm j_1=-\ii\eta\bm n/(1-A)$,
and the first at order $k^2$ gives
$\lambda_2=-\ii A\,\bm n\cdot\bm j_1-\eta/2=-\eta\bigl[A/(1-A)+\tfrac12\bigr]
=-\tfrac\eta2\Th(A)$.
\end{proof}

Requirement~\ref{req:Dp} is therefore independent of
Eq.~\eqref{eq:iso-budget}: since $\eta$ enters neither
Eq.~\eqref{eq:nu-angle} nor the decay factors, it is always met by
$\eta=2\cs/(z\Th(A))$. The whole difficulty lies in
Eq.~\eqref{eq:iso-budget}. For exponential momentum relaxation, $A\to0$
and $\Th(A)\to1$, so that its right-hand side grows linearly with $z$:
at least one stationary stress factor must tend to $-1$ if the
prescribed Brinkman viscosity is to be maintained. The right-hand side
stays bounded only if $\Th(A)=O(1/z)$, i.e.\ if $A\to-1$, which is the
trapezoidal choice: the trapezoidal schemes satisfy
Eq.~\eqref{eq:iso-budget} with $\Th(A)=2/z$ and fixed stress factors; the viscosity-corrected
exponential collision~\expGuoPp{} satisfies it with $\Th(A)\to1$ and
$\Th(s)\simeq12\nuB/z$. These are the two extreme distributions of the
same budget.

% ---------------------------------------------------------------------
\subsection{Spectral obstruction and minimax bound}
\label{subsec:minimax}
% ---------------------------------------------------------------------

At $\bm k=\bm 0$, $G(\bm 0)=C$, and the eigenvalues of $C\in\Ad$ other
than the mass eigenvalue are $A$ (twice), $s_{xy}$, $s_\Delta$, $t$
(twice) and the two factors of the scalar block. None of them belongs to
the density branch. Hence
\begin{equation}
 \rkin(z)\ \ge\ \rho_0(z):=\max\bigl(|A|,|s_{xy}|,|s_\Delta|,|t|,\dots\bigr)
 \ \ge\ \max\bigl(|A|,|s_{xy}|,|s_\Delta|\bigr)
 \label{eq:rho0}
\end{equation}
whenever $\rkin$ is defined (Assumption~\ref{ass:separation}).

\begin{theorem}[Minimax obstruction in $\Ad$]
\label{thm:minimax}
Let $C\in\Ad$ satisfy Requirement~\ref{req:nu} at some $z>12\nuB$.
Set $q:=\max\{|A|,|s_{xy}|,|s_\Delta|\}\in[0,1)$. Then
\begin{equation}
 q\ \ge\ \qstar(z,\nuB)=\frac{1-\sqrt{12\nuB/z}}{1+\sqrt{12\nuB/z}} .
 \label{eq:qstar}
\end{equation}
Equality holds if and only if $A=s_{xy}=s_\Delta=-\qstar$ and
$\alpha=1/3$. Consequently
\begin{equation}
 1-\rkin(z)\ \le\ 1-\qstar(z,\nuB)=\frac{2\sqrt{12\nuB/z}}{1+\sqrt{12\nuB/z}}
 \ \le\ \sqrt{\frac{48\,\nuB}{z}},
 \label{eq:gap-bound}
\end{equation}
so that $\liminf_{z\to\infty}\rkin(z)\ge1$ for every family of operators
in $\Ad$ that satisfies Requirement~\ref{req:nu}: no such family achieves
Requirement~\ref{req:damping}(b). For spectrally stable families
(Requirement~\ref{req:damping}(a)), $\rkin(z)\to1$.
\end{theorem}

\begin{proof}
Let $\vartheta=(1-q)/(1+q)=\Th(-q)$. Since $\Th$ is increasing,
$|x|\le q$ implies $\Th(x)\ge\vartheta$. Applied to $s_{xy}$ and
$s_\Delta$, Eq.~\eqref{eq:iso-budget} gives
$z\Th(A)/(2\nuB)\le6/\vartheta$; applied to $A$, it gives
$z\Th(A)/(2\nuB)\ge z\vartheta/(2\nuB)$. Hence
$\vartheta^2\le12\nuB/z$, i.e.\ $q\ge\qstar$. Equality requires
$\Th(A)=\Th(s_{xy})=\Th(s_\Delta)=\vartheta$, i.e.\
$A=s_{xy}=s_\Delta=-q$, and then Eq.~\eqref{eq:iso-conditions} with
$\Th(s_{xy})=\Th(s_\Delta)$ gives $2/\alpha=4/(1-\alpha)$, i.e.\
$\alpha=1/3$. Conversely, for the stated factors and $\alpha=1/3$,
the two identities in Eq.~\eqref{eq:iso-conditions} hold and the
maximum defining $q$ equals $\qstar$. Equation~\eqref{eq:gap-bound}
follows from Eq.~\eqref{eq:rho0}, since $\rkin\ge q\ge\qstar$.
\end{proof}

\begin{figure}[t]
\centering
\includegraphics[width=\textwidth]{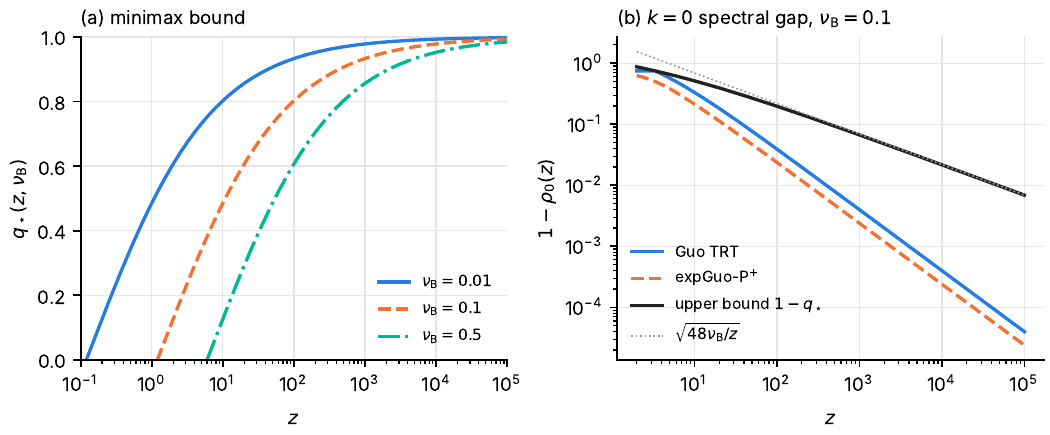}
\caption{Minimax obstruction of Theorem~\ref{thm:minimax}.
(a) Lower bound $\qstar(z,\nuB)$ on the largest $k=0$ kinetic decay
factor of any collision in $\Ad$ with isotropic stationary Brinkman
viscosity $\nuB$, plotted for $z\ge12\nuB$. (b) Gap $1-\rho_0$ of the
$k=0$ kinetic collision factors (not the full spectral radii over the
Brillouin zone), $\nuB=0.1$, $\Lambda=3/16$: Guo TRT
($A=R(z)$, prescribed $\tau_+$), \expGuoPp{} ($A=e^{-z}$, corrected
$\tau_+$), and the upper bound $1-\qstar$ allowed by
Eq.~\eqref{eq:gap-bound}, with its asymptote $\sqrt{48\nuB/z}$.}
\label{fig:minimax}
\end{figure}

For $z\le12\nuB$ the bound is void ($\qstar\le0$); the obstruction is a
stiff-regime statement. Figure~\ref{fig:minimax}(a) shows $\qstar$ for
three Brinkman viscosities; for $\nuB=0.1$, $\qstar=0.4854$, $0.8025$,
$0.9330$ and $0.9783$ at $z=10$, $10^2$, $10^3$ and $10^4$.
Figure~\ref{fig:minimax}(b) compares the bound with the $k=0$ kinetic
factor $\rho_0$ of the two standard members of $\Ad$ that satisfy
Requirement~\ref{req:nu}: both have $1-\rho_0=O(1/z)$, whereas the
bound allows $O(z^{-1/2})$.

\begin{remark}[Attainability on the full spectrum]
\label{rem:balanced-mrt}
The equality case defines a \emph{balanced} MRT collision. Its full
Fourier symbol is not covered by Theorem~\ref{thm:minimax}. At the
Nyquist corners the scalar block has determinant $-s_Ts_R$, so that
$s_T=s_R=0$ removes the corner pairs of modulus $\sqrt{|s|}$ that occur
in TRT. With this choice, the sampled kinetic radius over the
fundamental triangle equals $\qstar$ to the displayed digits at $z=200$
and $z=2000$ ($\nuB=0.1$), and slightly exceeds it at $z=20$ ($0.618$
against $0.607$). The balanced MRT, however, pays elsewhere: its density
branch at $(\pi,\pi)$ decays only by $1-\lambda_\rho=\tfrac83\eta$, i.e.\
$O(z^{-1/2})$. For an affine density profile initialized at rest in
local equilibrium, the first net flux across an axial face is
$-\eta\,\Delta\rho/2$ because the two opposing groups each carry
half the equilibrium axial second moment. Dividing by the Darcy flux
$-\cs\Delta\rho/z$ and using $D_p=\cs/z$ gives
$z\eta/(2\cs)=1/\Th(A)$~\cite{Bettaibi2026expGuoP}.
For the balanced choice this ratio is $\sqrt{z/(12\nuB)}$.
\end{remark}

% ---------------------------------------------------------------------
\paragraph{Immobile auxiliary variables}
For the reduced family of non-streamed memory analysed in the
Supplemental Material, increasing the finite memory depth leaves
the order of the spectral-gap bound unchanged
(Theorem~S1.3). This result motivates coupling to an
auxiliary population that participates in streaming.

\subsection{Implications for collision-operator design}
\label{subsec:implications}
% ---------------------------------------------------------------------

The results of this section indicate what a collision must escape to
meet Requirements~\ref{req:Dp}--\ref{req:damping}, and suggest one
constructive route. We do not claim that this route is the only possible
one: richer velocity sets, non-local or multi-step schemes, and
multi-population formulations outside the families analysed here are
not covered by the theorems above.
\begin{enumerate}
\item \emph{A second stress degree of freedom.} In a single population,
 the $k=0$ decay factor of each deviatoric moment is the factor that
 fixes $\nu_{\rm stat}$ (Corollary~\ref{cor:compatibility}); meeting
 Requirement~\ref{req:nu} with $A\to0$ forces it towards $-1$. A second
 variable per stress sector allows the stationary factor $\seff$ and the
 dynamical eigenvalues to differ.
\item \emph{Transport of that degree of freedom.} If it is immobile and the
 shear sector reduces to the family~(S3), the streaming factor
 $\xi$ acts on the physical stress alone and Theorem~S1.3
 limits the gap to $O(z^{-1/2})$ uniformly in the memory depth. If
 instead the auxiliary variable is carried by a second population
 streamed with the same operator $S(\bm k)$, the corresponding reduced
 family becomes $G_\xi=\xi K$, so that $\rho(G_\xi)=|\xi|\,\rho(K)$:
 stability over $[-1,1]$ only requires $\rho(K)\le q$, and $\theta_s$ is
 no longer constrained by $q$. In particular a nilpotent $K$
 ($\rho(K)=0$) can realise any $\seff$ (Section~\ref{subsec:blocks}).
 This removes the obstruction in the reduced family; whether the full
 symbol $G(\bm k)$ is then damped must be established separately
 (Section~\ref{sec:spectral}).
\item \emph{Exact momentum relaxation and the modified pressure
 coefficient.} Keeping $A=e^{-z}$ and $\eta=\cs/\Hz$ meets
 Requirement~\ref{req:Dp} with $\Th(A)\to1$, which avoids both the
 Nyquist momentum branch of the trapezoidal schemes and the
 pressure-start overshoot $1/\Th(A)$ of the balanced MRT.
\item \emph{Walls.} Halfway bounce-back should close both populations
 without finite differences, and the auxiliary coupling should not degrade
 the stationary wall flux; this motivates the matching constraint (W).
\end{enumerate}
Section~\ref{sec:cosr} constructs an operator, \CoSR{}, along this route.

% =====================================================================
\section{Inverse design of the CoSR collision operator}
\label{sec:cosr}
% =====================================================================

This section defines the co-streamed stress relaxation operator,
\CoSR{}, in its final form (version~1.0). Its parameters are not tuned:
each is obtained by inverting a macroscopic target, namely the Darcy
pressure mobility (Requirement~\ref{req:Dp}), the isotropic stationary
viscosity (Requirement~\ref{req:nu}) and the stationary wall flux of the
standard TRT scheme (constraint (W)). The complete set of equations
needed for an implementation is collected in
Section~\ref{subsec:complete} and Algorithm~\ref{alg:cosr}.

% ---------------------------------------------------------------------
\subsection{Co-streamed physical and auxiliary populations}
\label{subsec:costreamed}
% ---------------------------------------------------------------------

Each node carries two D2Q9 populations: the physical population
$\bm f=(f_i)$ and an auxiliary population $\bm h=(h_i)$. Both are
streamed with the same velocities,
\begin{equation}
 f_i(\bm x+\bm c_i,t+1)=f_i^\star(\bm x,t),\qquad
 h_i(\bm x+\bm c_i,t+1)=h_i^\star(\bm x,t),
 \label{eq:streaming}
\end{equation}
and both are closed at walls by the same halfway bounce-back. They differ
only in what the collision does with them:
\begin{itemize}
\item $\bm f$ carries all conserved and physical quantities: density,
 momentum, stress and pressure are moments of $\bm f$ only;
\item after each collision, $\bm h^\star$ has zero density, momentum,
 trace $T$ and fourth moment $R$; only its deviatoric moments
 $(D^h,P_{xy}^h)$ and its odd third moments $\bm Q^h$ can be non-zero.
\end{itemize}
We write $\bm m=\mathsf M\bm f$ and $\bm m^h=\mathsf M\bm h$ in the basis
\eqref{eq:moments}, with superscript $h$ for the auxiliary moments. The
auxiliary population acquires density and momentum by streaming, but
these are discarded by the next collision; they enter the physical
update only through the odd residual~\eqref{eq:odd-residual}. In the
linear setting, the one-step symbol of \CoSR{} is
$G(\bm k)=\diag\bigl(S(\bm k),S(\bm k)\bigr)\,C$, with $C$ acting on
$(\bm f,\bm h)\in\mathbb R^{18}$. Figure~\ref{fig:populations} shows the
two velocity sets: \CoSR{} is neither a lattice with eighteen distinct
velocities nor a pair of independent hydrodynamic populations, but two
D2Q9 populations on the same nodes, with the same velocities, coupled by
the collision only.

\begin{figure}[t]
\centering
\resizebox{0.92\textwidth}{!}{% Discrete velocity sets and co-streamed populations of CoSR-LBM v1.0 (TikZ, included by sections/04_cosr_operator.tex).
% Direction numbering = arrays cx, cy of cosr_lbm.py: c0=(0,0), c1=(1,0), c2=(0,1), c3=(-1,0), c4=(0,-1),
% c5=(1,1), c6=(-1,1), c7=(-1,-1), c8=(1,-1).
\begin{tikzpicture}[font=\small,
  vel/.style={-{Stealth[length=2.4mm]}, thick},
  velh/.style={-{Stealth[length=2.4mm]}, thick, densely dashed},
  dot/.style={circle, fill=black, inner sep=1.4pt},
  lab/.style={fill=white, inner sep=1pt},
  grid/.style={black!20, thin},
  box/.style={draw, rounded corners=2pt, fill=black!6, align=center, inner sep=4pt}]
 % ---------------- (a) physical population f ----------------
 \begin{scope}[shift={(0,0)}]
  \draw[grid] (-1.8,-1.8) rectangle (1.8,1.8); \draw[grid] (-1.8,0) -- (1.8,0); \draw[grid] (0,-1.8) -- (0,1.8);
  \foreach \i/\x/\y in {1/1/0,2/0/1,3/-1/0,4/0/-1,5/1/1,6/-1/1,7/-1/-1,8/1/-1}
   {\draw[vel] (0,0) -- (1.5*\x,1.5*\y); \node[lab] at (1.85*\x+0.12*\y,1.85*\y-0.12*\x) {$f_{\i}$};}
  \node[dot] at (0,0) {}; \node[lab] at (0.62,0.24) {$f_0$};
  \node at (0,-2.45) {(a) physical population $\bm f$};
 \end{scope}
 % ---------------- (b) auxiliary population h ----------------
 \begin{scope}[shift={(6.4,0)}]
  \draw[grid] (-1.8,-1.8) rectangle (1.8,1.8); \draw[grid] (-1.8,0) -- (1.8,0); \draw[grid] (0,-1.8) -- (0,1.8);
  \foreach \i/\x/\y in {1/1/0,2/0/1,3/-1/0,4/0/-1,5/1/1,6/-1/1,7/-1/-1,8/1/-1}
   {\draw[velh] (0,0) -- (1.5*\x,1.5*\y); \node[lab] at (1.85*\x+0.12*\y,1.85*\y-0.12*\x) {$h_{\i}$};}
  \node[dot] at (0,0) {}; \node[lab] at (0.62,0.24) {$h_0$};
  \node at (0,-2.45) {(b) auxiliary population $\bm h$};
 \end{scope}
 % ---------------- (c) coupling and common streaming ----------------
 \begin{scope}[shift={(3.2,-5.0)}]
  \node[box, minimum width=46mm] (fm) at (-4.3,0.0) {$\bm f$: $\rho,\ \bm j$ (observables), $T,\ R$\\ $D,\ P_{xy},\ \bm Q$};
  \node[box, minimum width=46mm] (hm) at (4.3,0.0) {$\bm h$: $\rho^h,\ \bm j^h,\ T^h,\ R^h$ reset to $0$\\ $D^h,\ P^h_{xy},\ \bm Q^h$};
  \draw[{Stealth[length=2.2mm]}-{Stealth[length=2.2mm]}, thick] (fm.east) -- node[above, font=\footnotesize] {local collision $\mathcal C$}
   node[below, align=center, font=\footnotesize] {stress blocks $K(s,a)$,\\ odd residual $b\,\Res$} (hm.west);
  \node[box, fill=white, minimum width=131mm] (st) at (0,-2.0)
   {common streaming $\operatorname{diag}\bigl(S(\bm k),S(\bm k)\bigr)$ and halfway bounce-back for $\bm f$ and $\bm h$};
  \draw[-{Stealth[length=2mm]}, thick] (fm.south) -- (fm.south |- st.north);
  \draw[-{Stealth[length=2mm]}, thick, densely dashed] (hm.south) -- (hm.south |- st.north);
  \node at (0,-2.95) {(c) coupled collision on $\bm X=(\bm f,\bm h)\in\mathbb R^{18}$, then common streaming};
 \end{scope}
\end{tikzpicture}}
\caption{Discrete velocity sets of \CoSR{}. (a) Physical D2Q9 populations
$f_i$ and (b) auxiliary populations $h_i$, on the same nodes and with the
same velocities $\bm c_i$ (numbering of the reference implementation).
(c) The local collision couples the deviatoric and odd moments of the
two populations; only $\bm f$ carries the observables, and the density,
momentum and scalar moments of $\bm h$ are reset to zero by each
collision (they may become non-zero after streaming). Both populations
are then streamed and reflected in the same way.}
\label{fig:populations}
\end{figure}

% ---------------------------------------------------------------------
\subsection{Coupled stress relaxation blocks}
\label{subsec:blocks}
% ---------------------------------------------------------------------

For each deviatoric component $X\in\{D,P_{xy}\}$, with sector index
$m\in\{\Delta,xy\}$ respectively, let $n_X$ denote the non-equilibrium
part of the physical moment (defined precisely in
Eq.~\eqref{eq:neq}) and $X^h$ the auxiliary moment. The collision acts on
the pair $(n_X,X^h)$ by
\begin{equation}
 \begin{pmatrix}n_X^\star\\ X^{h\star}\end{pmatrix}
 =K(s_m,a_m)\begin{pmatrix}n_X\\ X^h\end{pmatrix},\qquad
 K(s,a)=\begin{pmatrix}s+a&a\\-a&-a\end{pmatrix}.
 \label{eq:K-block}
\end{equation}

\begin{lemma}[Properties of the stress block]
\label{lem:K}
Let $a\neq-1$. Then:
\begin{enumerate}
\item $\det\bigl(\lambda I-K(s,a)\bigr)=\lambda^2-s\lambda-as$; in
 particular $K(0,a)$ is nilpotent, $K(0,a)^2=0$, for every $a$;
\item eliminating $X^h$ from the stationary relation $X^h=X^{h\star}$
 gives $n_X^\star=\seff\,n_X$ with
 \begin{equation}
  \seff=s+\frac a{1+a} ;
  \label{eq:seff}
 \end{equation}
\item if $\seff\neq1$, then
 $\tfrac12+\bm e_1^{\mathsf T}K(I-K)^{-1}\bm e_1=\tfrac12\Th(\seff)$.
\end{enumerate}
\end{lemma}

\begin{proof}
(i) $\tr K=s$ and $\det K=-a(s+a)+a^2=-as$. (ii) $X^h=-a(n_X+X^h)$
gives $X^h=-a\,n_X/(1+a)$, and substitution into the first row gives
Eq.~\eqref{eq:seff}. (iii) $\det(I-K)=(1+a)(1-\seff)$ and the first
component of $K(I-K)^{-1}\bm e_1$ equals $\seff/(1-\seff)$; add $\tfrac12$.
\end{proof}

Item (iii) is the quantity that enters the stationary viscosity
(Section~\ref{subsec:inverse-design}): the stationary response sees only
$\seff$, whereas the dynamics sees the eigenvalues of $K$, which by
item~(i) can be made arbitrarily small. Since $h$ is streamed with $f$,
this separation survives at the Nyquist points
(Section~\ref{subsec:implications}).

We parametrise the block by $\seff$ and a blending fraction $w\in[0,1)$:
\begin{equation}
 s=(1-w)\,\seff,\qquad
 \frac a{1+a}=w\,\seff\quad\Longleftrightarrow\quad
 a=\frac{w\,\seff}{1-w\,\seff},
 \label{eq:split}
\end{equation}
which satisfies Eq.~\eqref{eq:seff} identically and keeps $1+a=1/(1-w\seff)>0$.
For $w=0$ the block is the single-relaxation factor $\seff$ with $h$
decoupled; as $w\to1$, $s\to0$ and the block becomes nilpotent while
$\seff$ is unchanged.

% ---------------------------------------------------------------------
\subsection{Stationary elimination and inverse parameter design}
\label{subsec:inverse-design}
% ---------------------------------------------------------------------

\paragraph{Bulk targets}
Given $z>0$, $\nuB>0$ and a third-moment ratio $\alpha\in(0,1)$, the
bulk parameters are obtained by inverting Requirements~\ref{req:Dp}
and~\ref{req:nu}:
\begin{equation}
 \eta=\frac{\cs}{\Hz},\qquad
 \Th(s_{{\rm eff},xy})=\frac{2\nuB}{\Hz\,\alpha},\qquad
 \Th(s_{{\rm eff},\Delta})=\frac{4\nuB}{\Hz\,(1-\alpha)} .
 \label{eq:bulk-design}
\end{equation}
Since $\Th$ maps $(-1,1)$ onto $(0,\infty)$, both stationary factors
exist and are unique, $s_{{\rm eff},m}=\Th^{-1}(\cdot)$ with
$\Th^{-1}(y)=(y-1)/(y+1)$. For $\alpha=1/3$ both reduce to the TRT value
$\sref=\Th^{-1}(6\nuB/\Hz)$, i.e.\ $\tau_{\rm ref}=\tfrac12+3\nuB/\Hz$.

\begin{proposition}[Bulk consistency by construction]
\label{prop:bulk}
Let $z>0$, $\nuB>0$, $\alpha\in(0,1)$, $w\in[0,1)$, $t\in(-1,1)$, $b$
with $1-t-tb\neq0$, and a scalar relaxation factor $r_s\in(-1,1)$ for
$T$ and $R$ (its value is fixed in Section~\ref{subsec:blending}); let the
stress parameters be given by Eqs.~\eqref{eq:split}--\eqref{eq:bulk-design}.
Then the eigenvalue $1$ of $G(\bm 0)$ is simple, and the linearised
\CoSR{} operator satisfies Requirement~\ref{req:Dp},
$D_p=\cs/z$, and Requirement~\ref{req:nu},
$\nu_{\rm stat}(\theta)=\nuB$ for every $\theta$, independently of
$w$, $t$ and $b$.
\end{proposition}

\begin{proof}
\emph{Simplicity of the mass eigenvalue.} At $\bm k=\bm 0$ the
collision decouples into sectors. The scalar block $(\rho,T,R)$ of
$\bm f$ has eigenvalues $1,r_s,r_s$; the momentum has the factor
$A=e^{-z}\neq1$; each stress sector acts on $(n_X,X^h)$ by $K(s_m,a_m)$,
with $\det(I-K)=(1+a_m)(1-s_{{\rm eff},m})\neq0$ by Lemma~\ref{lem:K};
the odd sector acts on $(\bm Q-\alpha\bm j,\ \bm Q^h)$ by
$\bigl(\begin{smallmatrix}t+b&b\\-b&-b\end{smallmatrix}\bigr)$ (each
component), whose $\det(I-\cdot)$ equals $1-t-tb\neq0$; the remaining
auxiliary moments are reset to zero (eigenvalue $0$). Hence $1$ is a
simple eigenvalue.

\emph{Pressure mobility.} The hypotheses of Lemma~\ref{lem:Dp} hold:
mass is carried by $\bm f$ alone and $\bm h^\star$ has no mass; at
$\bm g=\bm 0$, $\bm j^\star=A\bm j$ whatever the other moments; and the
$k=0$ mass eigenvector is the linear equilibrium of $\bm f$, with second
moment $\eta\bm I$, and $\bm h=\bm 0$. Hence
$D_p=(\eta/2)\Th(A)=\cs/\Hz\cdot\Hz/z=\cs/z$.

\emph{Viscosity.} We follow the proof of
Proposition~\ref{prop:transverse} (Appendix~\ref{app:transverse}). In
the stationary transverse problem the physical stress is $O(k)$, and
streaming changes the auxiliary stress by $O(k)$ times the third
moments of $\bm h^\star$, namely $\bm Q^{h\star}=-b\Res=O(k)$; hence
$X^h=X^{h\star}+O(k^2)$ and Lemma~\ref{lem:K}(ii) applies at the order
needed, so that the physical post-collision stress is $\seff$ times the
pre-collision one. The odd moments satisfy
$\bm Q^\star=\alpha\bm j^\star+O(k)$ by
Lemma~\ref{lem:odd}. The derivation of Appendix~\ref{app:transverse}
then yields Eq.~\eqref{eq:nu-angle} with $H_A=\Hz$ and
$\kappa_m=\tfrac12\Th(s_{{\rm eff},m})$, and
Eq.~\eqref{eq:bulk-design} gives $\nu_0=\nu_{45}=\nuB$.
\end{proof}

The free parameters left by Proposition~\ref{prop:bulk} are $\alpha$,
$b$, $w$ and $t$. They do not affect the bulk long-wavelength response
but they control (i) the dynamics, through the eigenvalues of the blocks,
and (ii) the stationary wall layer, through the spatially decaying modes
of the transverse symbol. The blending $w$ and the odd factor $t$ are
fixed in Section~\ref{subsec:blending}; $(\alpha,b)$ are fixed by the
wall.

\paragraph{Wall target}
Consider the stationary flow driven by a uniform force $\bm g$ parallel
to a straight halfway bounce-back wall, in a semi-infinite homogeneous
domain. Far from the wall the solution tends to the Darcy state
$\bm U=\bm g/z$; near the wall it is a finite combination of decaying
spatial modes of the stationary transverse symbol, whose amplitudes are
fixed by the bounce-back closure of both populations. We denote by
$\mathcal D_\phi(z,\nuB;\alpha,b)$ the resulting deficit of
transported face flux per unit wall length, in units of $g/z$, for a
wall aligned with a lattice axis ($\mathcal D_0$) or with a diagonal
($\mathcal D_{45}$); in the semi-infinite analysis the corresponding odd
ratios are $\beta_0=\alpha$, $\beta_{45}=1-\alpha$ for \CoSR{} and
$1/3$, $2/3$ for Guo's scheme. The geometric normalisation of the
diagonal case is fixed in Section~\ref{sec:wall}. Its exact computation is given in Section~\ref{sec:wall}
and in Appendix~\ref{app:matching}. The parameters $(\alpha,b)$ are defined
by
\begin{equation}
 \mathcal D_{0}^{\rm CoSR}(z,\nuB;\alpha,b)=\mathcal D_{0}^{\rm Guo}(z,\nuB),
 \qquad
 \mathcal D_{45}^{\rm CoSR}(z,\nuB;\alpha,b)=\mathcal D_{45}^{\rm Guo}(z,\nuB),
 \label{eq:matching}
\end{equation}
where the right-hand sides refer to the trapezoidal TRT scheme with
$\tau_+=\tfrac12+3\nuB$ and $\Lambda=3/16$. This choice is deliberate:
the standard TRT already offers a well-understood compromise between the
integrated flux of the continuous Brinkman layer and its nodal values
(Section~\ref{sec:wall}), and Eq.~\eqref{eq:matching} transfers that
compromise to \CoSR{} without altering the bulk properties of
Proposition~\ref{prop:bulk}. Equation~\eqref{eq:matching} is a system of
two real equations for two unknowns; its solution branch is discussed in
Section~\ref{subsec:parameters}.

% ---------------------------------------------------------------------
\subsection{Higher-order odd-moment correction}
\label{subsec:odd}
% ---------------------------------------------------------------------

The odd non-conserved moments $\bm Q=(Q_x,Q_y)$ of both populations are
coupled through the odd residual
\begin{equation}
 \Res=\bm Q+\bm Q^h-\alpha\,(\bm j+\bm j^h),
 \label{eq:odd-residual}
\end{equation}
where $\bm j^h$ is the momentum that $\bm h$ has acquired by streaming.
The update is
\begin{equation}
 \bm Q^\star=\alpha\,\bm j^\star+t\,(\bm Q-\alpha\bm j)+b\,\Res,
 \qquad
 \bm Q^{h\star}=-b\,\Res .
 \label{eq:odd-update}
\end{equation}
For $b=0$ it reduces to the TRT odd relaxation with equilibrium ratio
$\alpha$, and $\bm Q^h$ is annihilated.

\begin{lemma}[The correction vanishes in the homogeneous forced state]
\label{lem:odd}
Assume $t\neq1$ and $1-t-tb\neq0$. At the homogeneous forced fixed
point, $\Res=\bm 0$ and $\bm Q=\bm Q^\star=\alpha\bm j$. In the
stationary transverse problem of Definition~\ref{def:observables},
$\Res=O(k)$ and $\bm Q^\star=\alpha\bm j^\star+O(k)$; the term
$b\Res$ contributes to the stationary momentum balance at $O(k^3)$
at most, hence, by parity, at $O(k^4)$, and does not affect
$\nu_{\rm stat}$.
\end{lemma}

\begin{proof}
At a homogeneous fixed point streaming is the identity, $\bm j^h=\bm 0$
(it vanishes after collision and is not changed by homogeneous streaming)
and $\bm j=\bm j^\star$. Writing $\bm e=\bm Q-\alpha\bm j$, the two
updates give $(1-t)\bm e=b\Res$ and $\bm Q^h=-b\Res$, so that
$\Res=\bm e+\bm Q^h$ yields $(1-t-tb)\Res=\bm 0$.
In the stationary transverse problem, the same relations hold up to
streaming corrections of order $k$. In the expansion of the stationary
momentum balance (Appendix~\ref{app:transverse}), the third moments enter
with a factor $k^2$, so $b\Res$ contributes at $O(k^3)$; the response
$U_p(k)$ is even in $k$ by the central inversion $\bm c_i\mapsto-\bm c_i$,
which belongs to $D_4$ and maps the solution forced at $\bm k$ onto the
solution forced at $-\bm k$ (Appendix~\ref{app:transverse}).
\end{proof}

The parameter $b$ therefore leaves the leading long-wavelength viscosity
unchanged, while it modifies the higher-order ($k^4$) stationary
response, the spatially decaying wall modes and the kinetic spectrum. It
is this finite-wavenumber influence that makes it, besides $\alpha$, the
second lever that renders Eq.~\eqref{eq:matching} solvable.

% ---------------------------------------------------------------------
\subsection{Stiffness-dependent blending}
\label{subsec:blending}
% ---------------------------------------------------------------------

Proposition~\ref{prop:bulk} holds for every $w\in[0,1)$, so the blending
is not determined by Requirements~\ref{req:Dp} and~\ref{req:nu}. We select
the parameter-free blending function
\begin{equation}
 w(z)=1-\frac1{\Hz(z)} ,
 \label{eq:w}
\end{equation}
motivated by the stationary viscosity inflation induced by exponential
momentum relaxation: by Proposition~\ref{prop:transverse} with
$H_A=\Hz$ and $\alpha=1/3$,
an exponential collision with uncorrected $\tau_+$ inflates the
stationary shear coefficient from $\nuB$ to $\Hz\nuB$, and the fraction
of that coefficient produced by the drag relaxation is
$(\Hz-1)/\Hz=w$. Equation~\eqref{eq:w} assigns the same share of the
stationary factor to the nilpotent part of the block~\eqref{eq:split}.
This choice recovers the reference TRT in the weak-drag limit,
$w=z^2/12+O(z^4)$, and drives the stress blocks towards their nilpotent
limit as the stiffness increases, $1-w=1/\Hz=O(z^{-1})$; it contains no
adjustable constant and does not depend on $\nuB$. Other functions with
the same limits are admissible a priori; the present one is justified,
together with the wall matching, by the spectral and validation results
of Sections~\ref{sec:spectral} and~\ref{sec:validation}.

The same fraction is removed from the other non-conserved factors of the
physical population. With $\Lambda=3/16$ and the reference TRT
parameters
\begin{equation}
 \tau_{\rm ref}=\frac12+\frac{3\nuB}{\Hz},\qquad
 \sref=1-\frac1{\tau_{\rm ref}},\qquad
 \tau_-=\frac12+\frac{\Lambda}{\tau_{\rm ref}-\frac12},\qquad
 \tL=1-\frac1{\tau_-},
 \label{eq:ref-trt}
\end{equation}
we set
\begin{equation}
 t=(1-w)\,\tL,\qquad r_s=(1-w)\,\sref ,
 \label{eq:t-rs}
\end{equation}
where $r_s$ is the relaxation factor of the scalar moments $T$ and $R$.
For $w=0$, $b=0$ and $\alpha=1/3$ (all three are needed), the physical
population follows \expGuoPp{} with $\tau_+=\tau_{\rm ref}$
and $\Lambda=3/16$. As $w\to1$, $t$, $r_s$ and $s$ tend to zero.

% ---------------------------------------------------------------------
\subsection{Complete nonlinear collision operator}
\label{subsec:complete}
% ---------------------------------------------------------------------

The nonlinear operator must, in addition, be consistent with the
stationary convective balance at finite $z$. By
Lemma~\ref{lem:drag-identity}, the momentum exchanged during one step is
$\bm F=(\bm g-z\rho\bm U)/\Hz$. A quadratic equilibrium
$\rho\bm U\bm U$ combined with this $\bm F$ would therefore produce a
convective term multiplied by $\Hz$ in the stationary balance
(Section~\ref{sec:macro}). The consistent choice, used throughout this
work, scales the whole second-moment equilibrium and the Guo-type even
sources by $1/\Hz$:
\begin{equation}
 \bm\Pi^{\rm eq}=\frac{\cs\rho\,\bm I+\rho\,\bm U\bm U}{\Hz},\qquad
 \bm\Pi^{S}=\frac{\bm U\bm F+\bm F\bm U}{\Hz}.
 \label{eq:T152}
\end{equation}
Its linear part is the pressure coefficient $\eta=\cs/\Hz$ of
Eq.~\eqref{eq:bulk-design}, so the linear analysis is unchanged.

For a node with populations $(\bm f,\bm h)$ and force $\bm g$, and
with the parameters $A$, $B$, $\Hz$, $\eta$, $w$, $\alpha$, $b$, $t$,
$r_s$, $s_m$ and $a_m$ of Sections~\ref{subsec:inverse-design}
and~\ref{subsec:blending}, the collision is as follows.

\smallskip\noindent\emph{Macroscopic quantities.}
\begin{equation}
 \rho=m_0,\quad
 \bm j=(m_1,m_2),\quad
 \bm j^\star=A\bm j+B\bm g,\quad
 \bm F=\bm j^\star-\bm j,\quad
 \bm U=\frac{\bm j+\bm j^\star}{2\rho}.
 \label{eq:macro}
\end{equation}

\smallskip\noindent\emph{Even equilibria and sources.} With
$|\bm U|^2=U_x^2+U_y^2$,
\begin{equation}
 \begin{aligned}
 T^{\rm eq}&=2\eta\rho+\frac{\rho|\bm U|^2}{\Hz}, &
 S_T&=\frac{2\,\bm U\!\cdot\!\bm F}{\Hz},\\
 R^{\rm eq}&=\frac{\eta\rho}3+\frac{\rho|\bm U|^2}{3\Hz}, &
 S_R&=\frac{2\,\bm U\!\cdot\!\bm F}{3\Hz},\\
 D^{\rm eq}&=\frac{\rho(U_x^2-U_y^2)}{\Hz}, &
 S_D&=\frac{2(U_xF_x-U_yF_y)}{\Hz},\\
 P_{xy}^{\rm eq}&=\frac{\rho U_xU_y}{\Hz}, &
 S_{xy}&=\frac{U_xF_y+U_yF_x}{\Hz},
 \end{aligned}
 \label{eq:equilibria}
\end{equation}
and, for $X\in\{T,D,P_{xy},R\}$, the non-equilibrium part
\begin{equation}
 n_X=X-X^{\rm eq}+\tfrac12S_X .
 \label{eq:neq}
\end{equation}

\smallskip\noindent\emph{Post-collision moments of $\bm f$.} Mass is
conserved, $\rho^\star=\rho$, the momentum is $\bm j^\star$ of
Eq.~\eqref{eq:macro}, the scalar moments $X\in\{T,R\}$ and the
deviatoric moments $(X,m)\in\{(D,\Delta),(P_{xy},xy)\}$ are updated by
\begin{equation}
 \begin{aligned}
 X^\star&=X^{\rm eq}+\tfrac12S_X+r_s\,n_X &&\text{(scalars)},\\
 X^\star&=X^{\rm eq}+\tfrac12S_X+(s_m+a_m)\,n_X+a_m\,X^h &&\text{(deviatoric)},\\
 \bm Q^\star&=\alpha\bm j^\star+t\,(\bm Q-\alpha\bm j)+b\,\Res &&\text{(odd)}.
 \end{aligned}
 \label{eq:f-update}
\end{equation}

\smallskip\noindent\emph{Post-collision moments of $\bm h$.}
\begin{equation}
 \begin{gathered}
 \rho^{h\star}=0,\quad \bm j^{h\star}=\bm 0,\quad T^{h\star}=R^{h\star}=0,\\
 X^{h\star}=-a_m\,(n_X+X^h)\ \ (X\in\{D,P_{xy}\}),\qquad
 \bm Q^{h\star}=-b\,\Res ,
 \end{gathered}
 \label{eq:h-update}
\end{equation}
with $\Res$ from Eq.~\eqref{eq:odd-residual}. Finally
$\bm f^\star=\mathsf M^{-1}\bm m^\star$ and
$\bm h^\star=\mathsf M^{-1}\bm m^{h\star}$.

\begin{remark}[Structure of the update]
\label{rem:structure}
(i) The pre-collision reference $X^{\rm eq}-\tfrac12S_X$ and the
post-collision reference $X^{\rm eq}+\tfrac12S_X$ give the standard
Guo-type structure~\cite{GuoZhengShi2002}, with the centred velocity
$\bm U$ of Eq.~\eqref{eq:macro}. (ii) The auxiliary population is
driven only by non-equilibrium quantities, $n_X$ and $\Res$; it is not
fed by any equilibrium or source term, which is what keeps it small in
the hydrodynamic limit (Section~\ref{sec:macro}). (iii) The linearisation
of Eqs.~\eqref{eq:macro}--\eqref{eq:h-update} about rest is the matrix
$C$ used in all spectral computations; the reference implementation
checks this identity to round-off
(\AppRefLit{S9}). (iv) Guo's scheme corresponds to
$A=R(z)$, $B=1/(1+z/2)$, $\eta=\cs$, $\Hz\to1$ in
Eq.~\eqref{eq:equilibria}, $w=b=0$, $\alpha=1/3$ and the prescribed
$\tau_\pm$. For \expGuoPp{} we use the physical population alone in
Eqs.~\eqref{eq:macro}--\eqref{eq:f-update} with $A=e^{-z}$,
$B=(1-A)/z$, $\eta=\cs/\Hz$, $w=b=0$ and $\alpha=1/3$.
All even nonconserved moments use $\sref$ and both odd
nonconserved moments use $\tL$ from Eq.~\eqref{eq:ref-trt}.
The quadratic terms use Eq.~\eqref{eq:T152}.
\end{remark}

\paragraph{Boundary conditions}
At a stationary halfway bounce-back wall, a population leaving fluid
node $\bm x_f$ along $\bm c_{\bar\imath}$ towards a solid node returns
as $f_i(\bm x_f,t+1)=f_{\bar\imath}^\star(\bm x_f,t)$, and identically
$h_i(\bm x_f,t+1)=h_{\bar\imath}^\star(\bm x_f,t)$. Solid nodes hold no
auxiliary population. For a wall moving with velocity $\bm u_w$, only
the physical population is corrected,
$f_i(\bm x_f,t+1)=f_{\bar\imath}^\star(\bm x_f,t)+2f_i^{{\rm eq},-}(\rho_0,\bm u_w)$,
where $f^{{\rm eq},-}$ is the odd equilibrium with moments
$\bm j=\rho_0\bm u_w$ and $\bm Q=\alpha\rho_0\bm u_w$; for $\alpha=1/3$
this is the correction of Ladd~\cite{Ladd1994}. The consequences of this
choice for sub-grid moving walls are discussed in
Section~\ref{sec:discussion}.

\begin{figure}[t]
\centering
\resizebox{\textwidth}{!}{% Architecture of CoSR-LBM v1.0 (TikZ, included by sections/04_cosr_operator.tex)
\begin{tikzpicture}[
  font=\small,
  box/.style={draw, rounded corners=2pt, align=center, inner sep=4pt, minimum height=9mm},
  pop/.style={box, fill=black!6, minimum width=30mm},
  blk/.style={box, minimum width=64mm},
  arr/.style={-{Stealth[length=2mm]}, thick}]
 % populations
 \node[pop] (f) at (0,1.4) {physical $\bm f$\\ $\rho,\ \bm j,\ T,\ R$\\ $D,\ P_{xy},\ \bm Q$};
 \node[pop] (h) at (0,-1.4) {auxiliary $\bm h$\\ $D^h,\ P_{xy}^h,\ \bm Q^h$};
 % collision blocks
 \node[blk] (mom) at (6.4,2.7) {momentum: $\bm j^\star=A\bm j+B\bm g$, $A=e^{-z}$};
 \node[blk] (sca) at (6.4,1.35) {scalars $T,R$: factor $r_s=(1-w)\,\sref$};
 \node[blk] (str) at (6.4,0.0) {stresses $D,P_{xy}$: blocks $K(s_m,a_m)$};
 \node[blk] (odd) at (6.4,-1.35) {odd moments: $\alpha$, $t$, residual $b\,\Res$};
 \node[draw, dashed, rounded corners=3pt, inner sep=5pt, fit=(mom)(sca)(str)(odd),
       label={[font=\small]above:collision (local)}] (col) {};
 % streaming
 \node[box, minimum width=27mm, minimum height=5.2cm, fill=black!6] (st) at (12.2,0.67)
   {common\\ streaming $S(\bm k)$\\[6pt] halfway\\ bounce-back\\ for $\bm f$ and $\bm h$};
 % arrows: f feeds every block, h feeds only the coupled blocks
 \foreach \b in {mom,sca,str,odd} \draw[arr] (f.east) -- (\b.west);
 \draw[arr, densely dashed] (h.east) -- (str.west);
 \draw[arr, densely dashed] (h.east) -- (odd.west);
 \draw[arr] (col.east) -- (st.west);
 % feedback to both populations
 \draw[thick] (st.south) -- ++(0,-0.7) coordinate (c1) -- (c1 -| -2.3,0) coordinate (c2);
 \draw[arr] (c2) |- (h.west);
 \draw[arr] (c2) |- (f.west);
 \node[font=\footnotesize, below] at ($(c1)!0.5!(c2)$) {next time step};
\end{tikzpicture}}
\caption{Architecture of \CoSR{} v1.0. Two D2Q9 populations share the
same streaming and the same halfway bounce-back. The collision updates
the physical momentum exactly, relaxes the scalar moments of $\bm f$
alone, and couples the deviatoric moments and the odd third moments of
$\bm f$ and $\bm h$ through the blocks $K(s_m,a_m)$ and the residual
$\Res$. The auxiliary population does not contribute to the physical
mass or momentum observables; its local zeroth and first moments are
reset to zero after collision.}
\label{fig:architecture}
\end{figure}

% ---------------------------------------------------------------------
\subsection{Parameter determination and limiting cases}
\label{subsec:parameters}
% ---------------------------------------------------------------------

All parameters are explicit functions of $(z,\nuB)$ except $(\alpha,b)$,
which solve the matching system~\eqref{eq:matching}. In practice the
system is solved once per pair $(z,\nuB)$, by continuation in the
blending fraction from the TRT point $(w,\alpha,b)=(0,\tfrac13,0)$ to
$w(z)$ at fixed $(z,\nuB)$ (Section~\ref{sec:wall}), and the result is
tabulated; the cost is negligible compared with a simulation. The
solution branch is characterised as follows.

\begin{proposition}[Small-stiffness branch]
\label{prop:small-z}
Let $\nuB>0$ and $t_0=(1-8\nuB)/(1+8\nuB)$, the odd factor of the TRT
with $\Lambda=3/16$ at $z=0$. In a neighbourhood of $z=0$, the matching
system~\eqref{eq:matching} has a solution branch with
$(\alpha,b)\to(1/3,0)$, unique among solutions with $\alpha-\tfrac13=O(z^2)$
and $b=O(z^2)$, and it satisfies
\begin{equation}
 b=\frac{t_0}{12}\,z^2+O(z^3),\qquad
 \alpha=\frac13+O(z^3).
 \label{eq:small-z}
\end{equation}
\end{proposition}

The proof (Appendix~\ref{app:matching}) desingularises the matching
system in $r=\sqrt z$: at $r=0$ the hydrodynamic spatial root is double,
$\det(P-\mu R)=-\tfrac12(1+s_0)\mu(\mu-1)^2$ for the reduced matching
pencil, the deficits behave like $\sqrt d/r$ with $d$ the transverse
diffusivity, and after division of the residual by $r^5$ the limiting
Jacobian is invertible. The leading coefficient of $b$ compensates, to
first order in $w=z^2/12+O(z^4)$, the change $-w\tL$ of the odd factor
in Eq.~\eqref{eq:t-rs}: $t+b=\tL+O(z^3)$. Numerically,
$\alpha-\tfrac13=O(z^4)$.

\begin{proposition}[Stiff branch]
\label{prop:stiff}
As $z\to\infty$, the matching system has a locally unique solution branch
with $(\alpha,b)\to(1/2,1)$; the limiting Jacobian of the unscaled
deficits has determinant $-1/16$. Since all parameters of Section~\ref{subsec:blending} are smooth
functions of $\varepsilon=1/z$ at $\varepsilon=0^+$ (up to exponentially
small terms), the implicit function theorem in $\varepsilon$ gives
\begin{equation}
 \alpha=\tfrac12+O(z^{-1}),\qquad b=1+O(z^{-1}).
 \label{eq:stiff-rates}
\end{equation}
\end{proposition}

\begin{observation}[Global branch]
\label{obs:branch}
For $\nuB\in[0.01,0.5]$ and $z\in[10^{-3},3\times10^{3}]$, continuation
in the blending fraction from the TRT point converges at every tested
point (159 configurations, each matching both orientations). Along $z$,
the resulting branch follows Eq.~\eqref{eq:small-z} for small $z$ and
Eq.~\eqref{eq:stiff-rates} for large $z$; for $\nuB=0.1$,
$z(\alpha-\tfrac12)\to-0.835$ and $z(b-1)\to-5.13$. That the two local branches
belong to a single connected branch for all $z>0$ is supported
numerically but not proven.
\end{observation}

\paragraph{Limiting cases}
Table~\ref{tab:limits} lists the parameters in the two limits.
\begin{itemize}
\item $z\to0$: $\Hz\to1$, $w\to0$, $a_m\to0$, $b\to0$, $\alpha\to1/3$;
 the auxiliary population is never fed, so that $\bm h\equiv\bm 0$ if
 $\bm h=\bm 0$ initially, and \CoSR{} reduces exactly to the TRT with
 $\tau_+=\tfrac12+3\nuB$, $\Lambda=3/16$ and Guo forcing ($A=B=1$).
\item $z\to\infty$: $w\to1$, $s_m\to0$, $a_m\to-\tfrac12$,
 $t\to0$, $r_s\to0$, $A\to0$, $(\alpha,b)\to(1/2,1)$. Each stress block
 tends to the nilpotent matrix $\tfrac12\bigl(\begin{smallmatrix}-1&-1\\1&1\end{smallmatrix}\bigr)$
 and the odd block $(\bm Q,\bm Q^h)$ to the nilpotent matrix
 $\bigl(\begin{smallmatrix}1&1\\-1&-1\end{smallmatrix}\bigr)$ acting on
 $(\bm Q-\alpha\bm j,\bm Q^h-\alpha\bm j^h)$. At the same time
 $s_{{\rm eff},m}\to-1$, as required by Eq.~\eqref{eq:bulk-design}.
 The nilpotent limit of the local blocks makes $\rkin\to0$ possible,
 but does not by itself imply it: the damping of the full symbol
 $G(\bm k)$, with rate $\rkin\asymp z^{-1/2}$, is established in
 Section~\ref{sec:spectral}.
\end{itemize}

\begin{table}[t]
\centering
\small
\caption{Parameters of \CoSR{} v1.0 and their limits ($\Lambda=3/16$,
$t_0=(1-8\nuB)/(1+8\nuB)$). Upper block: explicit functions of
$(z,\nuB)$, exact limits. Lower block: quantities that depend on the
matching branch $(\alpha,b)$; their limits follow from
Propositions~\ref{prop:small-z} and~\ref{prop:stiff} (local branches).
Spectral consequences are not part of this table
(Section~\ref{sec:spectral}).}
\label{tab:limits}
\begin{tabular}{@{}llll@{}}
\toprule
Parameter & Definition & $z\to0$ & $z\to\infty$\\
\midrule
$A$, $B$ & Eq.~\eqref{eq:ABH} & $1$, $1$ & $0$, $1/z$\\
$\eta$ & $\cs/\Hz$ & $\cs$ & $2\cs/z$\\
$w$ & $1-1/\Hz$ & $z^2/12$ & $1$\\
$t$, $r_s$ & Eq.~\eqref{eq:t-rs} & $t_0$, $1-1/(\tfrac12+3\nuB)$ & $\sim2/z$, $\sim-2/z$\\
\midrule
$\alpha$ & Eq.~\eqref{eq:matching} & $1/3+O(z^3)$ & $1/2+O(z^{-1})$\\
$b$ & Eq.~\eqref{eq:matching} & $t_0z^2/12+O(z^3)$ & $1+O(z^{-1})$\\
$s_{{\rm eff},m}$ & Eq.~\eqref{eq:bulk-design} & $1-1/(\tfrac12+3\nuB)$ & $-1$\\
$s_m$, $a_m$ & Eq.~\eqref{eq:split} & $s_{{\rm eff},m}$, $0$ & $\sim-2/z$, $-\tfrac12+O(z^{-1})$\\
\bottomrule
\end{tabular}
\end{table}

\begin{algorithm}[t]
\caption{One time step of \CoSR{} v1.0}
\label{alg:cosr}
\begin{algorithmic}[1]
\Require populations $\bm f,\bm h$ on fluid nodes; force density $\bm g$; $\nuB$; $\Lambda=3/16$
\Statex \textbf{Pre-processing (once per value of $z$)}
\State $A\gets e^{-z}$, $B\gets-\mathrm{expm1}(-z)/z$, $\Hz\gets z/(2\tanh\tfrac z2)$, $\eta\gets\cs/\Hz$, $w\gets1-1/\Hz$
\Statex \hspace{\algorithmicindent}(for $z=0$: $A=B=\Hz=1$, $w=0$, $\alpha=1/3$, $b=0$; use $\mathrm{expm1}$ to avoid cancellation)
\State $\tau_{\rm ref},\sref,\tL$ from Eq.~\eqref{eq:ref-trt}; $t\gets(1-w)\tL$, $r_s\gets(1-w)\sref$
\State $(\alpha,b)$ from the table solving Eq.~\eqref{eq:matching}
\State $s_{{\rm eff},m}$ from Eq.~\eqref{eq:bulk-design}; $s_m,a_m$ from Eq.~\eqref{eq:split}, $m\in\{xy,\Delta\}$
\Statex \textbf{Time step}
\For{each fluid node}
 \State $\bm m\gets\mathsf M\bm f$, $\bm m^h\gets\mathsf M\bm h$
 \State $\rho,\bm j,\bm j^\star,\bm F,\bm U$ from Eq.~\eqref{eq:macro}
 \State equilibria, sources and $n_X$ from Eqs.~\eqref{eq:equilibria}--\eqref{eq:neq}
 \State $\Res\gets\bm Q+\bm Q^h-\alpha(\bm j+\bm j^h)$
 \State $\bm m^\star$, $\bm m^{h\star}$ from Eqs.~\eqref{eq:f-update}--\eqref{eq:h-update}
 \State $\bm f^\star\gets\mathsf M^{-1}\bm m^\star$, $\bm h^\star\gets\mathsf M^{-1}\bm m^{h\star}$
\EndFor
\State stream $\bm f^\star$ and $\bm h^\star$ with Eq.~\eqref{eq:streaming}; apply halfway bounce-back to both (moving walls: correct $\bm f$ only)
\State output $\rho$, $p'=\cs(\rho-\rho_0)$ and $\bm U$ of Eq.~\eqref{eq:macro} (physical velocity)
\end{algorithmic}
\end{algorithm}

% =====================================================================
\section{Macroscopic consistency}
\label{sec:macro}
% =====================================================================

This section collects the macroscopic properties of \CoSR{} at two
levels that must not be confused. At finite stiffness $z$, we
establish stationary consistency: the exact Darcy balance, the
nonlinear stationary balance to first spatial order, and the isotropic
viscosity to second spatial order in the linearised setting. Under
diffusive scaling, $z=O(\varepsilon^2)$, we derive formally the
unsteady Brinkman--Navier--Stokes equations. Neither statement implies
the other: the first holds for every fixed $z$, including the stiff
regime, but only for stationary flows; the second covers unsteady flows
but only in the weak-drag limit. Results already proven in
Sections~\ref{sec:obstruction} and~\ref{sec:cosr} are recalled without
proof.

% ---------------------------------------------------------------------
\subsection{Exact stationary Darcy balance}
\label{subsec:darcy-balance}
% ---------------------------------------------------------------------

For a homogeneous forced state, Lemma~\ref{lem:drag-identity} gives
$\rho\bm U=\bm g/z$ exactly, for every $z>0$, and the pressure mobility
of the linearised operator is $D_p=\cs/z$
(Lemma~\ref{lem:Dp} and Proposition~\ref{prop:bulk}). For slowly varying
stationary fields, both statements follow from a single expansion of the
streaming step, which we state once and use in the next two subsections.

\begin{lemma}[Stationary moment expansion]
\label{lem:stationary-expansion}
Consider a stationary solution of \CoSR{} whose populations vary on the
length scale $1/\delta$, $\delta\ll1$, in lattice units, and let
$\bm\Pi^\star$ and $\mathsf Q^\star$ be the second and third moments of
the post-collision physical population. Then
\begin{align}
 F_\alpha&=\partial_\beta\Pi^\star_{\alpha\beta}
 -\tfrac12\,\partial_\beta\partial_\gamma\mathsf Q^\star_{\alpha\beta\gamma}+O(\delta^3),
 \label{eq:F-expansion}\\
 \nabla\!\cdot(\rho\bm U)&=O(\delta^3).
 \label{eq:mass-expansion}
\end{align}
\end{lemma}

\begin{proof}
Stationarity and Eq.~\eqref{eq:streaming} give
$f_i(\bm x)=f_i^\star(\bm x-\bm c_i)
=f_i^\star-c_{i\beta}\partial_\beta f_i^\star
+\tfrac12c_{i\beta}c_{i\gamma}\partial_\beta\partial_\gamma f_i^\star+O(\delta^3)$.
The first moment gives $\bm j=\bm j^\star-\nabla\!\cdot\bm\Pi^\star
+\tfrac12\partial_\beta\partial_\gamma\mathsf Q^\star_{\cdot\beta\gamma}+O(\delta^3)$,
i.e.\ Eq.~\eqref{eq:F-expansion} with $\bm F=\bm j^\star-\bm j$. The
zeroth moment, with $\rho^\star=\rho$, gives
$\nabla\!\cdot\bm j^\star=\tfrac12\partial_\alpha\partial_\beta\Pi^\star_{\alpha\beta}+O(\delta^3)$.
Since $\rho\bm U=\bm j^\star-\tfrac12\bm F$,
$\nabla\!\cdot(\rho\bm U)=\tfrac12\partial_\alpha\partial_\beta\Pi^\star_{\alpha\beta}
-\tfrac12\partial_\alpha\partial_\beta\Pi^\star_{\alpha\beta}+O(\delta^3)$.
\end{proof}

The cancellation in Eq.~\eqref{eq:mass-expansion} relies on the
centred reconstruction $\rho\bm U=\tfrac12(\bm j+\bm j^\star)$; with the
pre- or post-collision momentum alone, the stationary mass balance would
carry an $O(\delta^2)$ error. The auxiliary population enters
Eqs.~\eqref{eq:F-expansion}--\eqref{eq:mass-expansion} only through the
post-collision moments of $\bm f$.

% ---------------------------------------------------------------------
\subsection{Nonlinear stationary consistency at finite stiffness}
\label{subsec:nonlinear}
% ---------------------------------------------------------------------

\begin{proposition}[Nonlinear stationary balance]
\label{prop:T152}
Let $z>0$ and $\nuB>0$ be fixed, let the parameters satisfy the
non-degeneracy conditions of Proposition~\ref{prop:bulk}, so that the
non-conserved collision blocks are invertible in the stationary
elimination problem, and consider a smooth stationary solution as in
Lemma~\ref{lem:stationary-expansion}, with $\rho$ bounded away from zero,
velocity of order one and gradients of order $\delta$. With the nonlinear equilibrium and sources
of Eq.~\eqref{eq:T152},
\begin{equation}
 \bm g-z\rho\bm U=\nabla p+\nabla\!\cdot(\rho\bm U\otimes\bm U)+O_z(\delta^2),
 \qquad p=\cs\rho,
 \label{eq:T152-balance}
\end{equation}
where the constant in $O_z(\delta^2)$ may depend on $z$. If instead the
second-moment equilibrium is $\cs\rho\bm I/\Hz+\rho\bm U\bm U$ (pressure
coefficient corrected, convective part not), the convective term in
Eq.~\eqref{eq:T152-balance} is multiplied by $\Hz(z)$.
\end{proposition}

\begin{proof}
The post-collision stress is the equilibrium $\bm\Pi^{\rm eq}$ plus
$\tfrac12\bm\Pi^S$ plus non-equilibrium and auxiliary contributions. The source $\bm\Pi^S$ is linear in
$\bm F=O(\delta)$; by the invertibility of the non-conserved blocks, the
non-equilibrium part $n_X$ and the auxiliary stress $X^h$, which are
driven by gradients, are $O(\delta)$. Hence
$\bm\Pi^\star=\bm\Pi^{\rm eq}+O(\delta)$ and, by
Eq.~\eqref{eq:F-expansion}, $\bm F=\nabla\!\cdot\bm\Pi^{\rm eq}+O(\delta^2)$.
Multiplying by $\Hz$ and using Lemma~\ref{lem:drag-identity},
$\bm g-z\rho\bm U=\Hz\bm F=\nabla\!\cdot(\Hz\bm\Pi^{\rm eq})+O_z(\delta^2)$,
and $\Hz\bm\Pi^{\rm eq}=\cs\rho\bm I+\rho\bm U\bm U$ by Eq.~\eqref{eq:T152}.
With the alternative equilibrium, $\Hz\bm\Pi^{\rm eq}=\cs\rho\bm I+\Hz\rho\bm U\bm U$.
\end{proof}

Proposition~\ref{prop:T152} is the reason for the scaling~\eqref{eq:T152}.
The exact relaxation of the drag makes the momentum exchanged during one
step, $\bm F$, smaller than the physical balance $\bm g-z\rho\bm U$ by the
factor $\Hz$; every stress that is meant to appear in the stationary
balance must therefore be stored in the equilibrium divided by $\Hz$. For
the pressure this recovers $\eta=\cs/\Hz$ in Eq.~\eqref{eq:eta}.
Eq.~\eqref{eq:T152} extends the same rule to the convective stress and to
the Guo-type sources. Without it, the stationary convective term would be
overestimated by $\Hz\simeq z/2$ in the stiff regime. In the weak-drag
limit $\Hz=1+O(z^2)$ and the distinction disappears
(Section~\ref{subsec:hydro-limit}). Equation~\eqref{eq:T152-balance} is a
first-order statement; viscous terms appear at the next order.

% ---------------------------------------------------------------------
\subsection{Isotropic stationary Brinkman viscosity}
\label{subsec:iso-viscosity}
% ---------------------------------------------------------------------

At second spatial order and in the linearised setting,
Proposition~\ref{prop:bulk} gives $\nu_{\rm stat}(\theta)=\nuB$ for every
orientation and every $z>0$. The mechanism is the stationary elimination
of Lemma~\ref{lem:K}(iii): the coupled block $K(s_m,a_m)$ contributes
to the stationary stress through
$\tfrac12+\bm e_1^{\mathsf T}K(I-K)^{-1}\bm e_1=\tfrac12\Th(s_{{\rm eff},m})$,
so that the stationary response sees only $s_{{\rm eff},m}$, which is
fixed by Eq.~\eqref{eq:bulk-design}, while the dynamics sees the
eigenvalues of $K$.

\SuppBlock{s5_obs_nu_stat}{An independent extraction of $\nu_{\rm stat}$ from the stationary
response of the full $18\times18$ symbol, without using
Proposition~\ref{prop:transverse}, gives $0.1000000$ for $\nuB=0.1$ at
three orientations and four values of $z$ (Numerical
Observation~S3.2 of the Supplemental Material).
}
Exact isotropy of $\nu_{\rm stat}$ does not mean isotropy at all orders:
Appendix~\ref{app:transverse} shows that a transverse force at an oblique orientation
generates a density fluctuation of order $k$ and a longitudinal velocity
of order $k^2$, Eq.~\eqref{eq:A-rho1}, whose angular dependence
$\sin4\theta$ is a lattice effect.

% ---------------------------------------------------------------------
\subsection{Hydrodynamic limit under diffusive scaling}
\label{subsec:hydro-limit}
% ---------------------------------------------------------------------

Let $\varepsilon=\Delta x/L=1/N$ and adopt the diffusive scaling at fixed
Reynolds and Darcy numbers,
\begin{equation}
 \begin{gathered}
 \nabla_{\!L}=\varepsilon\nabla,\qquad
 \partial_{t,L}=\varepsilon^2\partial_t,\qquad
 \bm U_L=\varepsilon\bm u,\\
 \rho=\rho_0+\varepsilon^2\rho_2+\dots,\qquad
 z=\varepsilon^2\zeta,\qquad
 \bm g_L=\varepsilon^3\bm g_3,
 \end{gathered}
 \label{eq:diffusive-scaling}
\end{equation}
with $\nuB$ fixed, where the subscript $L$ denotes lattice quantities.
In this scaling $z\to0$, so that the parameters of \CoSR{} lie on the
small-stiffness branch of Proposition~\ref{prop:small-z}.

\begin{proposition}[Hydrodynamic limit]
\label{prop:hydro-limit}
Assume a homogeneous medium, the scaling~\eqref{eq:diffusive-scaling},
smooth fields and well-prepared initial data (local equilibrium for
$\bm f$, $\bm h=\bm 0$). Then, formally:
\begin{enumerate}
\item the collision of the physical population differs from that of
 \expGuoPp{} by $O(\varepsilon^4)$, and the auxiliary moments remain
 $O(\varepsilon^6)$;
\item up to $O(\varepsilon^3)$ the moments of the physical population
 satisfy
 \begin{equation}
  \nabla\!\cdot\bm u=0,\qquad
  \rho_0(\partial_t\bm u+\bm u\!\cdot\!\nabla\bm u)
  =-\nabla p+\rho_0\nuB\nabla^2\bm u-\zeta\rho_0\bm u+\bm g_3,
  \label{eq:NS-limit}
 \end{equation}
 with $p=\cs\rho_2$ and $\nuB=\cs(\tau_{0}^+-\tfrac12)$,
 $\tau_0^+=\tfrac12+3\nuB$;
\item the auxiliary population does not contribute to
 Eq.~\eqref{eq:NS-limit}.
\end{enumerate}
\end{proposition}

The derivation is given in \AppRefLit{S2}. It proceeds in two
steps. First, all parameters that distinguish \CoSR{} from \expGuoPp{}
are small: $w=z^2/12+O(z^4)=O(\varepsilon^4)$, $a_m=O(\varepsilon^4)$,
$b=O(z^2)=O(\varepsilon^4)$ and $\alpha-\tfrac13=O(z^3)$
(Proposition~\ref{prop:small-z}), while $t+b-\tL=O(z^3)$. Second, the
auxiliary population is driven only by non-equilibrium quantities
(Remark~\ref{rem:structure}), which are $O(\varepsilon^2)$ for the
stress and $O(\varepsilon^3)$ for the odd residual; multiplied by
coupling coefficients of order $\varepsilon^4$, they keep $\bm h$ at
$O(\varepsilon^6)$, and its feedback on $\bm f$ at $O(\varepsilon^{10})$.
The standard Chapman--Enskog analysis of the TRT with Guo
forcing~\cite{JunkKlarLuo2005,Ginzburg2008Brinkman,GuoZhengShi2002}
then applies to the physical population up to $O(\varepsilon^3)$. The
nonlinear coefficient $1/\Hz=1+O(\varepsilon^4)$ is invisible at this
order: Eq.~\eqref{eq:T152} is required by finite-stiffness stationary
consistency (Proposition~\ref{prop:T152}), not by the diffusive limit.

\SuppBlock{s5_obs_hydro}{A numerical check of the diffusive limit on the full symbol is reported
in Numerical Observation~S3.3 of the Supplemental
Material.
}
% ---------------------------------------------------------------------
The viscosity preserved here is the stationary coefficient.
For weak drag the dynamic coefficient differs from $\nuB$ by
$(3\nuB^2-\tfrac1{12})z+o(z)$ for the three schemes
(Proposition~S2.1 in the Supplemental Material).

% =====================================================================
\section{Semi-infinite wall matching}
\label{sec:wall}
% =====================================================================

This section makes precise the wall target of
Section~\ref{subsec:inverse-design}: the deficits $\mathcal D_0$ and
$\mathcal D_{45}$, their exact semi-infinite computation, the matching
equations that define $(\alpha,b)$, and the status of their solution.
We stress at the outset that the target is the \emph{discrete} stationary
wall flux of the reference TRT scheme, not the continuous Brinkman
solution; these are different properties
(Section~\ref{subsec:subgrid-limitations}).
Figure~\ref{fig:walls} summarises the boundary treatment and the matching
problem. The halfway bounce-back is the simplest of the link-wise
closures analysed by Ginzburg and d'Humi\`eres~\cite{GinzburgDHumieres2003};
it is applied identically to $\bm f$ and $\bm h$, and only the physical
population receives the moving-wall correction of
Section~\ref{subsec:complete}.

\begin{figure}[!t]
\centering
\resizebox{0.95\textwidth}{!}{% Boundary treatment and semi-infinite wall matching of CoSR-LBM v1.0 (TikZ, included by sections/07_wall_matching.tex).
% Conventions of cosr_lbm.py: halfway bounce-back f_i(x,t+1) = f*_{opp(i)}(x,t), same for h; moving wall: correction
% +2 f_i^{eq,-}(rho0,u_w) (j = rho0 u_w, Q = alpha rho0 u_w) on f only; solid nodes carry no auxiliary population.
\begin{tikzpicture}[font=\normalsize,
  fl/.style={circle, fill=black, inner sep=1.4pt},
  so/.style={circle, draw=black!50, fill=white, inner sep=1.4pt},
  af/.style={-{Stealth[length=2.2mm]}, thick},
  ah/.style={-{Stealth[length=2.2mm]}, thick, densely dashed},
  wall/.style={draw=black, very thick},
  hatch/.style={pattern=north east lines, pattern color=black!35},
  lab/.style={inner sep=1pt, font=\small},
  pcap/.style={font=\normalsize}]
 % ================= (a) fixed axial wall =================
 \begin{scope}[shift={(0,0)}]
  \fill[hatch] (-2.4,-0.5) rectangle (2.4,-1.3); \draw[wall] (-2.4,-0.5) -- (2.4,-0.5);
  \foreach \x in {-2,...,2} {\node[so] at (\x,-1) {}; \node[fl] at (\x,0) {}; \node[fl] at (\x,1) {};}
  \node[lab, anchor=west] at (2.5,0) {$n=0$}; \node[lab, anchor=west] at (2.5,1) {$n=1$};
  % f: outgoing (-1,-1) at node (-1,0), reflected (1,1)
  \draw[af] (-1,0) -- (-1.45,-0.45); \draw[af] (-1.45,-0.45) to[bend right=50] (-1.08,-0.04);
  \node[lab, anchor=south east] at (-1.15,0.12) {$f^\star_{\bar\imath}\mapsto f_i$};
  % h: outgoing (0,-1) at node (1,0), reflected (0,1)
  \draw[ah] (1,0) -- (1,-0.47); \draw[ah] (1,-0.47) to[bend right=70] (1.06,-0.06);
  \node[lab, anchor=south west] at (1.12,0.12) {$h^\star_{\bar\imath}\mapsto h_i$};
  \node[pcap, align=center] at (0,-2.05) {$f_i(\bm x_f,t{+}1)=f^\star_{\bar\imath}(\bm x_f,t)$\\ $h_i(\bm x_f,t{+}1)=h^\star_{\bar\imath}(\bm x_f,t)$};
  \node[pcap] at (0,-3.0) {(a) fixed axial wall, $\ell_0=1$};
 \end{scope}
 % ================= (b) diagonal wall =================
 \begin{scope}[shift={(7.5,0.35)}, scale=0.78]
  \fill[hatch] (-2.4,-1.9) -- (1.9,2.4) -- (-2.4,2.4) -- cycle; \draw[wall] (-2.4,-1.9) -- (1.9,2.4);
  \foreach \x in {-2,...,2} \foreach \y in {-2,...,2} {
    \pgfmathtruncatemacro{\d}{\x-\y}
    \ifnum\d<0 \node[so] at (\x,\y) {}; \else \node[fl] at (\x,\y) {}; \fi }
  \foreach \k in {0,1,2} {\draw[black!45, densely dotted] (-2.3+\k,-2.3) -- (2.3,2.3-\k);
     \node[lab, anchor=west] at (2.35,2.3-\k) {$n=\k$};}
  % link crossing one layer: c = (-1,0) at node (1,1)
  \draw[af] (1,1) -- (0.55,1); \draw[af] (0.55,1) to[bend left=60] (0.95,1.06);
  % normal links +-(1,-1): Delta n = +-2
  \draw[af, black!55] (-1,-1) -- (0,-2);
  \node[lab, anchor=north west] at (0.15,-2.3) {$\pm(1,-1)$: $\Delta n=\pm2$};
  \node[pcap, align=center] at (0.3,-3.5) {(b) diagonal wall, layers $x-y=\text{const}$,\\ spacing $\ell_{45}=1/\sqrt2$};
 \end{scope}
 % ================= (c) moving wall =================
 \begin{scope}[shift={(0,-6.8)}]
  \fill[hatch] (-2.4,1.5) rectangle (2.4,2.3); \draw[wall] (-2.4,1.5) -- (2.4,1.5);
  \foreach \x in {-2,...,2} {\node[so] at (\x,2) {}; \node[fl] at (\x,1) {}; \node[fl] at (\x,0) {};}
  \draw[-{Stealth[length=2.6mm]}, very thick] (-1.6,2.65) -- (0.4,2.65) node[right] {$\bm u_w$};
  % f: diagonal link c = (-1,1) towards the moving wall, returned as (1,-1): c_i . u_w != 0, the correction acts
  \draw[af] (-1,1) -- (-1.47,1.47); \draw[af] (-1.47,1.47) to[bend left=45] (-0.95,1.08);
  \node[lab, anchor=north] at (-1,0.72) {$\bm f$: corrected};
  % h: same diagonal link, plain bounce-back
  \draw[ah] (1,1) -- (0.53,1.47); \draw[ah] (0.53,1.47) to[bend left=45] (1.05,1.08);
  \node[lab, anchor=north] at (1,0.72) {$\bm h$: plain};
  \node[pcap, align=center] at (0,-0.75) {$f_i=f^\star_{\bar\imath}+2f^{{\rm eq},-}_i(\rho_0,\bm u_w)$\\ $\bm j=\rho_0\bm u_w$,\ $\bm Q=\alpha\rho_0\bm u_w$;\quad $h_i=h^\star_{\bar\imath}$};
  \node[pcap] at (0,-1.85) {(c) moving wall: correction on $\bm f$ only};
 \end{scope}
 % ================= (d) semi-infinite deficit =================
 \begin{scope}[shift={(5.6,-7.9)}]
  \fill[hatch] (-0.5,0) rectangle (0,2.4); \draw[wall] (0,0) -- (0,2.4);
  \draw[-{Stealth[length=2mm]}] (0,0) -- (4.4,0) node[right, lab] {$n$};
  \draw[-{Stealth[length=2mm]}] (0,0) -- (0,2.6) node[left, lab] {$zJ_n/g$};
  \draw[black!50, dashed] (0,1.8) -- (4.25,1.8) node[right, lab] {$1$};
  \foreach \n/\v in {0/0.62,1/1.30,2/1.62,3/1.74,4/1.78,5/1.795,6/1.80} {
    \fill[black!15] (0.15+0.58*\n,\v) rectangle (0.57+0.58*\n,1.8);
    \fill[black!70] (0.15+0.58*\n,0) rectangle (0.57+0.58*\n,\v);
    \node[lab, below] at (0.36+0.58*\n,0) {\n};}
  \node[lab, anchor=south] at (2.6,2.85) {light grey: $\mathcal D_\phi=\sum_{n\ge0}\bigl(1-zJ_n/g\bigr)$};
  \node[pcap, align=center] at (2.2,-0.95) {$\mathcal D_\phi^{\rm CoSR}(\alpha,b)=\mathcal D_\phi^{\rm TRT}$, $\phi=0,45^\circ$ $\Rightarrow(\alpha,b)$};
  \node[pcap] at (2.2,-1.65) {(d) semi-infinite wall deficit and matching};
 \end{scope}
\end{tikzpicture}}
\caption{Boundary treatment and semi-infinite wall matching of \CoSR{}.
Filled circles: fluid nodes; open circles: solid nodes, which carry no
auxiliary population; solid arrows: $\bm f$; dashed arrows: $\bm h$.
(a) Fixed axial wall: halfway bounce-back of both populations, layer
spacing $\ell_0=1$. (b) Diagonal wall: layers $x-y=\text{const}$ with
spacing $\ell_{45}=1/\sqrt2$; the links $\pm(1,-1)$ are normal to the wall
and carry no tangential momentum. (c) Moving wall: the
velocity-dependent correction is applied to $\bm f$ only, $\bm h$ follows
the plain bounce-back; it vanishes on the links normal to the wall
($\bm c_i\cdot\bm u_w=0$) and injects tangential momentum through the
diagonal links shown. (d) Wall-flux deficit~\eqref{eq:deficit}
(schematic) and the inverse matching that defines $(\alpha,b)$.}
\label{fig:walls}
\end{figure}

% ---------------------------------------------------------------------
The axial and diagonal layer reductions give a stationary matrix pencil.
Its decaying modes, with amplitudes fixed by halfway bounce-back, determine
the flux deficit by geometric summation. The matrix pencil, the mode
selection and the boundary system are given in
Appendix~\ref{app:wall-reduction}.

\subsection{Wall-flux deficit and reference TRT target}
\label{subsec:deficit}
% ---------------------------------------------------------------------

\begin{definition}[Wall-flux deficit]
\label{def:deficit}
Let $J_n$ be the tangential mass flux transported by the post-collision
physical populations of layer $n$ along the links that are actually
streamed (reflected links excluded). The wall-flux deficit is
\begin{equation}
 \mathcal D_\phi=\sum_{n\ge0}\Bigl(1-\frac{z\,J_n}{g}\Bigr),\qquad\phi\in\{0,45^\circ\},
 \label{eq:deficit}
\end{equation}
measured in layers. Equivalently, in a channel of $N$ layers bounded by
two such walls, the total transported flux is
$J=\tfrac gz\bigl(N-2\mathcal D_\phi\bigr)$ up to exponentially small
terms in $N$.
\end{definition}

With this normalisation, the continuous Brinkman solution has the
deficit $\delta/\ell_\phi$, i.e.\ $\sqrt{\nuB/z}$ for $\phi=0$ and
$\sqrt{2\nuB/z}$ for $\phi=45^\circ$. The semi-infinite computation of
Section~\ref{subsec:semi-infinite} gives $\mathcal D_\phi$ in closed form
in terms of the decaying eigenvectors, the closure amplitudes and the
geometric series $\sum_n\mu^n$, so that the deficit is exact and requires
no channel simulation. We checked that it reproduces the channel value
$(N-zJ/g)/2$ for $N=200$ to $5\times10^{-14}$ in both orientations.

The reference values are those of the trapezoidal TRT scheme of Guo et
al.\ with $\tau_+=\tfrac12+3\nuB$ and $\Lambda=3/16$. For single-population
TRT collisions the stationary problem is classical: the exact recurrence
equations of TRT Brinkman schemes in axial and diagonal channels, their
apparent viscosity and their bounce-back closure relations were derived
by Ginzburg~\cite{Ginzburg2008Brinkman}, and exact discrete channel
solutions with several wall closures were given by Ginzburg, Silva and
Talon~\cite{GinzburgSilvaTalon2015,SilvaTalonGinzburg2017}. Building on
these analyses, we express the semi-infinite wall deficit in a compact
form, in terms of the collision factors, which is the form needed for
the inverse parameter determination of \CoSR{}.

\begin{lemma}[Wall deficit of a TRT collision]
\label{lem:trt-deficit}
Consider a single-population TRT collision with momentum factor
$A\in(-1,1)$, $B=(1-A)/z$, stress factor $s$, odd factor $t$ and odd
equilibrium ratio $\beta\in(0,1)$ in the reduced sector
($\beta=\beta_\phi$), with $s,t\in(-1,1)$. Then its semi-infinite
wall-flux deficit is
\begin{equation}
 \mathcal D_\beta=\frac{\beta\,\Th(A)}2\,\frac{1-\kappa}{1+\kappa}
 =\frac{\beta\,\Th(A)}2\sqrt{\frac{\Th(s)}{\beta\Th(A)+(1-\beta)\Th(t)}},
 \label{eq:trt-deficit}
\end{equation}
where $\kappa$ is defined in the proof. With the stationary budget
$X=\Th(A)\Th(s)$ and $\Lambda=\tfrac14\Th(s)\Th(t)$,
\begin{equation}
 \mathcal D_\beta=\frac{\beta X}{2\sqrt{\beta X+4(1-\beta)\Lambda}} .
 \label{eq:trt-deficit-X}
\end{equation}
\end{lemma}

The proof (Appendix~\ref{app:matching}) reduces the sector to the three moments
$j=y_0+y_++y_-$, $q=y_++y_-$ and $p=y_+-y_-$, eliminates the in-layer
component, solves the two-term recurrence for the moving components and
closes it with the bounce-back condition; the deficit then follows from
the global stationary momentum balance. In Eq.~\eqref{eq:trt-deficit-X}
the three collision factors enter only through $X$ and $\Lambda$.

\begin{corollary}[Stationary wall-deficit equivalence]
\label{cor:deficit-equivalence}
Two TRT collisions with the same stationary budget $X$, the same
$\Lambda$ and the same odd ratio $\beta$ have the same semi-infinite
wall deficit. In particular, Guo's TRT and \expGuoPp{} have
$X=12\nuB/z$, $\Lambda=3/16$ and $\beta_0=\tfrac13$, $\beta_{45}=\tfrac23$,
hence identical deficits for every $z>0$ and $\nuB>0$:
\begin{equation}
 \mathcal D_0^{\rm Guo}=\frac{2\nuB/z}{\sqrt{4\nuB/z+1/2}},\qquad
 \mathcal D_{45}^{\rm Guo}=\frac{4\nuB/z}{\sqrt{8\nuB/z+1/4}} .
 \label{eq:guo-targets}
\end{equation}
\end{corollary}

\begin{proof}
Eq.~\eqref{eq:trt-deficit-X} depends on $(A,s,t)$ only through $X$ and
$\Lambda$. For Guo, $\Th(A)=2/z$ and $\Th(s)=6\nuB$; for \expGuoPp{},
$\Th(A)=2\Hz/z$ and $\Th(s)=6\nuB/\Hz$; both give $X=12\nuB/z$.
Eq.~\eqref{eq:guo-targets} is Eq.~\eqref{eq:trt-deficit-X} with
$\Lambda=3/16$.
\end{proof}

For Guo's scheme in the axial orientation, Eq.~\eqref{eq:guo-targets} can
also be obtained from the exact channel solution of Silva, Talon and
Ginzburg~\cite[Eqs.~(37)--(42) and Table~2, BF scheme with bounce-back]{SilvaTalonGinzburg2017}:
the perturbation of the Darcy profile obeys
$v_n=\chi(v_{n+1}-2v_n+v_{n-1})$ with $\chi=x+(8\Lambda-3)/12$,
$x=\nuB/z$, and summing the decaying solution closed by their
bounce-back coefficients over a half-space gives
$\mathcal D_0=2x/\sqrt{4x+8\Lambda/3}$ for every $\Lambda$, which is
Eq.~\eqref{eq:trt-deficit-X} with $\beta=\tfrac13$, $X=12x$ (we checked
this identity symbolically). The axial target is therefore a consequence
of known stationary results. What Lemma~\ref{lem:trt-deficit} adds is
the dependence on $(A,s,t)$ through $X$ and $\Lambda$ only, for both
orientations, which yields Corollary~\ref{cor:deficit-equivalence} and
the stiff-limit closure used below.

The equivalence concerns the integrated deficits; nodal values, spatial
roots and transients of the two schemes differ. Equations
\eqref{eq:trt-deficit}--\eqref{eq:guo-targets} agree with the general
semi-infinite computation to $10^{-12}$ relative accuracy or better for
$\nuB\in\{0.01,0.1,0.5\}$ and $z\in[10^{-2},10^3]$. They also make the
sub-grid behaviour explicit: as $z\to\infty$,
$\mathcal D_0^{\rm Guo}\simeq2\sqrt2\,\nuB/z$ and
$\mathcal D_{45}^{\rm Guo}\simeq8\nuB/z$, whereas the continuous deficits
decay as $\sqrt{\nuB/z}$ and $\sqrt{2\nuB/z}$; the ratio of discrete to
continuous deficit is $O(z^{-1/2})$ (Section~\ref{subsec:subgrid-limitations}).

% ---------------------------------------------------------------------
\subsection{Inverse matching equations}
\label{subsec:matching-equations}
% ---------------------------------------------------------------------

For given $(z,\nuB)$ and blending fraction $w$, let
$\mathcal D_\phi^{\rm CoSR}(w;\alpha,b)$ denote the deficit of \CoSR{}
with all other parameters fixed by Sections~\ref{subsec:inverse-design}
and~\ref{subsec:blending}; in the reduced problem the odd ratios are
$\beta_0=\alpha$ and $\beta_{45}=1-\alpha$. The matching system is
\begin{equation}
 \mathbf F(\alpha,b;w)=
 \begin{pmatrix}
 \mathcal D_0^{\rm CoSR}(w;\alpha,b)-\mathcal D_0^{\rm Guo}\\
 \mathcal D_{45}^{\rm CoSR}(w;\alpha,b)-\mathcal D_{45}^{\rm Guo}
 \end{pmatrix}=\bm 0,
 \qquad w=w(z)=1-\frac1{\Hz(z)} .
 \label{eq:F-matching}
\end{equation}
At $w=0$ the auxiliary population is decoupled and, with
$(\alpha,b)=(\tfrac13,0)$, \CoSR{} reduces to \expGuoPp{}
(Remark~\ref{rem:structure}). By
Corollary~\ref{cor:deficit-equivalence}, $\mathbf F(\tfrac13,0;0)=\bm 0$
exactly, for every $z>0$ and $\nuB>0$ (numerically
$|\mathbf F|\le3\times10^{-14}$). The TRT point is therefore an exact
solution at $w=0$, and the
system~\eqref{eq:F-matching} is solved by continuation in $w$ from $0$
to $w(z)$ at fixed $(z,\nuB)$.

% ---------------------------------------------------------------------
\subsection{Small- and large-stiffness branches}
\label{subsec:branches}
% ---------------------------------------------------------------------

The analytic results on the solution branch are those of
Propositions~\ref{prop:small-z} and~\ref{prop:stiff}, proved in
Appendix~\ref{app:matching}. In the resolved limit the deficits are singular:
as $z\to0$ the hydrodynamic root is double at $\mu=1$ and
$\mathcal D_\phi\sim\sqrt{d_\phi}/\sqrt z$, with $d_0=\nuB$,
$d_{45}=2\nuB$. Writing $r=\sqrt z$, the factorisation
\begin{equation}
 \det(P-\mu R)\big|_{r=0}=-\tfrac12(1+s_0)\,\mu(\mu-1)^2,
 \qquad s_0=\frac{6\nuB-1}{6\nuB+1},
 \label{eq:pencil-factorisation}
\end{equation}
with one-dimensional kernels, shows that $r\,\mathcal D_\phi$ is analytic
in $(r,\alpha,b,w)$ near the reference point. At $w=0$, Lemma~\ref{lem:trt-deficit}
gives the deficit explicitly for any odd ratio and odd factor,
\begin{equation}
 \mathcal D_\beta\big|_{w=0}=\frac{\sqrt{d_\phi}}r
 \Bigl[1+\frac{r^2(1-\beta)\Th(t)}{2\Hz\beta}\Bigr]^{-1/2},
 \label{eq:deficit-w0}
\end{equation}
from which the derivatives at the reference point follow. Since
$w=O(r^4)$, the matching residual is $O(r^5)$; with
$\alpha=\tfrac13+r^4\xi$, $b=r^4\chi$,
$r^{-5}\mathbf F=J_0(\xi,\chi-t_0/12)^{\mathsf T}+O(r^2)$ with an
invertible $J_0$, which gives Eq.~\eqref{eq:small-z}. The coefficient
$t_0/12$ of $b$ is the first-order compensation of the change $-w\tL$ of
the odd factor, $b=w\tL+O(z^3)$.

In the stiff limit the unscaled deficits have finite limits. In the
variables $(\bm f,\bm r=\bm f+\bm h)$, with $A=t=s_m=0$, $a_m=-\tfrac12$
and $(\beta,b)$ free,
\begin{equation}
 \mathcal D_{\beta,\infty}=\frac\beta4-\frac b2\,\beta(1-\beta),
 \label{eq:stiff-deficit}
\end{equation}
and with $\beta_0=\alpha$, $\beta_{45}=1-\alpha$ and vanishing Guo
targets, the limit matching system has the unique solution
$(\alpha,b)=(\tfrac12,1)$, with Jacobian
\begin{equation}
 J_\infty=\begin{pmatrix}\tfrac14&-\tfrac18\\[2pt]-\tfrac14&-\tfrac18\end{pmatrix},
 \qquad\det J_\infty=-\frac1{16},\qquad\operatorname{cond}_2(J_\infty)=2,
 \label{eq:J-infinity}
\end{equation}
which gives Proposition~\ref{prop:stiff} and Eq.~\eqref{eq:stiff-rates}.
The finite-difference Jacobian of the exact deficits at $z=10^5$,
$\nuB=0.1$, is $\bigl(\begin{smallmatrix}0.24999&-0.125\\-0.24999&-0.125\end{smallmatrix}\bigr)$.

% ---------------------------------------------------------------------
\subsection{Numerical continuation and conditioning}
\label{subsec:continuation}
% ---------------------------------------------------------------------

\SuppBlock{s7_solver}{Equation~\eqref{eq:F-matching} is solved by a predictor--corrector
continuation in $w$ with a Newton-type corrector (algorithmic details in
Section~S4 of the Supplemental Material).
}Figure~S1 in the Supplemental Material shows the resulting parameters for three
viscosities. The limits of $\alpha$ are $\tfrac13$ and $\tfrac12$,
and $b$ approaches one on the stiff branch. For $\nuB=0.5$,
$t_0<0$ and $b$ is negative at small $z$, in agreement with
Proposition~\ref{prop:small-z}.

\SuppBlock{s7_obs_matching}{\begin{observation}[Matching campaign]
\label{obs:matching-main}
For $159$ configurations, ten viscosities $\nuB\in[0.01,0.5]$ and
$z\in[10^{-3},3000]$, the continuation reaches $w(z)$ in every case,
with $\tfrac13-10^{-7}\le\alpha<\tfrac12$ and $-0.16\le b<1$ in the
archived results. On the stiff branch
$b$ tends to one for every $\nuB$. The conditioning of the system and
the finite-channel checks are reported in Numerical
Observation~S4.1 of the Supplemental Material.
\end{observation}
}
The existence of the branch is therefore proven near $z=0$ and near
$z=\infty$, and established numerically in between; the connection of the
two local branches into a single branch for all $z>0$ is not proven.

% ---------------------------------------------------------------------
\subsection{Sub-grid wall-flux limitations}
\label{subsec:subgrid-limitations}
% ---------------------------------------------------------------------

Matching the deficits of the reference TRT is a modelling choice. When
the Brinkman layer is sub-grid, $\delta\ll\ell_\phi$, the continuous
deficit $\delta/\ell_\phi$ and the deficit computed from nodal values of
the continuous profile differ by a quadrature effect of the unresolved
layer, and the standard TRT lies between the two; by
Eq.~\eqref{eq:guo-targets}, its deficit decays as $z^{-1}$ while the
continuous one decays as $z^{-1/2}$. We also tested
the alternative target given by the continuous
deficit: it makes the integrated flux exact in both orientations, but at
the price of a nodal profile several times less accurate than that of
Guo's scheme. Within the architecture of this paper, with halfway
bounce-back for both populations and a common face-flux definition, no
choice of $(\alpha,b)$ made both quantities exact in the tested sub-grid
cases; we do not claim that this is a general impossibility. The present
choice inherits the well-understood compromise of the TRT with
$\Lambda=3/16$ and adds to it the kinetic damping of
Section~\ref{sec:spectral}. Exactness with respect to the continuous
Brinkman solution is not claimed. The wall matching constrains the
discrete tangential flux deficit in steady flow invariant along the wall
and leaves the wall-normal response at nonzero tangential wavenumber
unconstrained. Moving walls, for which the reflected
links carry a prescribed momentum, are discussed separately in
Section~\ref{sec:discussion}.

% =====================================================================
\section{Spectral analysis}
\label{sec:spectral}
% =====================================================================

This section proves that \CoSR{} escapes the obstruction of
Section~\ref{sec:obstruction}: on the stiff branch of the parameters,
the kinetic spectral radius tends to zero like $z^{-1/2}$, two steps of
the scheme contract the kinetic sector by a factor $O(z^{-1})$, and the
spectral separation of Assumption~\ref{ass:separation} holds uniformly in
$\bm k$ for $z$ large enough. The proof rests on an exact algebraic
structure of the limit symbol, $G_\infty^3=G_\infty^2$. Throughout, $G(\bm k,z)$
denotes the linear one-step symbol of \CoSR{} acting on
$(\bm f,\bm h)\in\mathbb C^{18}$ with the Euclidean norm; changing the
(fixed) basis changes the constants, not the orders.

% ---------------------------------------------------------------------
\subsection{Parameters on the stiff branch}
\label{subsec:stiff-parameters}
% ---------------------------------------------------------------------

\begin{lemma}[Stiff-limit expansion of the parameters]
\label{lem:stiff-parameters}
On the branch of Proposition~\ref{prop:stiff}, as $z\to\infty$,
\begin{equation}
 \begin{gathered}
 A=e^{-z},\qquad \eta=\frac{2\cs}{z}+O(e^{-z}),\qquad
 w=1-\frac2z+O(e^{-z}),\\
 t=\frac2z+O(z^{-2}),\qquad r_s=-\frac2z+O(z^{-2}),\\
 s_m=-\frac2z+O(z^{-2}),\qquad a_m=-\frac12+O(z^{-1}),\\
 \alpha=\frac12+O(z^{-1}),\qquad b=1+O(z^{-1}).
 \end{gathered}
 \label{eq:stiff-parameters}
\end{equation}
\end{lemma}

\begin{proof}
$\Hz=\tfrac z2\coth\tfrac z2=\tfrac z2+O(ze^{-z})$ gives $\eta$ and $w$.
From Eq.~\eqref{eq:ref-trt}, $\tau_{\rm ref}-\tfrac12=3\nuB/\Hz$, so
$\sref=-1+O(z^{-1})$ and $\tL=1-1/\tau_-=1+O(z^{-1})$; then
$t=\tL/\Hz$ and $r_s=\sref/\Hz$. Since $\alpha$ stays away from $0$
and $1$ (Eq.~\eqref{eq:stiff-rates}), Eq.~\eqref{eq:bulk-design} gives
$s_{{\rm eff},m}=-1+O(z^{-1})$, hence $s_m=s_{{\rm eff},m}/\Hz$ and
$a_m=ws_{{\rm eff},m}/(1-ws_{{\rm eff},m})=-\tfrac12+O(z^{-1})$. The last
line is Eq.~\eqref{eq:stiff-rates}.
\end{proof}

For $\nuB=0.1$ the computed branch gives $zt=1.998$, $zr_s=-1.998$,
$zs_{xy}=-1.999$, $z(\alpha-\tfrac12)=-0.835$ and $z(b-1)=-5.13$ at
$z=3000$.

% ---------------------------------------------------------------------
\subsection{Nilpotent structure of the limit symbol}
\label{subsec:limit-symbol}
% ---------------------------------------------------------------------

Let $\bm e_0$ be the population vector of the rest velocity,
$(\bm e_0)_i=\delta_{i0}$, and $\bm 1=(1,\dots,1)^{\mathsf T}$. Define
the rank-one projector and the coupling matrix
\begin{equation}
 P=\bm e_0\bm 1^{\mathsf T},\qquad
 K=\mathsf M^{-1}\,\widehat K\,\mathsf M,
 \label{eq:P-K}
\end{equation}
where $\widehat K$ acts in the moment basis~\eqref{eq:moments} by
$(D,P_{xy})\mapsto-\tfrac12(D,P_{xy})$, $\bm Q\mapsto\bm Q-\tfrac12\bm j$,
and annihilates $\rho$, $T$ and $R$ (and maps $\bm j$ only through the
$\bm Q$-row). Thus $P\bm f$ is the pure density of $\bm f$ placed on the
rest population, and $K\bm r$ depends only on the moments
$\bm j,D,P_{xy},\bm Q$ of $\bm r$.

\begin{lemma}[Limit collision]
\label{lem:limit-collision}
Let $C_\infty$ be the linear \CoSR{} collision with the limit values of
Eq.~\eqref{eq:stiff-parameters} ($A=\eta=t=r_s=s_m=0$, $a_m=-\tfrac12$,
$\alpha=\tfrac12$, $b=1$). In the variables $(\bm f,\bm r)$ with
$\bm r=\bm f+\bm h$,
\begin{equation}
 \bm f^\star=P\bm f+K\bm r,\qquad \bm r^\star=P\bm f .
 \label{eq:limit-collision}
\end{equation}
Moreover $P^2=P$, $KP=0$ and $S(\bm k)P=P$ for every $\bm k$.
\end{lemma}

\begin{proof}
With these values, Eqs.~\eqref{eq:f-update}--\eqref{eq:h-update} give
for $\bm f^\star$: $\rho^\star=\rho$, $\bm j^\star=\bm 0$,
$T^\star=R^\star=0$ (since $\eta=0$ and $r_s=0$),
$X^\star=-\tfrac12(X+X^h)=-\tfrac12X_r$ for $X\in\{D,P_{xy}\}$, and
$\bm Q^\star=\Res=\bm Q_r-\tfrac12\bm j_r$; for $\bm h^\star$: zero
density, momentum, $T$ and $R$, $X^{h\star}=\tfrac12X_r$ and
$\bm Q^{h\star}=-\Res$. Adding, $\bm r^\star$ has density $\rho(\bm f)$
and no other moment, i.e.\ $\bm r^\star=P\bm f$, while
$\bm f^\star-P\bm f$ has exactly the moments of $K\bm r$.
$P^2=P$ because $\bm 1^{\mathsf T}\bm e_0=1$; $KP=0$ because $\bm e_0$ has
no moment other than density; $SP=P$ because the rest population is not
streamed.
\end{proof}

Since streaming acts identically on $\bm f$ and $\bm h$, it acts
identically on $\bm r$, and the limit symbol in the variables
$(\bm f,\bm r)$ is
\begin{equation}
 G_\infty(\bm k)=\begin{pmatrix}P&S(\bm k)K\\ P&0\end{pmatrix}.
 \label{eq:G-infinity}
\end{equation}

\begin{proposition}[Two-step structure of the limit symbol]
\label{prop:Ginf}
For every $\bm k$, $G_\infty^3=G_\infty^2$. Consequently
$E=G_\infty^2$ is a projector of rank one, $N=G_\infty-G_\infty^2$
satisfies $N^2=0$ and $EN=NE=0$, and
\begin{equation}
 \begin{gathered}
 G_\infty=E+N,\qquad
 E=\bm u\bm v^{\mathsf T},\\
 \bm u=\begin{pmatrix}\bm e_0\\ \bm e_0\end{pmatrix},\quad
 \bm v^{\mathsf T}=\bigl(\bm 1^{\mathsf T},\ \bm 1^{\mathsf T}S(\bm k)K\bigr),
 \quad\bm v^{\mathsf T}\bm u=1 .
 \end{gathered}
 \label{eq:E-N}
\end{equation}
In particular $\sigma(G_\infty)=\{0,1\}$, the eigenvalue $1$ is
algebraically simple with spectral projector $E$, and
$G_\infty^2(I-E)=0$.
\end{proposition}

\begin{proof}
Using $P^2=P$, $KP=0$ and $SP=P$,
$G_\infty^2=\bigl(\begin{smallmatrix}P+SKP&PSK\\P&PSK\end{smallmatrix}\bigr)
=\bigl(\begin{smallmatrix}P&PSK\\P&PSK\end{smallmatrix}\bigr)$, and
$G_\infty^3=G_\infty^2G_\infty
=\bigl(\begin{smallmatrix}P^2+PSKP&PSK\\P^2+PSKP&PSK\end{smallmatrix}\bigr)=G_\infty^2$.
Since $P=\bm e_0\bm 1^{\mathsf T}$, both block rows of $G_\infty^2$
equal $\bm e_0\bigl(\bm 1^{\mathsf T},\bm 1^{\mathsf T}SK\bigr)$, which is
$\bm u\bm v^{\mathsf T}$; $\bm v^{\mathsf T}\bm u=1+\bm 1^{\mathsf T}SK\bm e_0=1$.
Then $E^2=G_\infty^4=G_\infty^2=E$, $G_\infty E=EG_\infty=E$, hence
$EN=NE=E-E=0$ and $N^2=G_\infty^2-2E+E=0$.
\end{proof}

Proposition~\ref{prop:Ginf} concerns the complete collision--streaming
symbol, not only the local blocks: in the stiff limit, any perturbation
is reduced in two steps to a pure density placed on the rest population,
whatever its wavenumber. The identity was also checked numerically on a
$24\times24$ grid of the Brillouin zone (residual $0$, rank of
$G_\infty^2$ equal to one at every point).

% ---------------------------------------------------------------------
\subsection{Uniform spectral separation in the stiff regime}
\label{subsec:separation}
% ---------------------------------------------------------------------

\begin{lemma}[Uniform convergence to the limit symbol]
\label{lem:G-Ginf}
There are $z_0$ and $C_1$ such that, for $z\ge z_0$ on the stiff branch,
$\sup_{\bm k}\|G(\bm k,z)-G_\infty(\bm k)\|\le C_1/z$.
\end{lemma}

\begin{proof}
$G(\bm k,z)-G_\infty(\bm k)=\diag(S,S)\,[C(z)-C_\infty]$ in the variables
$(\bm f,\bm h)$, and $S(\bm k)$ is unitary. The entries of $C(z)-C_\infty$
are linear combinations, with coefficients independent of $\bm k$, of the
deviations of the parameters from their limits, all $O(z^{-1})$ by
Lemma~\ref{lem:stiff-parameters}.
\end{proof}

For $\nuB=0.1$, $z\sup_{\bm k}\|G-G_\infty\|=9.11$, $9.28$, $9.34$ and
$9.36$ at $z=100$, $300$, $1000$ and $3000$.

Let $\Gamma_0=\{|\lambda|=\tfrac13\}$, $\Gamma_1=\{|\lambda-1|=\tfrac13\}$
and $\Omega=\{\lambda:|\lambda|\ge\tfrac13,\ |\lambda-1|\ge\tfrac13\}$. By
Proposition~\ref{prop:Ginf}, for $\lambda\notin\{0,1\}$,
\begin{equation}
 (\lambda-G_\infty)^{-1}=\frac{E}{\lambda-1}+\frac{I-E}{\lambda}+\frac{N}{\lambda^2},
 \label{eq:resolvent-inf}
\end{equation}
so that, on $\Omega$,
$\|(\lambda-G_\infty(\bm k))^{-1}\|\le c_\star:=\sup_{\bm k}\bigl(3\|E\|+3\|I-E\|+9\|N\|\bigr)<\infty$,
the supremum being finite because $E(\bm k)$ and $N(\bm k)$ are
continuous on the compact Brillouin zone.

\begin{theorem}[Uniform spectral separation]
\label{thm:separation}
Let $z\ge z_0$ be such that $C_1/z\le1/(2c_\star)$. Then, for every
$\bm k$, $G(\bm k,z)$ has exactly one eigenvalue $\lambda_\rho(\bm k)$,
algebraically simple, in $\{|\lambda-1|<\tfrac13\}$, and all its other
eigenvalues lie in $\{|\lambda|<\tfrac13\}$. In particular
Assumption~\ref{ass:separation} holds with $\gamma\ge\tfrac13$, and the
Riesz projectors~\cite{Kato1995}
\begin{equation}
 \Pi_\rho=\frac1{2\pi\ii}\oint_{\Gamma_1}(\lambda-G)^{-1}\dd\lambda,\qquad
 \Pi_{\rm kin}=\frac1{2\pi\ii}\oint_{\Gamma_0}(\lambda-G)^{-1}\dd\lambda=I-\Pi_\rho
 \label{eq:riesz}
\end{equation}
satisfy $\sup_{\bm k}\|\Pi_{\rm kin}-(I-E)\|\le C_2/z$.
\end{theorem}

\begin{proof}
For $\vartheta\in[0,1]$ let $G_\vartheta=G_\infty+\vartheta(G-G_\infty)$.
For $\lambda\in\Omega$,
$\lambda-G_\vartheta=(\lambda-G_\infty)\bigl[I-\vartheta(\lambda-G_\infty)^{-1}(G-G_\infty)\bigr]$,
and since $\vartheta\,c_\star C_1/z\le\tfrac12$ the bracket is invertible by
a Neumann series, with $\|(\lambda-G_\vartheta)^{-1}\|\le2c_\star$. Hence
$\sigma(G_\vartheta)\cap\Omega=\emptyset$ for every $\vartheta\in[0,1]$:
the spectrum of $G_\vartheta$ lies in the two open discs bounded by
$\Gamma_0$ and $\Gamma_1$. The Riesz projector
$\Pi_\rho(\vartheta)=\frac1{2\pi\ii}\oint_{\Gamma_1}(\lambda-G_\vartheta)^{-1}\dd\lambda$
is therefore defined and continuous on $[0,1]$, the resolvent being
continuous on the compact set $\Gamma_1\times[0,1]$; its rank, equal to its
trace, is an integer-valued continuous function, hence constant. Since
$\Pi_\rho(0)=E$ has rank one, $\Pi_\rho=\Pi_\rho(1)$ has rank one, and the
eigenvalue of $G$ inside $\Gamma_1$ is algebraically simple. The resolvent
identity
$(\lambda-G)^{-1}-(\lambda-G_\infty)^{-1}=(\lambda-G)^{-1}(G-G_\infty)(\lambda-G_\infty)^{-1}$
gives, after integration over $\Gamma_1$ (length $2\pi/3$),
$\|\Pi_\rho-E\|\le\tfrac13\cdot2c_\star^2\,C_1/z$, and the estimate for
$\Pi_{\rm kin}=I-\Pi_\rho$ follows with $C_2=\tfrac23c_\star^2C_1$.
\end{proof}

The separation is thus a theorem for $z$ large enough, not an
assumption. It is not proven for all finite $z$, and the stiff-branch
estimates~\eqref{eq:stiff-rates} on which it rests are local
(Proposition~\ref{prop:stiff}).

% ---------------------------------------------------------------------
\subsection{Two-step kinetic damping}
\label{subsec:two-step}
% ---------------------------------------------------------------------

\begin{theorem}[Stiffness-robust kinetic damping]
\label{thm:damping}
Under the conditions of Theorem~\ref{thm:separation}, there is $C_3$
such that
\begin{equation}
 \begin{gathered}
 \sup_{\bm k}\bigl\|G(\bm k,z)^2\,\Pi_{\rm kin}(\bm k,z)\bigr\|\le\frac{C_3}z,
 \\
 \sup_{\bm k}\bigl\|G(\bm k,z)^{2m}\,\Pi_{\rm kin}(\bm k,z)\bigr\|\le\Bigl(\frac{C_3}z\Bigr)^m
 \quad(m\ge1),
 \end{gathered}
 \label{eq:two-step}
\end{equation}
and consequently $\rkin(z)\le\sqrt{C_3/z}$.
\end{theorem}

\begin{proof}
$G^2\Pi_{\rm kin}=\frac1{2\pi\ii}\oint_{\Gamma_0}\lambda^2(\lambda-G)^{-1}\dd\lambda$,
and the same integral with $G_\infty$ equals $G_\infty^2(I-E)=0$ by
Proposition~\ref{prop:Ginf}. Subtracting and using the resolvent identity
on $\Gamma_0$ ($|\lambda|^2=\tfrac19$, length $2\pi/3$) gives
$\|G^2\Pi_{\rm kin}\|\le\tfrac1{27}\cdot2c_\star^2\,C_1/z$. Since
$\Pi_{\rm kin}$ commutes with $G$ and is idempotent,
$G^{2m}\Pi_{\rm kin}=(G^2\Pi_{\rm kin})^m$. If $G\bm v=\lambda\bm v$ with
$\Pi_{\rm kin}\bm v=\bm v\neq\bm 0$, then
$|\lambda|^2\|\bm v\|=\|G^2\Pi_{\rm kin}\bm v\|\le(C_3/z)\|\bm v\|$.
\end{proof}

The bound~\eqref{eq:two-step} is contractive only for $z>C_3$; it does
not assert a two-step contraction at every finite stiffness. It is
stronger than a statement on the spectral radius: it controls the non-normal kinetic dynamics~\cite{TrefethenEmbree2005}, and it
shows that every kinetic perturbation is reduced by a factor $O(z^{-1})$
every two steps, whatever its wavenumber. For $\nuB=0.1$,
$z\sup_{\bm k}\|G^2\Pi_{\rm kin}\|=11.4$, $11.1$, $11.1$ and $11.0$ at
$z=100$, $300$, $1000$ and $3000$ (Riesz projector computed from the
eigendecomposition on a $24\times24$ grid).

% ---------------------------------------------------------------------
\subsection{Lower bound and optimality of the exponent}
\label{subsec:lower-bound}
% ---------------------------------------------------------------------

\begin{proposition}[Odd kinetic pair]
\label{prop:odd-pair}
For every $z>0$, the collision of \CoSR{} at $\bm k=\bm 0$ leaves
invariant, for each component, the plane of the odd residuals
$(\bm Q-\alpha\bm j,\ \bm Q^h-\alpha\bm j^h)$ at $\bm j=\bm j^h=\bm 0$, on
which it acts by
$\bigl(\begin{smallmatrix}t+b&b\\-b&-b\end{smallmatrix}\bigr)$, with
characteristic polynomial $\lambda^2-t\lambda-bt$. At $\bm k=(\pi,0)$,
streaming acts as $-I$ on the sector that is odd in $x$ and even in $y$,
and the corresponding eigenvalues are the roots of
$\lambda^2+t\lambda-bt$. In both cases the largest modulus is
$\tfrac12\bigl(|t|+\sqrt{t^2+4bt}\bigr)$ when $bt>0$; on the stiff branch
$t>0$. Consequently, on the
stiff branch,
\begin{equation}
 \rkin(z)\ge\tfrac12\bigl(t+\sqrt{t^2+4bt}\bigr)=\sqrt{\frac2z}\,\bigl(1+o(1)\bigr),
 \qquad
 \liminf_{z\to\infty}\sqrt z\,\rkin(z)\ge\sqrt2 .
 \label{eq:lower-bound}
\end{equation}
\end{proposition}

\begin{proof}
At $\bm k=\bm 0$ streaming is the identity. With $\bm j=\bm j^h=\bm 0$,
Eqs.~\eqref{eq:f-update}--\eqref{eq:h-update} give $\bm j^\star=\bm 0$,
$\bm j^{h\star}=\bm 0$ and, writing $\bm e=\bm Q-\alpha\bm j$,
$\bm e^h=\bm Q^h-\alpha\bm j^h$,
$\bm e^\star=t\bm e+b(\bm e+\bm e^h)$, $\bm e^{h\star}=-b(\bm e+\bm e^h)$.
The trace of the matrix is $t$ and its determinant $-bt$. These
eigenvalues are not the density eigenvalue, hence belong to
$\sigma_{\rm kin}(\bm 0)$. At $(\pi,0)$, every population of the sector
odd in $x$ has $|c_{ix}|=1$, so $S(\pi,0)=-I$ there; the sector contains
$(j_x,Q_x)$ of both populations, the momentum is updated by $A$ and is
not fed by the odd residuals, so that the residual block is
$-\bigl(\begin{smallmatrix}t+b&b\\-b&-b\end{smallmatrix}\bigr)$. The
limit follows from $zt\to2$ and $b\to1$ (Lemma~\ref{lem:stiff-parameters}).
\end{proof}

\begin{corollary}[Optimal order]
\label{cor:optimal}
On the stiff branch, $\rkin(z)\asymp z^{-1/2}$: there are constants
$0<c\le C$ with $c\,z^{-1/2}\le\rkin(z)\le C\,z^{-1/2}$ for $z$ large.
\end{corollary}

\begin{observation}
\label{obs:sqrt2}
For $\nuB=0.1$ the sampled kinetic radius over the Brillouin zone
coincides with the odd-pair bound~\eqref{eq:lower-bound} to
$5\times10^{-7}$ for $z\ge30$ (at $z=20$ it exceeds it by $0.008$),
and $\sqrt z\,\rkin=1.4569$, $1.4530$, $1.4402$ and $1.4306$ at $z=100$,
$300$, $1000$ and $3000$; for $\nuB=0.5$ the values are $1.287$,
$1.394$, $1.422$ and $1.425$.
\end{observation}

\begin{conjecture}
\label{conj:sqrt2}
$\lim_{z\to\infty}\sqrt z\,\rkin(z)=\sqrt2$ for every $\nuB>0$.
\end{conjecture}

Only the order $z^{-1/2}$ is proven; the constant $\sqrt2$ is a lower
bound, and its global optimality is supported numerically. The upper
constant $\sqrt{C_3}$ of Theorem~\ref{thm:damping} is basis dependent and
not sharp.

\begin{figure}[t]
\centering
\includegraphics[width=\textwidth]{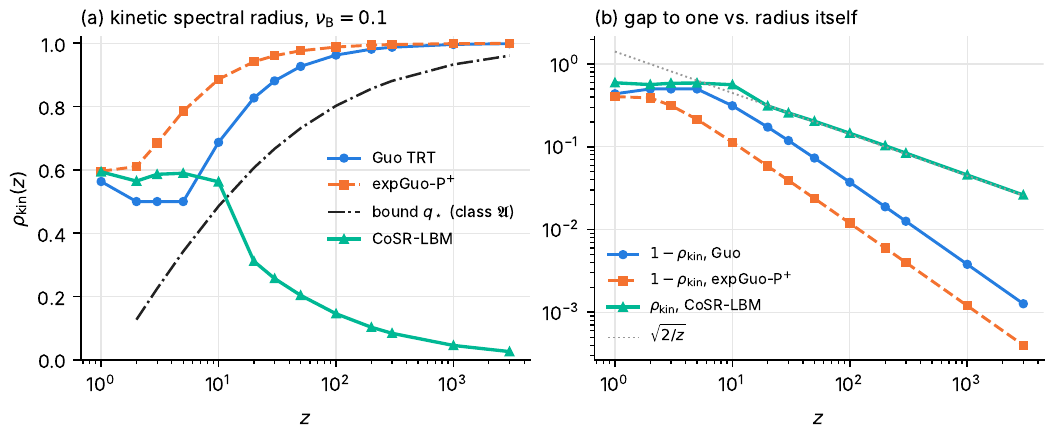}
\caption{Kinetic spectral radius, $\nuB=0.1$, sampled on a $48\times48$
grid of the Brillouin zone with the density branch removed at each
$\bm k$: the removed eigenvalue is the one whose eigenvector has the
largest density component (normalised). For \CoSR{} at large $z$ this
identification is justified by Theorem~\ref{thm:separation}; for Guo's
scheme and \expGuoPp{}, and for \CoSR{} at small $z$, it is a practical
criterion, not a proven separation. (a) Guo TRT and \expGuoPp{}, which belong to $\Ad$ and satisfy
Requirement~\ref{req:nu}, stay above the minimax bound $\qstar$ of
Theorem~\ref{thm:minimax} and tend to one; \CoSR{} falls below the bound
for $z\gtrsim20$ and tends to zero. (b) The same data on logarithmic
axes: for the local operators the quantity that vanishes is the gap
$1-\rkin=O(z^{-1})$, i.e.\ the kinetic modes become weakly damped; for
\CoSR{} it is the radius itself, $\rkin\simeq\sqrt{2/z}$, i.e.\ the
kinetic modes become strongly damped.}
\label{fig:kinetic-radius}
\end{figure}

% ---------------------------------------------------------------------
\subsection{Comparison with the local and immobile-memory classes}
\label{subsec:comparison}
% ---------------------------------------------------------------------

Table~\ref{tab:comparison} and Figure~\ref{fig:kinetic-radius}
summarise the asymptotic behaviour. The difference between
$1-\rkin=O(z^{-1/2})$, the best possible within the local class $\Ad$ and
within the reduced immobile-memory family, and $\rkin=O(z^{-1/2})$ for
\CoSR{} is qualitative: in the first case the kinetic modes become
less damped as the stiffness increases, in the second they become
more damped. In the transition band $3\lesssim z\lesssim10$
($\nuB=0.1$), the kinetic radius of \CoSR{} is $0.56$--$0.59$, larger
than the bound $\qstar$, because $w$ is still far from one; this band is
discussed in Section~\ref{sec:discussion}.
Figure~S2 of the Supplemental Material gives the complete spectra at $z=200$: the
kinetic eigenvalues of Guo's scheme approach $-1$ through its momentum
factor $A=-0.980$, those of \expGuoPp{} spread over most of the real
segment $(-1,1)$, with largest modulus $0.994$ (its stress factor is
$-0.988$), whereas those of \CoSR{} are confined to
$|\lambda|\le0.103$, inside the disc $|\lambda|<\tfrac13$ of
Theorem~\ref{thm:separation}.

\begin{table}[t]
\centering
\small
\caption{Asymptotic kinetic damping ($z\to\infty$) and its status.}
\label{tab:comparison}
\begin{tabular}{@{}p{0.29\textwidth}p{0.36\textwidth}p{0.28\textwidth}@{}}
\toprule
Architecture & Kinetic behaviour & Status\\
\midrule
Guo TRT, \expGuoPp{} & $1-\rkin=O(z^{-1})$ & computed (Fig.~\ref{fig:kinetic-radius})\\
Local class $\Ad$, best case & $1-\rkin\le\sqrt{48\nuB/z}$ & Theorem~\ref{thm:minimax}\\
Immobile memory, reduced family & $1-q=O(z^{-1/2})$ & Corollary~S1.5\\
\CoSR{} & $\rkin\asymp z^{-1/2}$, $\|G^2\Pi_{\rm kin}\|=O(z^{-1})$ & Theorem~\ref{thm:damping}, Cor.~\ref{cor:optimal}\\
\CoSR{}, constant & $\sqrt z\,\rkin\to\sqrt2$ & Conjecture~\ref{conj:sqrt2}\\
\bottomrule
\end{tabular}
\end{table}

% ---------------------------------------------------------------------
\subsection{The density mode at the Nyquist corner}
\label{subsec:density-nyquist}
% ---------------------------------------------------------------------

The density branch is excluded from $\rkin$ at every $\bm k$. At the
corner $(\pi,\pi)$ it is a grid-scale checkerboard of density, and it
remains slow.

\begin{proposition}[Density checkerboard]
\label{prop:checkerboard}
On the stiff branch,
\begin{equation}
 1-\lambda_\rho(\pi,\pi)=\tfrac83\,\eta\,(1-r_s)+O(z^{-2})
 =\frac{16}{9z}+O(z^{-2}).
 \label{eq:checkerboard}
\end{equation}
\end{proposition}

\begin{proof}
By Theorem~\ref{thm:separation}, $\lambda_\rho$ is the perturbation of
the simple eigenvalue $1$ of $G_\infty$, with right and left eigenvectors
$\bm u$, $\bm v$ of Eq.~\eqref{eq:E-N}; hence
$\lambda_\rho=\bm v^{\mathsf T}G\bm u+O(\|G-G_\infty\|^2)$. The vector
$\bm u$ is a unit density on the rest population of $\bm f$ with
$\bm h=\bm 0$. Its collision leaves $\bm h^\star=\bm 0$ and gives
$\bm f^\star=\bm e_0+\bm\delta$, where $\bm\delta$ has zero density and
only the moments $T=2\eta(1-r_s)$ and $R=\tfrac13\eta(1-r_s)$. At
$(\pi,\pi)$, $S$ multiplies the axis populations by $-1$ and the rest and
diagonal ones by $+1$; $S\bm\delta$ has no momentum, deviatoric or odd
moment, so $KS\bm f^\star=\bm 0$, and $\bm 1^{\mathsf T}S\bm\delta=-2(T-2R)
=-\tfrac83\eta(1-r_s)$. Thus
$\bm v^{\mathsf T}G\bm u=1-\tfrac83\eta(1-r_s)$, and
Lemma~\ref{lem:stiff-parameters} gives the second form.
\end{proof}

The numerical values of $z(1-\lambda_\rho(\pi,\pi))$ are $1.849$, $1.802$,
$1.785$ and $1.780$ at $z=100$, $300$, $1000$ and $3000$ ($\nuB=0.1$),
against $16/9=1.778$, with $z^2$ times the remainder bounded ($\approx7.1$).
The checkerboard therefore decays on the time scale $9z/16$ steps. For
\CoSR{} it is a property of the density branch, tied to the pressure
coefficient $\eta=\cs/\Hz$ that Requirement~\ref{req:Dp} imposes: the
same factor $\eta$ fixes the Darcy pressure diffusion and the grid-scale
density decay. We do not claim that a slow density checkerboard is
unavoidable for every lattice Boltzmann architecture meeting
Requirement~\ref{req:Dp}.
\CoSR{} damps the kinetic sector rapidly while keeping the physical
pressure mobility; it does not damp every mode in a few steps, and the
residual slow mode is a grid-scale density oscillation. Its consequences
in simulations are examined in Sections~\ref{sec:validation}
and~\ref{sec:discussion}.

% ---------------------------------------------------------------------
\subsection{Stability}
\label{subsec:stability}
% ---------------------------------------------------------------------

Theorem~\ref{thm:separation} places all kinetic eigenvalues in
$\{|\lambda|<\tfrac13\}$ for $z$ large, but it does not bound the density
eigenvalue by one, so Requirement~\ref{req:damping}(a) is not proven.
On the sampled Brillouin zones of all tested configurations, the largest
modulus at $\bm k\neq\bm 0$ is below one. For the 159 matching
configurations of Section~\ref{sec:wall} it is below $0.9999994$. If
$|\lambda_\rho(\bm k)|\le1$ for all $\bm k$, Theorem~\ref{thm:damping}
yields the $z$-uniform power bound
$\|G^n\|\le\|\Pi_\rho\|+\|G^n\Pi_{\rm kin}\|\le C$ for all $n$ and all
$z$ large, because $\|\Pi_\rho\|\le\|E\|+O(z^{-1})$ is bounded; this
conditional statement is all that is claimed on stability. A proof of
stability for all $z$ would require a structural argument of the type
developed for lattice Boltzmann equations by Banda et
al.~\cite{BandaYongKlar2006}, or an analysis of the discrete-velocity
model in the spirit of~\cite{MassetWissocq2020}, adapted to the coupled
populations; this is left open.

% =====================================================================
\section{Numerical validation}
\label{sec:validation}
% =====================================================================

This section tests \CoSR{} v1.0 against Guo's TRT and \expGuoPp{} on
seven problems, V0--V5, chosen to probe the properties established in
Sections~\ref{sec:macro}--\ref{sec:wall}: exactness of the bulk
responses, kinetic damping, pressure start-up, nonlinear consistency and
a confined flow with sub-grid layers. All three operators use
$\Lambda=3/16$ and halfway bounce-back; \expGuoPp{} is the exponential
collision with corrected $\tau_+$, and its nonlinear extension
Eq.~\eqref{eq:T152} is used wherever finite amplitudes matter. All runs
use the reference implementation (\AppRefLit{S9}) in double
precision; steady states are declared when the populations change by
less than $10^{-15}$ over 50 steps, unless stated otherwise (the
stopping criteria of each test are listed in \AppRefLit{S9}).

% ---------------------------------------------------------------------
\subsection{V0: verification of the implementation}
\label{subsec:V0}
% ---------------------------------------------------------------------

\SuppBlock{s8_V0}{The reference implementation reproduces the matrices used in the
analyses: for four parameter pairs and the three operators, the
linearised nonlinear collision equals the matrix $C$ of
Sections~\ref{sec:obstruction} and~\ref{sec:spectral}, and one Fourier
step of the code equals the symbol $G(\bm k)$, to $10^{-9}$ or better
(details in Section~S6 of the Supplemental
Material). These are verifications of the implementation, not physical
validations.
}
% ---------------------------------------------------------------------
\subsection{V1: Brinkman channels and abrupt start}
\label{subsec:V1}
% ---------------------------------------------------------------------

A channel of $N=16$ layers between halfway bounce-back walls, aligned
with the axes or with the diagonals, is driven from rest by a uniform
force of amplitude $10^{-6}$. The nonlinear simulations reproduce the
independent linear stationary flux to the prescribed convergence
tolerance, typically between $10^{-12}$ and $10^{-9}$; the Guo runs at
$z=300$ and $3000$ were stopped at $2\times10^4$ steps before meeting
the stopping criterion ($|J/J_{\rm ss}-1|<10^{-9}$ over 50 steps). The
error with respect to
the continuous Brinkman flux is identical for the three operators
($0.82\%$ at $z=0.1$, $1.26\%$ at $z=3$, $0.22\%$ at $z=300$, axial),
as expected from the matching of the semi-infinite wall deficits
(Section~\ref{sec:wall}); the matching does not by itself imply equal
fluxes in finite channels, which is observed here for the heights
tested. The operators differ in the transient. Table~\ref{tab:V1} reports $n_{\rm last}$, the
last step at which the flux deviates by more than $0.1\%$ from its
steady value; the flux is within the tolerance from step $n_{\rm last}+1$
on.

\begin{table}[t]
\centering
\small
\caption{V1: last step $n_{\rm last}$ with $|J^n/J_{\rm ss}-1|>10^{-3}$
after an abrupt start, $N=16$, axial (diagonal) wall; the flux is within
$0.1\%$ from step $n_{\rm last}+1$. $^\dagger$Run stopped at $2\times10^4$
steps before meeting the stopping criterion.}
\label{tab:V1}
\begin{tabular}{@{}llrrr@{}}
\toprule
$z$ & $\nuB$ & Guo & \expGuoPp{} & \CoSR{}\\
\midrule
$0.1$ & $0.1$ & 65 (63) & 65 (63) & 65 (63)\\
$3$ & $0.1$ & 3 (3) & 3 (3) & 2 (3)\\
$30$ & $0.02$ & 35 (31) & 47 (57) & 2 (2)\\
$300$ & $0.1$ & 277$^\dagger$ (190$^\dagger$) & 69 (79) & 1 (1)\\
$3000$ & $0.3$ & 1371$^\dagger$ (792$^\dagger$) & 109 (108) & 1 (1)\\
\bottomrule
\end{tabular}
\end{table}

At $z=300$ in the axial channel, the last departures from the
$0.1\%$ band occur at steps 1, 69 and 277 for \CoSR{}, \expGuoPp{}
and Guo's TRT, respectively. Extending all three runs to 20\,000
steps with the archived wall coefficients confirms that the fluxes
stay inside the band from steps 2, 70 and 278. For Guo's TRT, the
largest relative deviation from step 278 onward is
$9.906\times10^{-4}$. These counts refer to each scheme's discrete
steady flux. At this parameter point all three discrete steady
fluxes exceed the continuous Brinkman prediction by about $0.217\%$.
The cost per step is discussed in Section~\ref{sec:discussion}.

At weak stiffness the three operators coincide, as expected from
$w\simeq0$. In the stiff regime, the transient of Guo's scheme is
governed by its staggered momentum branch $A=R(z)\to-1$, that of
\expGuoPp{} by its stress factor $s\to-1$, and that of \CoSR{} by the
nilpotent limit of Section~\ref{sec:spectral}: the flux is within $0.1\%$
of its steady value from the second or third step on.

The Couette--Brinkman tests in Section~S6.2 of the
Supplemental Material separate the initial moving-wall overshoot
from subsequent kinetic relaxation. Their sub-grid wall-flux
limitation is discussed in Section~\ref{sec:discussion}.

\paragraph{Pressure-driven start-up}
In the pressure-diffusion test V2 (Section~S6.3 of the
Supplemental Material), at $z=200$ the maximum mid-column flux
error normalised by the steady flux is $3.4\times10^{-3}$ for
\CoSR{}, compared with $8.2$ for Guo's scheme and $1.4$ for
\expGuoPp{}. The time to reach steady flow is governed by physical
pressure diffusion in this test.

\subsection{V4: kinetic perturbations and the density checkerboard}
\label{subsec:V4}
% ---------------------------------------------------------------------

The kinetic damping of Theorem~\ref{thm:damping} is tested on a periodic
domain $N=32$, $\nuB=0.1$, initialised with random noise of amplitude
$10^{-6}$ (seed 7) from which the density group is removed mode by mode.
\SuppBlock{s8_V4a_protocol}{The removed density group is defined by its Riesz projector, computed
for each $\bm k$ from an ordered Schur decomposition with the conjugate
symmetry $\Pi_\rho(-\bm k)=\overline{\Pi_\rho(\bm k)}$ imposed. For
\CoSR{} it is the eigenvalue closest to one, which is justified by
Theorem~\ref{thm:separation}; its smallest distance to the rest of the
spectrum over the $1024$ wavenumbers is $0.547$, $0.887$ and $0.967$ at
$z=20$, $200$ and $2000$. For the comparators no separation is proven:
the main protocol (criterion A) removes the eigenvalue of largest density
content, with its conjugate when complex, and two alternative criteria
give the ranges of Table~\ref{tab:V4a}. The step counts are those of the
first crossing of the threshold. The construction of the projectors and
the three criteria are detailed in Section~S6 of the
Supplemental Material.
}
\begin{table}[t]
\centering
\small
\caption{V4a: first step at which the kinetic noise is reduced by
$10^{6}$, $N=32$, $\nuB=0.1$, seed 7; nonlinear code and matrix
propagation give identical counts. Main protocol (criterion A), with
the range over the selection criteria A--C in parentheses; for
\CoSR{} the three criteria coincide. $>3000$: threshold not reached
within $3000$ steps for any criterion.}
\label{tab:V4a}
\begin{tabular}{@{}lrrr@{}}
\toprule
$z$ & Guo & \expGuoPp{} & \CoSR{}\\
\midrule
$20$ & $55$ \ ($47$--$55$) & $104$ \ ($104$--$205$) & $12$\\
$200$ & $538$ \ ($394$--$538$) & $1082$ \ ($1063$--$2198$) & $6$\\
$2000$ & $>3000$ & $>3000$ & $4$\\
\bottomrule
\end{tabular}
\end{table}

Table~\ref{tab:V4a} gives the number of steps. Two different quantities
illustrate the two-step damping and must not be confused. Along the
particular noise trajectory, the largest two-step ratio
$\|e^{n+2}\|/\|e^n\|$ ($n\le4$) is $8.95\times10^{-2}$,
$1.11\times10^{-2}$ and $1.14\times10^{-3}$ at $z=20$, $200$ and $2000$.
The operator norm of Theorem~\ref{thm:damping},
$D_2(z)=\max_{\bm k}\|G(\bm k)^2\Pi_{\rm kin}(\bm k)\|_2$ over the
$32\times32$ grid, is $0.748$, $0.0559$ and $0.00552$, i.e.\
$zD_2=15.0$, $11.2$ and $11.0$: it is larger than the trajectory ratio,
as expected for a non-normal symbol, and it is the quantity that the
theorem bounds by $C_3/z$. A density checkerboard at $(\pi,\pi)$ decays
by the factor $0.99093$ per step at $z=200$, as predicted by
Proposition~\ref{prop:checkerboard} ($1-16/(9z)=0.99111$).

\begin{figure}[t]
\centering
\includegraphics[width=\textwidth]{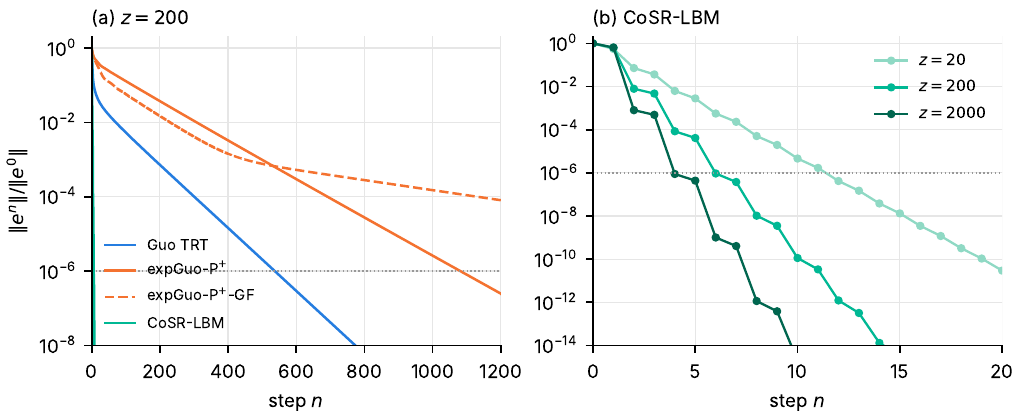}
\caption{V4a--V4c: decay of kinetic noise (criterion A, $N=32$,
$\nuB=0.1$, seed 7), propagated with the symbol. (a) $z=200$: Guo's
scheme, \expGuoPp{}, its ghost-filtered variant \expGuoPp{}-GF and
\CoSR{}. (b) \CoSR{} at $z=20$, $200$ and $2000$; the staircase reflects
the two-step structure of Theorem~\ref{thm:damping}. Dotted line:
$10^{-6}$.}
\label{fig:v4-decay}
\end{figure}

Figure~\ref{fig:v4-decay} also includes the diagnostic ghost-filtered
comparator from V4c. The filtering leaves a slow deviatoric stress
factor at $\bm k=\bm0$ (Section~S6.6 of the Supplemental
Material).

% ---------------------------------------------------------------------
\subsection{V5a: manufactured nonlinear solution}
\label{subsec:V5a}
% ---------------------------------------------------------------------

The steady field $\bm U=U_0(\sin ky,\sin2kx)$, $k=2\pi/N$, $\rho_0=1$,
with uniform exact pressure, is imposed by the manufactured force density
\[
 \begin{aligned}
 g_x&=(z+\nuB k^2)\,U_0\sin ky+kU_0^2\sin2kx\cos ky,\\
 g_y&=(z+4\nuB k^2)\,U_0\sin2kx+2kU_0^2\sin ky\cos2kx ,
 \end{aligned}
\]
which contains the drag, viscous and convective terms. The coefficient
$\gamma$ is measured in separate runs without the convective part of the
force: the solenoidal component of the quadratic response at the
wavevector $(2k,k)$ is compared with the continuous prediction
$-\mathcal P[(\bm U\!\cdot\!\nabla)\bm U]/(z+\nuB|\bm K|^2)$, where
$\mathcal P$ is the Leray projector. Pairs of runs at $\pm U_0$ isolate the
second-order response. Table~\ref{tab:V5a} reports the velocity error,
the spurious pressure (exact value zero) and the effective convective
coefficient $\gamma$ (exact value one), measured on the solenoidal part
of the quadratic response.

\begin{table}[t]
\centering
\small
\caption{V5a, $N=32$, $\nuB=0.1$, $U_0=10^{-2}$: relative velocity error
$e_U$, spurious pressure $p_{\rm rms}/U_0^2$ and convective coefficient
$\gamma$.}
\label{tab:V5a}
\begin{tabular}{@{}llrrr@{}}
\toprule
$z$ & & Guo & \expGuoPp{} & \CoSR{}\\
\midrule
$30$ & $e_U$ & $3.1\times10^{-5}$ & $3.1\times10^{-5}$ & $8.2\times10^{-6}$\\
 & $p_{\rm rms}/U_0^2$ & $0.121$ & $0.118$ & $0.0086$\\
 & $\gamma$ & $0.998$ & $0.992$ & $0.961$\\
$100$ & $e_U$ & $8.7\times10^{-5}$ & $8.6\times10^{-5}$ & $4.1\times10^{-6}$\\
 & $p_{\rm rms}/U_0^2$ & $0.400$ & $0.395$ & $0.0098$\\
 & $\gamma$ & $1.001$ & $0.992$ & $0.957$\\
$300$ & $e_U$ & $2.5\times10^{-4}$ & $2.5\times10^{-4}$ & $3.2\times10^{-6}$\\
 & $p_{\rm rms}/U_0^2$ & $1.19$ & $1.18$ & $0.010$\\
\bottomrule
\end{tabular}
\end{table}

\begin{figure}[t]
\centering
\includegraphics[width=0.62\textwidth]{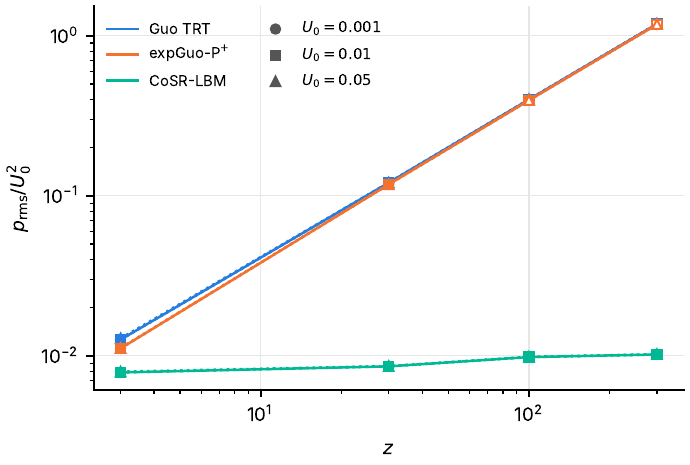}
\caption{V5a: spurious pressure $p_{\rm rms}/U_0^2$ versus $z$ for
$U_0=10^{-3}$, $10^{-2}$ and $5\times10^{-2}$ ($N=32$, $\nuB=0.1$); the
markers of the three amplitudes nearly coincide. Open markers: runs that
did not meet the convergence criterion within $1.2\times10^5$ steps.}
\label{fig:v5a}
\end{figure}

The spurious pressure of the two local operators grows linearly with
$z$, whereas that of \CoSR{} stays near $0.01$; its velocity error is
smaller by a factor 4 to 80. The convective coefficient $\gamma$, by
contrast, is less accurate for \CoSR{} at this resolution; the three
indicators must be read together. Without Eq.~\eqref{eq:T152}, \CoSR{} gives
$\gamma=47.6$ at $z=100$, close to $\Hz=50$, which confirms
Proposition~\ref{prop:T152}. \SuppBlock{s8_V5a_N64}{With it, $\gamma$
approaches one under refinement at fixed $z$ ($0.989$ at $N=64$;
Section~S6 of the Supplemental Material, which also
lists the runs that did not meet the convergence criterion).}
The mechanism of the smaller spurious pressure of \CoSR{} is not analysed
here; we report it as an observation. Figure~\ref{fig:v5a} shows that
it holds for the three amplitudes of the existing campaign: the spurious
pressure of the local operators grows linearly with $z$ independently of
$U_0$, while that of \CoSR{} stays near $0.01$.

\begin{figure}[t]
\centering
\includegraphics[width=0.9\textwidth]{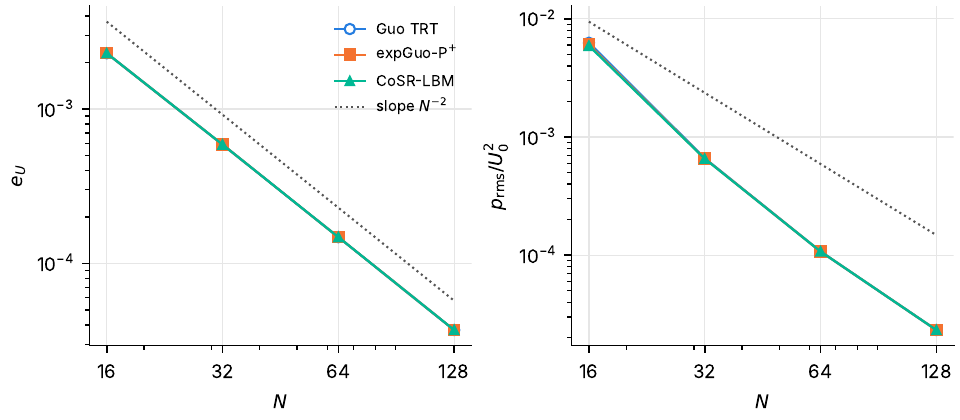}
\caption{V5a under diffusive scaling, $z_N=0.1\,(32/N)^2$,
$U_0=0.01\,(32/N)$, $\nuB=0.1$: relative velocity error (left) and
spurious pressure (right) versus $N$; the curves of the three operators
are superimposed. Dotted line: slope $N^{-2}$.}
\label{fig:v5a-refinement}
\end{figure}

\paragraph{Refinement under diffusive scaling}
The runs above are at fixed $z$. To refine the same physical
problem, the grid is refined with $\Delta t\propto\Delta x^2$ at fixed
lattice viscosity $\nuB=0.1$, so that $z_N=0.1\,(32/N)^2$ and
$U_0=0.01\,(32/N)$ for $N=16$, $32$, $64$ and $128$ (fixed Darcy and
Reynolds numbers). The velocity error decreases at the observed orders
$1.96$, $1.99$ and $2.00$ between successive grids
($e_U=3.7\times10^{-5}$ at $N=128$), and the spurious pressure at orders
$3.2$, $2.6$ and $2.2$, for all three operators; their velocity errors
coincide to $10^{-3}$ in relative terms, and their spurious pressures to
$6\%$ at $N=16$ and $10^{-4}$ at $N=128$. Under this scaling $z_N\to0$, so the
test confirms the consistency analysis of Section~\ref{sec:macro} in the
weakly stiff regime, where \CoSR{} reduces to the reference TRT
(Figure~\ref{fig:v5a-refinement}); the stiff regime is the subject of the
fixed-$z$ runs, and the limit $z\to\infty$ that of the spectral theorems.
All runs of this refinement met the steady-state criterion.

% ---------------------------------------------------------------------

\section{Discussion and conclusions}
\label{sec:discussion}

\paragraph{Scope of the spectral result}
The analysis is linear, homogeneous and two-dimensional. On the stiff
branch the bound concerns the kinetic subspace of the complete symbol.
The grid-scale density mode relaxes over $O(z)$ steps
(Proposition~\ref{prop:checkerboard}). The sampled stability results and
the conditional power bound are given in Section~\ref{subsec:stability}.
At intermediate stiffness the wall parameters are obtained numerically
(Observation~\MatchObs), and for $3\lesssim z\lesssim10$ at $\nuB=0.1$
the sampled kinetic radius of \CoSR{} is $0.56$--$0.59$, which is not
better than that of the local operators. The treatment of
permeability interfaces requires a separate analysis.

\paragraph{Transport and moving walls}
The formulation preserves stationary transport. The weak-drag
expansion of the dynamic coefficient is given in
Proposition~S2.1 of the Supplemental Material. At a moving halfway bounce-back wall,
the flux reconstructed from the centred velocity and the mass flux
carried by the streamed links differ by the wall correction in
Eq.~(S9). This difference dominates when the moving
Brinkman layer is sub-grid. In the stiff cavity V5b (Section~S6.8 of the
Supplemental Material), the interior
circulation is reversed relative to the asymptotic reference for all
three schemes, with a larger relative error for \CoSR{}. The Couette
diagnostic, an alternative odd wall ratio and the relation to
higher-order boundary closures
\cite{GinzburgRouxSilva2015,SilvaGinzburg2020} are discussed in
Section~S7 of the Supplemental Material.

\paragraph{Cost}
\CoSR{} stores two D2Q9 populations and costs $1.4$--$2.3$ times as
much per step as Guo's scheme in the unoptimised implementation.
The observed gain is in step counts for stiff kinetic transients.
Preconditioning offers a separate route to faster steady-state
computations~\cite{MengWangYangGuo2018}. Physical pressure diffusion
governs the settling time of V2 under protocol P2, and
the slowly decaying density modes can govern the time to steady flow,
as in V5b. These regimes have different cost trade-offs from the
kinetic start-up tests (Section~S8 of the Supplemental
Material).

\subsection{Conclusions}
\label{sec:conclusions}

The minimax bound shows that stable families in the class $\Ad$
with the prescribed stationary Darcy and Brinkman responses
lose their kinetic spectral gap as $z$ grows. The co-streamed stress
and odd-moment couplings in \CoSR{} preserve the long-wave stationary
coefficients under the conditions of Proposition~\ref{prop:bulk}.
On the stiff branch the kinetic restriction of the limiting symbol
is nilpotent of order two. For the finite-stiffness symbol, two steps
reduce the kinetic component by a factor bounded by $C/z$ uniformly
in wavenumber for sufficiently large $z$. The upper bound and the odd kinetic pair give
$\rkin(z)\asymp z^{-1/2}$ for v1.0.

The numerical tests check the channel response, the predicted
kinetic decay and the consistency under diffusive refinement.
The wall-matching branches are locally unique in their respective
asymptotic regimes. The connection of those branches at intermediate
stiffness is supported by continuation, and spectral stability is
checked on sampled configurations.

% Data availability statement (complete and condensed versions).
% Zenodo DOI reserved on 5 December 2026.
\section*{Data and code availability}
The reference implementation of \CoSR{} v1.0, the verification and
validation scripts, the archived numerical results and the
figure-generation scripts supporting this study are deposited in a
versioned Zenodo repository
(\href{https://doi.org/10.5281/zenodo.24861847}{doi:10.5281/zenodo.24861847}).
The code is distributed under the MIT licence; the results, tables,
figures and notes are licensed under CC BY 4.0.
\AppRefLit{S9} gives the correspondence between the
archived files and the results reported in the manuscript, together with
the stopping criteria of each test.
The files are currently restricted. The author can provide private,
read-only access for editorial assessment and peer review. The repository
will be made public upon acceptance.

\section*{CRediT authorship contribution statement}
\textbf{Soufiene Bettaibi}: Conceptualization, Methodology, Formal analysis,
Software, Validation, Investigation, Visualization, Writing -- original draft,
Writing -- review \& editing.

\section*{Declaration of competing interest}
The author declares that he has no known competing financial interests or
personal relationships that could have appeared to influence the work
reported in this paper.

\section*{Funding}
This research did not receive any specific grant from funding agencies in
the public, commercial, or not-for-profit sectors.

\section*{Use of artificial intelligence}
During the preparation of this work the author used AI in order to draft and proofread parts of the text and to check equations symbolically. After using this tool, the author reviewed and edited the content as needed and takes full responsibility for the content of the published article.

\clearpage
\appendix
\renewcommand{\theequation}{\thesection\arabic{equation}}
\counterwithin*{equation}{section}
% =====================================================================
\section{Proof of Proposition~\ref{prop:transverse}}
\label{app:transverse}
% =====================================================================

\paragraph{Setting}
Let $C\in\Ad$, $z>0$, $\bm p=(\cos\theta,\sin\theta)$,
$\bm n=(-\sin\theta,\cos\theta)$ and
$\bm g(\bm x)=g\,\bm p\,e^{\ii k\bm n\cdot\bm x}$. We write the linearised
collision as $\bm f^\star=C\bm f+\Gamma\bm g$, where $\Gamma\bm g$ injects
$B\bm g$ into $\bm j$ and $\alpha B\bm g$ into $\bm Q$, and we use the
linearised reconstruction $\bm U=\tfrac12(\bm j+\bm j^\star)$ about
$\rho_0=1$. Amplitudes of $e^{\ii k\bm n\cdot\bm x}$ are denoted by hats
when needed; we write $J=\bm p\cdot\bm j^\star$.

\paragraph{Regularity of the forced solution}
At $k=0$ the eigenvalue $1$ of $G(0)=C$ (mass) is simple and all other
eigenvalues differ from $1$. For $0<|k|\le k_0$ the spectrum of
$G(k\bm n)$ therefore splits into the density eigenvalue
$\lambda_\rho(k)=1-D_pk^2+O(k^4)$, with $D_p=\tfrac\eta2\Th(A)>0$
(Lemma~\ref{lem:Dp}), and a remainder at positive distance from $1$. Let
$P_\rho(k)=\bm r(k)\bm\ell(k)^{\mathsf T}/(\bm\ell^{\mathsf T}\bm r)$ be the
corresponding Riesz projector, analytic in $k$. The stationary problem
$[I-G(k\bm n)]\hat{\bm f}=S(k\bm n)\Gamma\hat{\bm g}$ has the unique
solution
\begin{equation}
 \hat{\bm f}=\frac{\bm r(k)}{\bm\ell^{\mathsf T}\bm r}\,
 \frac{N(k)}{1-\lambda_\rho(k)}
 +\mathcal R_{\rm kin}(k)\,S(k\bm n)\Gamma\hat{\bm g},
 \qquad N(k)=\bm\ell(k)^{\mathsf T}S(k\bm n)\Gamma\hat{\bm g},
 \label{eq:A-split}
\end{equation}
where $\mathcal R_{\rm kin}(k)$, the reduced resolvent on the
complementary subspace, is analytic near $k=0$. Let $\mathcal I$ denote the
inversion $\bm c_i\mapsto-\bm c_i$ of the populations, which belongs to
$D_4$; then $G(-\bm k)=\mathcal IG(\bm k)\mathcal I$, $\mathcal I\Gamma\hat{\bm g}=-\Gamma\hat{\bm g}$
and $\bm\ell(-k)=\mathcal I\bm\ell(k)$, so that $N$ is odd in $k$. Its
first-order coefficient is a bilinear $D_4$-invariant function of the
vectors $\bm n$ and $\hat{\bm g}$; since the vector representation $E$
is absolutely irreducible, it is proportional to $\bm n\cdot\hat{\bm g}$,
which vanishes for a transverse force. Hence $N(k)=O(k^3)$ and the
density part of Eq.~\eqref{eq:A-split} is $k$ times an analytic function:
\begin{equation}
 \hat\rho'=O(k),\qquad \bm n\cdot\hat{\bm j}=O(k^2),
 \label{eq:A-density}
\end{equation}
the second estimate because the momentum of $\bm r(k)$ is
$-\ii k\eta\bm n/(1-A)+O(k^2)$ (proof of Lemma~\ref{lem:Dp}). The
density fluctuation is thus $O(k)$, not $O(k^2)$, in general. Its
leading coefficient follows from the $\bm n$-components of the mass
balance at order $k^3$ and of the momentum balance at order $k^2$:
\begin{equation}
 \frac{\hat\rho'}{\ii k}=\frac{J}{\eta}\,\frac{\sin4\theta}{2}
 \Bigl[\frac{(1-\alpha)s_\Delta}{2(1-s_\Delta)}-\frac{\alpha s_{xy}}{1-s_{xy}}
 +\frac{(1-3\alpha)(1+2A)}{6(1+A)}\Bigr]+O(k^2).
 \label{eq:A-rho1}
\end{equation}
The first two terms come from the deviatoric normal stress, the last one
from the anisotropic third moment $\mathsf Q^\star[\bm n,\bm n,\bm n]
=\tfrac14(1-3\alpha)J\sin4\theta$. The coefficient vanishes along the
axes and diagonals and for the isotropic TRT ($\alpha=1/3$,
$s_{xy}=s_\Delta$). Equation~\eqref{eq:A-rho1} agrees with the direct
solution of the $9\times9$ stationary problem to $O(k^2)$ for four
parameter sets (\AppRefLit{S9}).
The same two balances give the longitudinal velocity,
$\hat U_n=-\tfrac{k^2}{12}\mathsf Q^\star[\bm n,\bm n,\bm n]+O(k^4)
=-\tfrac{J}{48}(1-3\alpha)\sin4\theta\,k^2+O(k^4)$, whose leading
coefficient depends neither on $A$ nor on the stress factors at fixed $J$.
Exact isotropy of $\nu_{\rm stat}$ thus coexists with anisotropic
higher-order responses.
All other moments
have regular expansions in $k$. Finally, the velocity response is even in
$k$: $\mathcal I$ maps the solution forced by $\hat{\bm g}e^{\ii k\bm n\cdot\bm x}$
onto the solution forced by $\hat{\bm g}e^{-\ii k\bm n\cdot\bm x}$ with
the same velocity amplitude, because both the force and the velocity are
odd under $\mathcal I$.

\paragraph{Stationary streaming}
Stationarity and Eq.~\eqref{eq:symbol} give
$f_i=e^{-\ii k\,\bm n\cdot\bm c_i}f_i^\star$. Taking moments,
\begin{align}
 \bm j&=\bm j^\star-\ii k\,\bm\Pi^\star\bm n-\tfrac{k^2}2\,\mathsf Q^\star[\cdot,\bm n,\bm n]+O(k^3),
 \label{eq:A-mom}\\
 \bm\Pi&=\bm\Pi^\star-\ii k\,\mathsf Q^\star[\cdot,\cdot,\bm n]+O(k^2),
 \label{eq:A-stress}
\end{align}
where $\mathsf Q^\star_{\alpha\beta\gamma}=\sum_ic_{i\alpha}c_{i\beta}c_{i\gamma}f_i^\star$.
On D2Q9, $c_{ix}^3=c_{ix}$, so $\mathsf Q^\star$ is determined by
$\bm j^\star$ and $\bm Q^\star$:
$\mathsf Q^\star_{xxx}=j^\star_x$, $\mathsf Q^\star_{yyy}=j^\star_y$,
$\mathsf Q^\star_{xyy}=Q^\star_x$, $\mathsf Q^\star_{xxy}=Q^\star_y$ and
permutations.

\paragraph{Leading-order odd moments}
By Eq.~\eqref{eq:A-density}, the longitudinal momentum and the density
enter the $\bm p$-component of the balance below only at $O(k^3)$: the
density only through the isotropic part $\eta\hat\rho'\bm I$ of
$\bm\Pi^\star$, which does not contribute to $\Pi^\star_{pn}$, and
through $O(k^2)$ streaming terms; the longitudinal momentum through
$\mathsf Q^\star[\cdot,\cdot,\bm n]$, which is multiplied by $k$. We
therefore have $\bm j^\star=J\bm p+O(k^2)$. From (H4) and
Eq.~\eqref{eq:A-mom}, $(1-t)(\bm Q-\alpha\bm j)=O(k)$, hence
$\bm Q^\star=\alpha\bm j^\star+O(k)=\alpha J\bm p+O(k)$; the $O(k)$
correction enters $F_p$ only at $O(k^3)$. Substituting,
\begin{equation}
 \begin{gathered}
 \mathsf Q^\star[\cdot,\cdot,\bm n]_{xy}=\alpha J\cos2\theta+O(k),\\
 \bigl(\mathsf Q^\star[\cdot,\cdot,\bm n]_{xx}-\mathsf Q^\star[\cdot,\cdot,\bm n]_{yy}\bigr)
 =-(1-\alpha)J\sin2\theta+O(k),
 \end{gathered}
 \label{eq:A-Q}
\end{equation}
and
\begin{equation}
 \mathsf Q^\star[\bm p,\bm n,\bm n]
 =J\bigl[\alpha\cos^22\theta+\tfrac12(1-\alpha)\sin^22\theta\bigr]+O(k).
 \label{eq:A-Qpnn}
\end{equation}

\paragraph{Deviatoric stresses}
The deviatoric equilibrium vanishes at linear order and, by
Lemma~\ref{lem:D4}, $P_{xy}^\star=s_{xy}P_{xy}$ and $D^\star=s_\Delta D$.
The deviatoric part of Eq.~\eqref{eq:A-stress} with Eq.~\eqref{eq:A-Q}
gives
\begin{equation}
 P_{xy}=-\frac{\ii k\,\alpha J\cos2\theta}{1-s_{xy}}+O(k^2),\qquad
 D=\frac{\ii k\,(1-\alpha)J\sin2\theta}{1-s_\Delta}+O(k^2).
 \label{eq:A-PD}
\end{equation}
Since $\bm p\perp\bm n$, the isotropic part of $\bm\Pi^\star$ does not
contribute to
$\Pi^\star_{pn}=\cos2\theta\,P^\star_{xy}-\tfrac12\sin2\theta\,D^\star$,
so that
\begin{equation}
 \Pi^\star_{pn}=-\ii kJ\Bigl[\frac{\alpha s_{xy}}{1-s_{xy}}\cos^22\theta
 +\frac{(1-\alpha)s_\Delta}{2(1-s_\Delta)}\sin^22\theta\Bigr]+O(k^2).
 \label{eq:A-Pipn}
\end{equation}

\paragraph{Momentum balance}
Projecting Eq.~\eqref{eq:A-mom} on $\bm p$, with
$F_p=\bm p\cdot(\bm j^\star-\bm j)$,
\begin{equation}
 \begin{aligned}
 F_p&=\ii k\,\Pi^\star_{pn}+\tfrac{k^2}2\mathsf Q^\star[\bm p,\bm n,\bm n]+O(k^3)\\
 &=k^2J\bigl[\alpha\kappa_{xy}\cos^22\theta+\tfrac12(1-\alpha)\kappa_\Delta\sin^22\theta\bigr]+O(k^3),
 \end{aligned}
 \label{eq:A-F}
\end{equation}
because $s/(1-s)+\tfrac12=\tfrac12\Th(s)=\kappa$. Since the velocity
response is even in $k$ (central inversion, see above), the remainder in
the final relation is $O(k^4)$, for every orientation $\theta$.

\paragraph{Drag identity}
For any $A\in(-1,1)$ and $B=(1-A)/z$, the computation of
Lemma~\ref{lem:drag-identity} gives
$\bm g-z\rho\bm U=\frac{1+A}2(\bm g-z\bm j)$ and
$\bm F=\frac{1-A}z(\bm g-z\bm j)$, hence $\bm g-z\rho\bm U=H_A\bm F$
with $H_A=z\Th(A)/2$; in the linearised setting $\rho$ is replaced
by $\rho_0=1$ in this identity, so no assumption on $\hat\rho'$ is
needed. With $J=U_p+F_p/2=U_p+O(k^2)$,
\begin{equation}
 g=U_p\bigl(z+H_A\bigl[\alpha\kappa_{xy}\cos^22\theta+\tfrac12(1-\alpha)\kappa_\Delta\sin^22\theta\bigr]k^2\bigr)+O(k^4),
\end{equation}
which is Eq.~\eqref{eq:nu-angle} by Definition~\ref{def:observables}.
Neither $\eta$, nor $t$, nor the scalar relaxation entered the
derivation. \qed

\section{Layer reduction and boundary system}
\label{app:wall-reduction}
\subsection{Axial and diagonal transverse reductions}
\label{subsec:reductions}
% ---------------------------------------------------------------------

Consider a straight halfway bounce-back wall and a uniform force
$\bm g=g\,\bm p$ parallel to it. The fluid nodes are grouped in layers
parallel to the wall, indexed by $n=0,1,2,\dots$ from the wall:
\begin{itemize}
\item axial wall ($\phi=0$): the wall is parallel to $\bm e_x$,
 $\bm p=\bm e_x$, the layers are the lattice rows, the layer index changes
 by $c_{iy}$ along a link, and the layer spacing is $\ell_0=1$;
\item diagonal wall ($\phi=45^\circ$): the wall is parallel to
 $(\bm e_x+\bm e_y)/\sqrt2$, $\bm p=(\bm e_x+\bm e_y)/\sqrt2$, the layers are
 the lattice lines $x-y=\text{const}$, the layer index changes by
 $c_{ix}-c_{iy}\in\{0,\pm1,\pm2\}$, and the layer spacing is
 $\ell_{45}=1/\sqrt2$.
\end{itemize}
The stationary solution is invariant along the wall and odd under the
reflection that reverses $\bm p$. For each population only the three
antisymmetric combinations $f_i-f_{i'}$ of mirror pairs with a non-zero
tangential velocity contribute; we order them by the normal component of
the velocity, $0$, $+$ and $-$, relative to the wall. On the diagonal
wall, the two links with normal displacement $\pm2$,
$\bm c=\pm(1,-1)$, are purely normal and carry no tangential momentum, so
they do not enter the antisymmetric sector; every remaining link moves
by at most one layer. A layer state is
therefore a vector of dimension six (three for $\bm f$, three for
$\bm h$), and the collision restricted to this sector is a $6\times6$
matrix $C_{\rm red}$, obtained from the $18\times18$ linear collision by
the same projection for every operator.

% ---------------------------------------------------------------------
\subsection{Exact semi-infinite stationary solution}
\label{subsec:semi-infinite}
% ---------------------------------------------------------------------

Write the reduced state of layer $n$ as $(\bm y^0_n,\bm y^+_n,\bm y^-_n)$,
each block containing the $\bm f$ and $\bm h$ components. Stationarity
couples a layer only to its neighbours through the populations that
move towards ($+$) or away from ($-$) the wall's normal. The in-layer
components $\bm y^0$ are eliminated first: $I-C_{00}$ is invertible
(its determinant tends to $8/27$ and $16/27$ in the axial and diagonal
cases as $z\to0$ for $\nuB=0.1$),
which yields a $4\times4$ reduced matrix $\mathsf M$ acting on
$(\bm y^+,\bm y^-)$. The stationary recurrence between consecutive layers
then takes the form of a generalised eigenvalue problem
\begin{equation}
 (P-\mu R)\,\bm\xi=\bm 0,\qquad
 P=\begin{pmatrix}\mathsf M_{++}&\mathsf M_{+-}\\0&I\end{pmatrix},\quad
 R=\begin{pmatrix}I&0\\ \mathsf M_{-+}&\mathsf M_{--}\end{pmatrix},
 \label{eq:pencil}
\end{equation}
whose eigenvalues $\mu$ are the spatial decay factors per layer. The
homogeneous solution decaying away from the wall is a combination of the
two roots with $|\mu|<1$. When the Brinkman layer is resolved, one of
them, the hydrodynamic root, is close to $1$, $1-\mu_{\rm hyd}\simeq\ell_\phi/\delta$,
and the other is exactly $0$ when the auxiliary population is decoupled.
In the stiff regime no continuum estimate is assumed for the individual
roots: on the \CoSR{} branch both decaying roots are $O(z^{-1})$
(e.g.\ $|\mu|=5.9\times10^{-4}$ and $6.7\times10^{-4}$ for the axial and
diagonal walls at $z=10^3$, $\nuB=0.1$): the spatial decay is then set by
the collision, not by the continuum Brinkman length. The roots and the invariant subspace are computed
by an ordered QZ decomposition, without any finite-channel metric. The
two amplitudes are fixed by the halfway bounce-back closure of both
populations at the first layer, which yields a $2\times2$ linear system
with matrix $\mathsf S=V_++(\mathsf MV)_-$, where the columns of $V$ span
the decaying subspace. The particular solution is the uniform Darcy state
$\bm U=\bm g/z$.

% ---------------------------------------------------------------------

% =====================================================================
\section{Semi-infinite matching and regularity of the parameter branch}
\label{app:matching}
% =====================================================================

\paragraph{Reduced problem}
In the reduction of Section~\ref{subsec:reductions}, each population
contributes the three antisymmetric combinations with normal velocity
$0$, $+$ and $-$; with $\bm f$ and $\bm h$ the reduced collision $C_{\rm red}$
is $6\times6$ and the reduced state of a layer is ordered as
$(\bm y^0,\bm y^+,\bm y^-)$, each block containing the $\bm f$ and $\bm h$
components. Eliminating $\bm y^0$ with $(I-C_{00})^{-1}$ gives the
$4\times4$ matrix $\mathsf M$ on $(\bm y^+,\bm y^-)=(r^f_+,r^h_+,r^f_-,r^h_-)$,
and the stationary layer recurrence is the pencil~\eqref{eq:pencil}. The
decaying subspace is computed by an ordered QZ decomposition; exactly two
generalised eigenvalues lie inside the unit disc on the \CoSR{} branch.
The deficit is obtained by summing the geometric series of the decaying
modes, with amplitudes fixed by the bounce-back closure
$\mathsf S\bm a=\bm b_{\rm wall}$, $\mathsf S=V_++(\mathsf MV)_-$, and with
the transported flux of each layer counted on the streamed links only.

\paragraph{Limit factorisation}
At the reference point $(r,\alpha,b,w)=(0,\tfrac13,0,0)$, $r=\sqrt z$,
the reduced matrix tends to
\[
 \mathsf M_0=\begin{pmatrix}m&0&n&0\\0&0&0&0\\n&0&m&0\\0&0&0&0\end{pmatrix},
 \qquad m=\frac{1+s_0}2,\quad n=\frac{1-s_0}2,\quad s_0=\frac{6\nuB-1}{6\nuB+1},
\]
and $\det(P-\mu R)=-\tfrac12(1+s_0)\mu(\mu-1)^2$, with
$\ker(P-R)=\operatorname{span}\{(1,0,1,0)\}$ and
$\ker P=\operatorname{span}\{(0,1,0,0)\}$; there is one auxiliary root at
$\mu=0$, a double hydrodynamic root at $\mu=1$ and one generalised
eigenvalue at infinity, for every $\nuB>0$. These statements were
obtained symbolically and checked against the exact matrices of the
reduced problem in 60-digit arithmetic ($\mathsf M=\mathsf M_0+O(z)$, with
$\mathsf M_0$ reached to $10^{-12}$ at $z=10^{-12}$). Since the kernels are
one-dimensional, the normalised eigenvectors
$\bm v(r)=\operatorname{adj}[P-\mu(r)R]\bm e_j/\bigl(\bm e_k^{\mathsf T}\operatorname{adj}[P-\mu(r)R]\bm e_j\bigr)$
are analytic wherever the roots are.

\paragraph{Hydrodynamic root}
Momentum conservation at $z=0$ implies that, even when $(\alpha,b,w)$ are
perturbed, the transverse hydrodynamic eigenvalue at zero wavenumber is
$\lambda_{\rm hyd}(0;z,\alpha,b,w)=A(z)$. Writing $\mu=e^{\xi}$, the
normal symmetry of the transverse symbol makes $\lambda_{\rm hyd}$ a
function of $\xi^2$, with $\partial\lambda_{\rm hyd}/\partial(\xi^2)=d_\phi>0$
at the reference point. The implicit function theorem gives
$\xi^2=z\,L(z,\alpha,b,w)$ with $L$ analytic and $L(0,\tfrac13,0,0)=1/d_\phi$,
and the decaying root is
\[
 \mu_{\rm hyd}=\exp\bigl[-r\sqrt{L(r^2,\alpha,b,w)}\bigr]
 =1-\frac r{\sqrt{d_\phi}}+O(r^2),
\]
which is analytic jointly in $(r,\alpha,b,w)$. Numerically,
$(1-\mu_{\rm hyd})/\sqrt{z/d_\phi}\to1$ ($0.99984$ at $z=10^{-8}$,
$\nuB=0.1$).

\paragraph{Closure and deficit}
With the hydrodynamic vector normalised by its physical $r_+$ component
and the kinetic vector by its auxiliary $r_+$ component, the closure
matrix satisfies $\mathsf S=B_0+O(\sqrt z)$,
$B_0=\bigl(\begin{smallmatrix}0&2\\1&0\end{smallmatrix}\bigr)$,
$\det B_0=-2$, in both orientations ($|\mathsf S_{01}-2|/\sqrt z\to1.897$
for $\nuB=0.1$; couplings outside the reference sector are $O(z^2)$ or
smaller). The only singular factor of the deficit is the geometric sum
$1/(1-\mu_{\rm hyd})=\sqrt{d_\phi}/r+O(1)$. Hence
$\widehat{\mathcal D}_\phi=r\,\mathcal D_\phi$ is analytic in
$(r,\alpha,b,w)$ near the reference point; numerically
$r\mathcal D_0=\sqrt{\nuB}-c\,r^2+\dots$ with $c=0.1976$ ($\nuB=0.1$) and
$0.0884$ ($\nuB=0.5$).

\paragraph{Proof of Lemma~\ref{lem:trt-deficit}}
Subtract the homogeneous Darcy state and normalise its momentum to
$j_\infty=1$, so that each moving population of the homogeneous state
equals $\beta/2$. In the moments $j=y_0+y_++y_-$, $q=y_++y_-$,
$p=y_+-y_-$, the collision reads $j^\star=Aj+Bg$,
$q^\star=\beta j^\star+t(q-\beta j)$, $p^\star=sp$. The in-layer
component is not streamed in the normal direction, so in the stationary
perturbation $y_0=y_0^\star=j^\star-q^\star$, which gives
$j=(1-t)\,q/[1-(1-\beta)A-\beta t]$ and $q^\star=R_\beta q$ with
\[
 R_\beta=\frac{(\beta-t)A+(1-\beta)t}{1-(1-\beta)A-\beta t},\qquad
 \Th(R_\beta)=\beta\Th(A)+(1-\beta)\Th(t).
\]
The moving components then evolve by
$(y_+^\star,y_-^\star)^{\mathsf T}=\bigl(\begin{smallmatrix}m&n\\n&m\end{smallmatrix}\bigr)(y_+,y_-)^{\mathsf T}$,
$m=\tfrac12(R_\beta+s)$, $n=\tfrac12(R_\beta-s)$. A layer mode
$\mu^l(v_+,v_-)$ requires $mv_++nv_-=\mu v_+$ and $v_-=\mu(nv_++mv_-)$,
hence $m\mu^2-L\mu+m=0$ with $L=1+m^2-n^2$; the decaying root is
$\mu=2m/\bigl(L+\sqrt{L^2-4m^2}\bigr)$. With $v_+=1$ and
$\kappa=n/(1-m\mu)$, $v_-=\mu\kappa$ and $v_-^\star=\kappa$. Halfway
bounce-back in the antisymmetric sector, $y_+(0)=-y_-^\star(0)$, gives
for the mode amplitude $c$: $\tfrac\beta2+c=-(\tfrac\beta2+\kappa c)$,
i.e.\ $c=-\beta/(1+\kappa)$, and the momentum incident on the wall is
$W=\tfrac\beta2+\kappa c=\tfrac\beta2(1-\kappa)/(1+\kappa)$. The
stationary momentum balance gives $\sum_lF_l=2W$ with
$F_l=(A-1)(j_l-1)$, so $\sum_l(1-j_l)=2W/(1-A)$, and with the centred
velocity $U_l=j_l+\tfrac12F_l$,
$\sum_l(1-U_l)=W\bigl[2/(1-A)-1\bigr]=\Th(A)\,W$. For a fixed wall the
integrated transported link flux equals the integrated macroscopic flux,
which gives the first form of Eq.~\eqref{eq:trt-deficit}. Finally, the
relations $m=\mu(1-n\kappa)$ and $n=\kappa(1-m\mu)$ give
$n(\kappa+\kappa^{-1})=1+n^2-m^2$, hence
$\bigl[(1-\kappa)/(1+\kappa)\bigr]^2=[(1-n)^2-m^2]/[(1+n)^2-m^2]=\Th(s)/\Th(R_\beta)$,
the positive root corresponding to the decaying branch for
$A,s,t\in(-1,1)$ and $0<\beta<1$. The two algebraic identities were
checked symbolically, and Eqs.~\eqref{eq:trt-deficit}--\eqref{eq:guo-targets}
numerically against the general computation (relative difference at most
$10^{-12}$). Eq.~\eqref{eq:trt-deficit-X} follows from
$\Th(s)\Th(t)=4(\tau^+-\tfrac12)(\tau^--\tfrac12)=4\Lambda$.

\paragraph{Proof of Proposition~\ref{prop:small-z}}
\emph{(i) Reference point.} By Corollary~\ref{cor:deficit-equivalence},
$\mathbf F(\tfrac13,0;0)=\bm 0$ for every $r>0$.

\emph{(ii) Regularity.} By the factorisation and closure analysis above,
$r\mathbf F$ is analytic in $(r,\alpha,b,w)$ near $(0,\tfrac13,0,0)$.

\emph{(iii) First-order terms.} Write $\alpha=\tfrac13+r^4\xi$,
$b=r^4\chi$ and $w=r^4\omega(r)$ with $\omega=\tfrac1{12}+O(r^4)$. By
(i)--(ii), a Taylor expansion of $r\mathbf F$ in the three increments,
all $O(r^4)$, gives
$r\mathbf F=r^4\bigl[\partial_\alpha(r\mathbf F)\,\xi+\partial_b(r\mathbf F)\,\chi
+\partial_w(r\mathbf F)\,\omega\bigr]+O(r^8)$, the derivatives being
taken at the reference point. At first order in $b$ and $w$ about the
reference point, the physical collision restricted to the transverse
sector changes only through $t+b$: (a) the odd update
$\bm Q^\star=\alpha\bm j^\star+(t+b)(\bm Q-\alpha\bm j)+b(\bm Q^h-\alpha\bm j^h)$
has $\bm Q^h=O(b)$, so its last term is $O(b^2)$; (b) the stress update
has $s+a=\seff+O(w^2)$ and $a\,X^h=O(w^2)$; (c) the scalar factor $r_s$
acts on $T$ and $R$, which are even under the reflection that reverses
$\bm p$ and do not enter the antisymmetric transverse sector; (d)
$t=(1-w)\tL$ changes by $-w\tL$. Hence the first-order effect of $w$ is
that of the change $-w\tL$ of the odd factor, and it is compensated by
$b=w\tL$. The derivatives with respect to $\alpha$ and to the odd
factor follow from Eq.~\eqref{eq:deficit-w0} and are $r^2$ times
analytic functions (for $\nuB=0.1$, the
residual divided by $r^5$ drops from $3.6\times10^{-3}$ at $b=0$ to
$3\times10^{-8}$ at $b=w\tL$, $z=10^{-2}$). Dividing by $r^6$,
\[
 r^{-5}\,\mathbf F
 =J_0\begin{pmatrix}\xi\\ \chi-t_0/12\end{pmatrix}+O(r^2),
\]
with
\[
 J_0=\begin{pmatrix}
 \tfrac94\sqrt{\nuB}\,\Th(t_0)&-\tfrac12\sqrt{\nuB}\,\Th'(t_0)\\[3pt]
 -\tfrac{9}{16}\sqrt{2\nuB}\,\Th(t_0)&-\tfrac18\sqrt{2\nuB}\,\Th'(t_0)
 \end{pmatrix},
\]
\[
 \det J_0=-\tfrac{9\sqrt2}{16}\,\nuB\,\Th(t_0)\Th'(t_0)\neq0 .
\]

\emph{(iv) Conclusion.} The implicit function theorem applied to
$(\xi,\chi)\mapsto r^{-5}\mathbf F$, which is $C^1$ uniformly for small
$r$, gives a unique bounded solution with $\xi=O(r^2)$ and
$\chi=t_0/12+O(r^2)$, i.e.\ $\alpha-\tfrac13=O(z^3)$ and
$b=\tfrac{t_0}{12}z^2+O(z^3)$. No analyticity of the solution in $r^2$
is needed. Numerically, $\alpha-\tfrac13=O(z^4)$.

\paragraph{Proof of Proposition~\ref{prop:stiff}}
Let $\varepsilon=1/z$. All parameters of Section~\ref{subsec:blending}
are smooth functions of $\varepsilon$ at $\varepsilon=0^+$ up to terms of
order $e^{-1/\varepsilon}$, which are flat, and the Guo targets are
$O(\varepsilon)$ by Eq.~\eqref{eq:guo-targets}. No estimate of the
individual decaying roots is assumed.

\emph{(i) Limit reduced matrix.} In the variables $(\bm f,\bm r=\bm f+\bm h)$,
at $\varepsilon=0$, the transverse collision gives
$j_f^\star=0$, $q_f^\star=b(q_r-\beta j_r)$, $p_f^\star=-\tfrac12p_r$ and
$j_r^\star=q_r^\star=p_r^\star=0$ (Lemma~\ref{lem:limit-collision}). The
in-layer component of $\bm r$ therefore vanishes in the stationary
perturbation, $j_r=q_r=y^r_++y^r_-$ and $p_r=y^r_+-y^r_-$, and in the
order $(y^f_+,y^r_+,y^f_-,y^r_-)$ the reduced matrix is
\[
 \mathsf M_\infty=\begin{pmatrix}0&m_\infty&0&n_\infty\\0&0&0&0\\0&n_\infty&0&m_\infty\\0&0&0&0\end{pmatrix},
 \qquad m_\infty=\frac{b(1-\beta)}2-\frac14,\quad n_\infty=\frac{b(1-\beta)}2+\frac14 .
\]
The reduced matrices of the semi-infinite code, transformed to these
variables, converge to $\mathsf M_\infty$ with error $1.8\times10^{-3}$ at
$z=10^3$ and $1.8\times10^{-5}$ at $z=10^5$, in both orientations and for
$(\alpha,b)=(\tfrac12,1)$ and $(0.4,0.7)$.

\emph{(ii) Limit pencil and decaying subspace.} For all $m_\infty$,
$n_\infty$, $\det(P_\infty-\mu R_\infty)=\mu^2$ (symbolic computation):
two generalised eigenvalues at $0$ and two at infinity. The subspace
spanned by $V_\infty=(I_2,0)^{\mathsf T}$ is a deflating subspace for the
zero eigenvalues: $P_\infty V_\infty=R_\infty V_\infty T$ with
$T=\mathsf M_{\infty,++}$, since
$\mathsf M_{\infty,-+}\mathsf M_{\infty,++}=0$. For $\varepsilon>0$ the
decaying subspace is obtained from the Riesz projector of $(P-R)^{-1}R$
for its eigenvalue group near $-1$ (a root $\mu$ of the pencil
corresponds to the eigenvalue $1/(\mu-1)$); since $\det(P-R)\neq0$ near
the limit point, this subspace depends smoothly on
$(\varepsilon,\alpha,b)$, without any statement on the individual roots.
Numerically, at $(\alpha,b)=(\tfrac12,1)$ the two small roots have moduli
$0.59/z$ and $0.67/z$ (axial, diagonal).

\emph{(iii) Closure and deficit.} With the closure of the semi-infinite
computation, $\mathsf S=V_++(\mathsf MV)_-$,
\[
 \mathsf S_\infty=\begin{pmatrix}1&n_\infty\\0&1\end{pmatrix},\qquad
 \det\mathsf S_\infty=1,
\]
i.e.\ $\mathsf S_\infty=\bigl(\begin{smallmatrix}1&1/2\\0&1\end{smallmatrix}\bigr)$
at $(\beta,b)=(\tfrac12,1)$; the closure is invertible near the limit
point. The geometric sum over the decaying subspace is $(I-T)^{-1}$ with
$\sigma(T)$ near $0$, hence smooth. The unscaled deficits are therefore
smooth in $(\varepsilon,\alpha,b)$ near $(0,\tfrac12,1)$, with the limit
Eq.~\eqref{eq:stiff-deficit}.

\emph{(iv) Conclusion.} The Jacobian~\eqref{eq:J-infinity} of the unscaled
deficits is invertible; the implicit function theorem in $\varepsilon$
gives the locally unique branch with $\alpha=\tfrac12+O(z^{-1})$ and
$b=1+O(z^{-1})$. Multiplying the deficits by $z$ would multiply the
Jacobian by $z$ and its determinant by $z^2$; the normalisation used here
is the unscaled one.

\paragraph{Status}
Lemma~\ref{lem:trt-deficit}, Corollary~\ref{cor:deficit-equivalence} and
the local branches near $z=0$ and near $z=\infty$ are proven as above,
including the explicit limit matrices of the stiff closure, which are
also checked against the reduced matrices of the semi-infinite code. The
connection of the two local branches is supported by the continuation of
Observation~\MatchObs{} only.

\clearpage

\bibliographystyle{apsrev4-2}
\bibliography{references}
\end{document}

% APS bibliography control entry. It sets the title style and has no citation number.
\makeatletter
\immediate\write\@auxout{\string\citation{PREtitles}}
\makeatother
\PaperHeader{Supplemental Material for\\[.25em]\PaperTitle}
This supplement covers immobile auxiliary variables, the formal
hydrodynamic limit, continuation of the wall parameters, additional
spectral and flow tests, computational cost and reproducibility.
The main text contains the angular response proof in
Appendix~A and the wall reduction and branch proofs
in Appendices~B and~C.
Numbers prefixed by S identify material in this supplement.
Other section, equation, figure and table numbers refer to the main text.

% =====================================================================
\section{Immobile auxiliary variables}
\label{app:immobile}
% =====================================================================

\paragraph{Bound with control of the extremes only}
If only $\rho(G_{\pm1})\le q<1$ is assumed, then, since
$|1-\mu|\in[1-q,1+q]$ for $|\mu|\le q$ and $\theta_s>0$,
\begin{equation}
 \theta_s=\frac{|\det(I-G_{-1})|}{|\det(I-G_{+1})|}
 \ge\Bigl(\frac{1-q}{1+q}\Bigr)^m .
 \label{eq:B-extremes}
\end{equation}
For $m=3$ the bound is attained by
\begin{equation}
 K=r\begin{pmatrix}-3&0&1\\8&0&-3\\0&1&0\end{pmatrix},\qquad
 \begin{aligned}
 \det(\lambda I-K)&=(\lambda+r)^3,\\
 \det(\lambda I-G_{-1})&=(\lambda-r)^3,
 \end{aligned}
\end{equation}
which gives $\theta_s=\bigl((1-r)/(1+r)\bigr)^3$. Its auxiliary block
$r\bigl(\begin{smallmatrix}0&-3\\1&0\end{smallmatrix}\bigr)$ has
eigenvalues $\pm\ii\sqrt3\,r$; at $\xi=0$ the physical row is
annihilated and these eigenvalues are in the spectrum of $G_0$, which
is therefore unstable for $r>1/\sqrt3$. Embedded in D2Q9 with
$A=e^{-z}$, $t=s_T=s_R=0$ and $\nuB=0.1$, the construction is unstable at
$z=200$ and $2000$; the spectral radius of the shear sector of a bounded
channel equals $\sqrt3\,r$ ($1.19938$ and $1.46260$).

\paragraph{Proposition~\ref{prop:Kint}}
For $K_{\rm int}$, the auxiliary block is
$r\bigl(\begin{smallmatrix}0&-1\\1&0\end{smallmatrix}\bigr)$,
$\det(I-K_{22})=1+r^2$, and the Schur complement gives
$\seff=-2r+K_{12}(I-K_{22})^{-1}K_{21}=-2r+2r^3/(1+r^2)=-2r/(1+r^2)$;
the characteristic polynomial
$\lambda(\lambda^2+2\xi r\lambda+r^2)$ and
$\theta_s=\bigl((1-r)/(1+r)\bigr)^2$ were verified symbolically
(\AppRefLit{S9}).
For every $\xi\in[-1,1]$ the non-zero roots are
$r(-\xi\pm\ii\sqrt{1-\xi^2})$, of modulus $r$.

\paragraph{Numerical checks}
Theorem~\ref{thm:schwarz} was tested on $10\,336$ random blocks with
$m=2$ to $5$, stable over a fine sampling of $[-1,1]$; no violation was
found. Lemma~\ref{lem:det-identity} was checked on $2000$ random blocks
to a relative error of $2\times10^{-14}$.

\subsection{Limitations of non-streamed auxiliary variables}
\label{subsec:immobile}
% ---------------------------------------------------------------------

Theorem~3.6 rests on the fact that, in a single population,
the $k=0$ decay factor of each deviatoric moment is also the factor that
enters the stationary viscosity. A natural way to separate the two is to
attach auxiliary variables to the stress, coupled through the collision
only and not streamed. Auxiliary kinetic variables of this kind
were introduced for viscoelastic fluids by Giraud et
al.~\cite{Giraud1997,Giraud1998}, through additional rest populations,
and by Dellar~\cite{Dellar2014}, through an abstract second stress that
takes part only in the collision; their purpose is a constitutive law
(the Jeffreys model), not the damping of stiff-drag transients. We show
that, for the reduced family that governs the shear sector, such a memory
cannot improve the order of the spectral gap. Whether a particular
published operator belongs to this family depends on the form of its
shear-sector restriction; we do not claim it for every variant.

\begin{definition}[Immobile stress memory]
\label{def:immobile}
Let $m\ge2$ and $K\in\mathbb R^{m\times m}$. The first coordinate is a
physical stress component, the other $m-1$ are auxiliary variables
updated by the collision only. The reduced transport family is
\begin{equation}
 G_\xi=\diag(\xi,I_{m-1})\,K,\qquad\xi\in[-1,1],
 \label{eq:G-xi}
\end{equation}
and the stationary factor of the block is
\begin{equation}
 \theta_s=\frac{\det(I-G_{-1})}{\det(I-G_{+1})}.
 \label{eq:theta-s}
\end{equation}
\end{definition}

The family~\eqref{eq:G-xi} is not a model assumption: on D2Q9 with
$A=t=0$ and odd moments annihilated by the collision, streaming acts on
$P_{xy}$ along a lattice axis exactly as multiplication by $\xi=\cos k$,
without leakage to $\rho$, $T$ or $R$, while immobile auxiliaries are
left unchanged. Thus $G_{+1}=K$ is the homogeneous collision and $G_{-1}$
the Nyquist one.

\begin{lemma}[Stationary elimination]
\label{lem:det-identity}
If $I-K_{22}$ is invertible, where $K_{22}$ is the auxiliary block of
$K$, then the stationary elimination of the auxiliary variables gives the
effective factor
$\seff=K_{11}+K_{12}(I-K_{22})^{-1}K_{21}$, and
$\theta_s=\Th(\seff)$.
\end{lemma}

\begin{proof}
Schur complements: $\det(I-K)=\det(I-K_{22})(1-\seff)$. The matrix
$G_{-1}$ is obtained from $K$ by changing the sign of its first row,
before subtraction from the identity; hence the Schur complement of
$I-K_{22}$ in $I-G_{-1}$ is $1+\seff$ and
$\det(I-G_{-1})=\det(I-K_{22})(1+\seff)$.
\end{proof}

For immobile auxiliaries the elimination is exact at every wavenumber,
because streaming does not act on them. For an augmented collision that
otherwise satisfies (H1)--(H4), Proposition~3.3
and Corollary~3.4 then hold with $s_m$ replaced by the
corresponding $\seff$, and with $A=e^{-z}$, $\Th(A)\to1$,
Requirement~R2 imposes $\theta_s=O(1/z)$ in at least one stress
sector, and in both if $\alpha$ stays bounded away from $0$ and $1$
(Eq.~(15)).

\begin{theorem}[Memory depth does not improve the spectral-gap order within the reduced immobile-memory family]
\label{thm:schwarz}
In Definition~\ref{def:immobile}, assume $\rho(G_\xi)\le q<1$ for every
$\xi\in[-1,1]$. Then, independently of $m$,
\begin{equation}
 \theta_s\ \ge\ \Bigl(\frac{1-q}{1+q}\Bigr)^2,
 \qquad\text{equivalently}\qquad
 q\ \ge\ \frac{1-\sqrt{\theta_s}}{1+\sqrt{\theta_s}}\quad(0<\theta_s\le1).
 \label{eq:schwarz}
\end{equation}
\end{theorem}

\begin{proof}
Only the first row of $G_\xi$ depends on $\xi$, linearly; hence
$p_\xi(\lambda)=\det(\lambda I-G_\xi)=\frac{1+\xi}2p_+(\lambda)+\frac{1-\xi}2p_-(\lambda)$
with $p_\pm=p_{\pm1}$. On $\Omega=\{|\lambda|>q\}\cup\{\infty\}$, no
$p_\xi$ vanishes. The rational function $R=p_-/p_+$ is therefore analytic
on $\Omega$ and takes no value in $(-\infty,0]$: $R(\lambda)=0$ would
contradict $p_-(\lambda)\neq0$, and $R(\lambda)=-c<0$ would give
$p_\xi(\lambda)=0$ for $\xi=(c-1)/(c+1)\in(-1,1)$. Since $\Omega$ is
simply connected on the Riemann sphere, the principal square root
$\sqrt R$ is analytic on $\Omega$ with positive real part, and
$\Phi=(1-\sqrt R)/(1+\sqrt R)$ maps $\Omega$ into the unit disc, with
$\Phi(\infty)=0$ because $p_+$ and $p_-$ are monic of the same degree.
The Schwarz lemma applied to $w\mapsto\Phi(q/w)$ on $|w|<1$ gives
$|\Phi(\lambda)|\le q/|\lambda|$, hence $|\Phi(1)|\le q$. Finally
$R(1)=\theta_s>0$ by Eq.~\eqref{eq:theta-s}, so
$\Phi(1)=(1-\sqrt{\theta_s})/(1+\sqrt{\theta_s})$.
\end{proof}

\begin{proposition}[The bound is sharp]
\label{prop:Kint}
For $r\in(0,1)$, the block
\begin{equation}
 K_{\rm int}=r\begin{pmatrix}-2&0&1\\2&0&-1\\0&1&0\end{pmatrix}
 \label{eq:Kint}
\end{equation}
satisfies $\det(\lambda I-G_\xi)=\lambda(\lambda^2+2\xi r\lambda+r^2)$, so
$\rho(G_\xi)=r$ for every $\xi\in[-1,1]$, and
$\seff=-2r/(1+r^2)$, $\theta_s=\bigl((1-r)/(1+r)\bigr)^2$.
\end{proposition}

\begin{proof}
Direct computation (verified symbolically, \AppRefLit{S1}).
\end{proof}

\begin{corollary}[Consequence for D2Q9 with exact momentum relaxation]
\label{cor:immobile-rate}
If each stress sector of a D2Q9 collision with $A=e^{-z}$ reduces, along
the lattice axis, to a family~\eqref{eq:G-xi} that is stable with radius
$q$ for all $\xi\in[-1,1]$, then Requirement~R2 implies
$1-q=O(z^{-1/2})$, the same order as the balanced MRT of
Theorem~3.6.
\end{corollary}

\begin{proof}
With $\Th(A)\to1$, Eq.~(16) applied to the effective
factors gives $\min(\theta_{s,xy},\theta_{s,\Delta})\le 12\nuB/(z\Th(A))=O(1/z)$;
Theorem~\ref{thm:schwarz}, applied to the sector that attains the
minimum, then gives $1-q\le2\sqrt{\theta_s}=O(z^{-1/2})$.
\end{proof}

\SuppBlock{s3_remarks}{Theorem~\ref{thm:schwarz} requires stability over the whole interval
$\xi\in[-1,1]$, and it is proven for the reduced family, not for every
augmented D2Q9 collision; general odd couplings are outside its scope.
The weaker bound obtained when only $\xi=\pm1$ is controlled, and the
embedding of $K_{\rm int}$ in the D2Q9 symbol, which redistributes the
trade-offs of Remark~3.7 without changing their order,
are discussed in Section~\ref{supp:immobile-remarks} of the
Supplemental Material.}

The architecture of Malaspinas et al.~\cite{Malaspinas2010}, which
transports the polymer stress by separate D2Q5 populations coupled to
the flow through finite-difference gradients, lies outside the class of
Definition~\ref{def:immobile}; it is not designed for, and has not been
analysed in, the stiff-drag limit.

% ---------------------------------------------------------------------

\subsection{Remarks on Theorem~\ref{thm:schwarz}}
\label{supp:immobile-remarks}
Three remarks delimit these results. First, Theorem~\ref{thm:schwarz}
requires stability over the whole interval $\xi\in[-1,1]$. If only the
extremes $\xi=\pm1$ are controlled, the weaker bound
$\theta_s\ge\bigl((1-q)/(1+q)\bigr)^m$ holds (\AppRefLit{S1})
and is attained for $m=3$, but the
corresponding three-dimensional block has an internal auxiliary pair
$\pm\ii\sqrt3\,r$ and is unstable inside the D2Q9 symbol as soon as
$r>1/\sqrt3$ (\AppRefLit{S1}); this is observed at $z=200$
and $2000$. Second, the block $K_{\rm int}$ embedded in D2Q9 with
$A=e^{-z}$ and $r=\qstar$ is stable on the sampled Brillouin zone at
$z=20$, $200$ and $2000$ ($\nuB=0.1$); its sampled kinetic radius exceeds
$r$ by $0.014$ at $z=20$ and by at most $0.002$ for $z\ge200$, and the
shear-sector radius of a bounded channel equals $r$, while the exact
momentum factor is kept; immobile memory thus redistributes the
trade-offs of Remark~3.7 but does not change their
order. Third, the theorem is proven for the reduced family, not for every
augmented D2Q9 collision; general odd couplings are outside its scope.

% =====================================================================
\section{Hydrodynamic limit}
\label{app:chapman-enskog}
% =====================================================================

This \InComplete{appendix}\InSupplement{section} gives the formal derivation behind
Proposition~5.3 and the perturbation formula of
Proposition~\ref{prop:nu-dyn}. The scaling is Eq.~(43).

\paragraph{Step 1: orders of the CoSR-specific parameters}
With $z=\varepsilon^2\zeta$, the exact expansions
$A=1-z+\tfrac12z^2+O(z^3)$, $B=1-\tfrac12z+O(z^2)$,
$\Hz=1+\tfrac{z^2}{12}-\tfrac{z^4}{720}+O(z^6)$ and
$w=\tfrac{z^2}{12}+O(z^4)$ give $w=O(\varepsilon^4)$ and
$1/\Hz-1=O(\varepsilon^4)$. Writing the \CoSR{} collision on $(\bm f,\bm h)$
in its linearised form about the rest state as
$C=\bigl(\begin{smallmatrix}C_{\rm E}+\Delta_{ff}&\Delta_{fh}\\\Delta_{hf}&\Delta_{hh}\end{smallmatrix}\bigr)$,
where $C_{\rm E}$ is the linearised collision of \expGuoPp{}, every block
$\Delta$ is $O(\varepsilon^4)$:
\begin{itemize}
\item stress coefficient of $\bm f$:
 $(s_m+a_m)-\sref=(s_{{\rm eff},m}-\sref)+w^2s_{{\rm eff},m}^2/(1-ws_{{\rm eff},m})$,
 with $s_{{\rm eff},m}-\sref=O(\alpha-\tfrac13)$;
\item stress coupling $a_m=ws_{{\rm eff},m}/(1-ws_{{\rm eff},m})=O(\varepsilon^4)$;
\item odd coefficient of $\bm f$: $(t+b)-\tL=b-w\tL=O(z^3)=O(\varepsilon^6)$
 by Proposition~4.5;
\item odd coupling $b=O(z^2)=O(\varepsilon^4)$; scalar factor
 $r_s-\sref=-w\sref=O(\varepsilon^4)$; odd equilibrium
 $\alpha-\tfrac13=O(z^3)=O(\varepsilon^6)$.
\end{itemize}
Numerically, for $\varepsilon$ from $1/8$ to $1/128$, the largest entry of
$\Delta_{ff}$ is $1.157\,\varepsilon^4$ and those of $\Delta_{fh}$ and
$\Delta_{hf}$ are at most $0.83\,\varepsilon^4$.

\paragraph{Step 2: the auxiliary population remains $O(\varepsilon^6)$}
The sources of $\bm h$ are $X^{h\star}=-a_m(n_X+X^h)$ and
$\bm Q^{h\star}=-b\Res$, where $n_X$ is the exact non-equilibrium stress
of the nonlinear operator, Eq.~(35), which includes the half
force source and the nonlinear equilibrium~(32), and $\Res$ is
the odd residual. They vanish for the force-corrected reference state
(equilibrium shifted by $\tfrac12S_X$), not necessarily for the standard
equilibrium alone. Assume a regular hydrodynamic expansion of $\bm f$ with
well-prepared initial data. Then the even non-equilibrium part of $\bm f$
is $O(\varepsilon^2)$ and the odd one $O(\varepsilon^3)$, so that
$n_X=O(\varepsilon^2)$ and the part of $\Res$ coming from $\bm f$ is
$O(\varepsilon^3)$. Since streaming preserves norms and the auxiliary
moments are reset except $X^h$ and $\bm Q^h$, the exact nonlinear update
gives, with $a_m,b=O(\varepsilon^4)$,
\[
 \|\bm h^{n+1}\|\le C\varepsilon^6+C\varepsilon^4\|\bm h^n\| ,
\]
uniformly in $n$. With $\bm h^0=\bm 0$ this yields
$\sup_n\|\bm h^n\|=O(\varepsilon^6)$, without accumulation. The feedback
of $\bm h$ on $\bm f$ passes through $a_mX^h$ and through the auxiliary
part $b(\bm Q^h-\alpha\bm j^h)$ of $b\Res$, and is $O(\varepsilon^{10})$.
The physical part $b(\bm Q-\alpha\bm j)$ of $b\Res$ does not involve
$\bm h$: it is part of the odd coefficient of $\bm f$ in Step~1, and is
$O(\varepsilon^4)\cdot O(\varepsilon^3)=O(\varepsilon^7)$.

\paragraph{Step 3: reduction to the exponential TRT}
The blocks of Step~1 are linear maps. For the nonlinear operator the same
decomposition holds with $C_{\rm E}$ and $\Delta$ acting on the
non-equilibrium moments: the collision of \CoSR{} is affine in the
non-equilibrium moments of $\bm f$ and in the auxiliary moments, with
coefficients that depend on $z$ only, and its nonlinearity lies entirely
in the equilibria and the force sources. For the physical population these
coincide with those of \expGuoPp{}, including the nonlinear
equilibrium~(32), except for the odd equilibrium ratio
$\alpha$, whose effect is the term $\bm\delta_{\rm eq}$ below. By Steps
1--2, one step of \CoSR{} for $\bm f$ therefore reads
$\bm f^\star=C_{\rm E}\bm f+\Delta_{ff}(\bm f-\bm f^{\rm eq})+\bm\delta_{\rm eq}+O(\varepsilon^{10})$,
with $\Delta_{ff}(\bm f-\bm f^{\rm eq})=O(\varepsilon^6)$ and
$\bm\delta_{\rm eq}=(\alpha-\tfrac13)O(\varepsilon)=O(\varepsilon^7)$. All
deviations from \expGuoPp{} enter the Chapman--Enskog hierarchy at order
$\varepsilon^5$ or higher. Up to $O(\varepsilon^3)$, the dynamics of $\bm f$
is that of the TRT with exponential momentum update, $\eta=\cs/\Hz$,
$\tau^+=\tfrac12+3\nuB/\Hz$ and $\Lambda=3/16$.

\paragraph{Step 4: expansion of the exponential TRT}
Following~\cite{JunkKlarLuo2005,Ginzburg2008Brinkman} with the Guo-type
forcing~\cite{GuoZhengShi2002}:
\begin{itemize}
\item order $\varepsilon^0$: $\bm f^{(0)}=w_i\rho_0$, $\bm h^{(0)}=\bm 0$;
\item order $\varepsilon^1$: $f_i^{(1)}=w_i\rho_0\bm c_i\!\cdot\!\bm u/\cs$, with
 moments $0$, $\rho_0\bm u$ and zero second moment;
\item order $\varepsilon^2$: the zeroth moment gives $\nabla\!\cdot\bm u=0$; the
 even non-equilibrium part is
 $\bm\Pi_{\rm neq}^{(2)}=-\rho_0\cs\tau^+(\nabla\bm u+\nabla\bm u^{\mathsf T})$;
\item order $\varepsilon^3$: the exact momentum update gives
 $\bm j^\star-\bm j=\varepsilon^3(\bm g_3-\zeta\rho_0\bm u)+O(\varepsilon^5)$;
 the centred velocity and the sources $\pm\tfrac12S$ reproduce the
 $(1+s)/2$ structure of Guo's forcing and remove the discrete forcing
 error at this order; the convective coefficient $1/\Hz=1+O(\varepsilon^4)$.
 The first moment gives Eq.~(44) with
 $\nu=\cs(\tau^+-\tfrac12)=\nuB/\Hz=\nuB+O(\varepsilon^4)$.
\end{itemize}
The coefficient $\nuB/\Hz$ is the viscous coefficient of the reference
TRT in this expansion; it is not an exact dynamic viscosity at arbitrary
$z$ (Section~\ref{subsec:dynamic-viscosity}). No contribution of the
auxiliary population appears at these orders.

\paragraph{Dynamic viscosity}
Let $A$ be a simple eigenvalue of $C$ with right and left eigenvectors
$\bm r$, $\bm l$, $\bm l^{\mathsf T}\bm r=1$, and expand
$S(k\bm n)=I-\ii kV-\tfrac{k^2}2V^2+O(k^3)$ with $V=\diag(\bm n\cdot\bm c_i)$.
Second-order perturbation of the eigenvalue of $G=SC$ gives
\[
 \lambda(k)=A\Bigl[1-\ii k\,\bm l^{\mathsf T}V\bm r
 -k^2\Bigl(\tfrac12\bm l^{\mathsf T}V^2\bm r
 +\bm l^{\mathsf T}VC\,(A-C)^{\#}V\bm r\Bigr)\Bigr]+O(k^3),
\]
where $(A-C)^{\#}$ is the reduced resolvent on the complement of $\bm r$.
For the transverse momentum mode of a TRT member of $\Ad$ along a
lattice axis, $\bm l^{\mathsf T}V\bm r=0$ by symmetry,
$\tfrac12\bm l^{\mathsf T}V^2\bm r=\tfrac16$, and the reduced resolvent acts
on the shear stress through the factor $s/(A-s)$, with weight
$\tfrac13$; hence $\nu_{\rm dyn}=\tfrac13\bigl[\tfrac12+s/(A-s)\bigr]$.
For $z=1$, $\nuB=0.1$ this gives $\nu_{\rm dyn}=0.023810$ for Guo's
scheme, in agreement with the eigenvalue computed directly from the
$9\times9$ symbol.

\subsection{Stationary versus dynamic viscosity}
\label{subsec:dynamic-viscosity}
% ---------------------------------------------------------------------

The Brinkman viscosity enters an unsteady computation through the
transverse hydrodynamic eigenvalue. Along a lattice axis or diagonal,
let $\lambda_{\rm hyd}(k)$ be the eigenvalue of $G(k\bm n)$ that tends to
$A(z)$ as $k\to0$, and define the dynamic coefficient by
\begin{equation}
 \lambda_{\rm hyd}(k)=A(z)\bigl[1-\nu_{\rm dyn}k^2\bigr]+O(k^4).
 \label{eq:nu-dyn}
\end{equation}

\begin{proposition}[Dynamic viscosity in the weak-drag limit]
\label{prop:nu-dyn}
For the TRT members of $\Ad$ with $\alpha=1/3$, stress factor $s$ and
$A\neq s$, along a lattice axis, second-order perturbation of the eigenvalue $A$, which is simple in the
invariant transverse sector, gives
$\nu_{\rm dyn}=\tfrac13\bigl[\tfrac12+s/(A-s)\bigr]$. For Guo's scheme,
for \expGuoPp{} and for \CoSR{},
\begin{equation}
 \nu_{\rm dyn}=\nuB+\Bigl(3\nuB^2-\frac1{12}\Bigr)z+o(z),\qquad z\to0.
 \label{eq:nu-dyn-small-z}
\end{equation}
\end{proposition}

\begin{proof}
For Guo and \expGuoPp{}, $A=1-z+O(z^2)$ and $s=s_0+O(z^2)$ with
$s_0=(6\nuB-1)/(6\nuB+1)$, so that
$\tfrac12+s/(A-s)=\tfrac12\Th(s_0)+z\,s_0/(1-s_0)^2+O(z^2)$; with
$\tfrac12\Th(s_0)=3\nuB$ and $s_0/(1-s_0)^2=(36\nuB^2-1)/4$, this is
Eq.~\eqref{eq:nu-dyn-small-z}. For \CoSR{} the collision differs from
that of \expGuoPp{} by $O(z^2)$ (Proposition~5.3(i)),
which does not affect the $O(z)$ term. The perturbation formula is
derived in \AppRefLit{S2}.
\end{proof}

The coefficient of $z$ is negative for $\nuB<1/6$: at finite stiffness
the dynamic and stationary viscosities differ, for all three operators,
by $O(z)$. For $\nuB=0.1$, $(1-\nu_{\rm dyn}/\nuB)/z=0.5335$, $0.5336$ and
$0.5336$ for Guo, \expGuoPp{} and \CoSR{} at $z=10^{-3}$, against the
predicted $1/(12\nuB)-3\nuB=0.5333$. In the stiff regime the definition
\eqref{eq:nu-dyn} loses its physical meaning: $A=e^{-z}$ is exponentially
small, and $\nu_{\rm dyn}$ measures a relative correction to a factor
that no longer represents a resolved hydrodynamic decay. For \CoSR{}
$\nu_{\rm dyn}$ is moreover slightly anisotropic at finite $z$ ($0.020426$
at $0^\circ$ and $0.020493$ at $45^\circ$ for $z=1$, $\nuB=0.1$). For
these reasons the Brinkman viscosity targeted by \CoSR{} is the
stationary coefficient of Section~5.3; no claim is
made on $\nu_{\rm dyn}$ beyond Proposition~\ref{prop:nu-dyn}.

\section{Secondary numerical checks}
\label{supp:checks}

\subsection{Angular law of the stationary shear coefficient}
This check concerns Proposition~3.3.
\begin{observation}
\label{obs:transverse}
Equation~(13) was checked against the full $9\times9$
stationary response, computed independently in raw moments, for 12\,960
combinations of $z\in[0.5,2000]$, $A$ (exponential, trapezoidal and
free), $s_{xy},s_\Delta\in[-0.9,0.5]$, three values of $t$ and three
odd equilibria; the largest relative deviation over five orientations
is $1.2\times10^{-7}$ (\AppRefLit{S9}).
\end{observation}

\subsection{Isotropic stationary Brinkman viscosity of \CoSR{}}
This check concerns Section~5.3.
\begin{observation}
\label{obs:nu-stat}
The coefficient $\nu_{\rm stat}$ extracted from the stationary linear
response of the full $18\times18$ symbol to a transverse force, as
$(1/\hat U_p-z)/k^2$ extrapolated to $k\to0$ and without using
Proposition~3.3, equals $0.1000000$ ($\nuB=0.1$) at
$\theta=0^\circ$, $22.5^\circ$ and $45^\circ$ for $z=0.1$, $1$, $30$ and
$1000$; the only deviation, $8\times10^{-7}$ at $z=1000$ and
$22.5^\circ$, is due to conditioning ($\nuB k^2/z\approx10^{-8}$).
\end{observation}

\subsection{Diffusive limit}
This check concerns Proposition~5.3.
\begin{observation}
\label{obs:hydro-limit}
Under the scaling~(43) with $\zeta=10$ and a
wavevector $\bm k=\varepsilon\kappa(1,1)/\sqrt2$, $\kappa=2\pi$, the
transverse eigenvalue satisfies $(1-\lambda)/\varepsilon^2\to\zeta+\nuB\kappa^2$
with an error divided by four at each halving of $\varepsilon$, from
$\varepsilon=1/8$ to $1/256$; the phase speed of the pressure branch
divided by $\varepsilon$ tends to $c_s$ at second order. The transverse
eigenvalues of \CoSR{} and \expGuoPp{} agree to $2\times10^{-9}$ at
$\varepsilon=1/8$ and to round-off for smaller $\varepsilon$.
\end{observation}

\section{Matching continuation}
\label{supp:continuation}
This section details the numerical solution of the matching
system~(49) (Section~6.4).
Equation~(49) is solved by a predictor--corrector
continuation in $w$, with a Newton-type solver (tolerance $10^{-10}$),
acceptance of a step when the residual is below $10^{-8}$, $0<\alpha<1$
and the parameter change is small, and step halving otherwise; a second,
finer continuation is used if the first one stalls.

\begin{observation}[Matching campaign]
\label{obs:matching}
For seven viscosities, $\nuB=0.01$, $0.02$, $0.05$, $0.1$, $0.2$, $0.3$
and $0.5$, with twelve values of $z\in[10^{-3},3000]$, and for
$\nuB=0.03$, $0.15$ and $0.4$ with
twenty-five values of $z$ in the same range (159 configurations), the
continuation reaches $w(z)$ in every case, in 16 to 62 steps. The
archived values satisfy $\tfrac13-10^{-7}\le\alpha<\tfrac12$ and
$-0.16\le b<1$. Seven values of $\alpha$ are below $\tfrac13$,
with a minimum of $0.333333241821$. In
the weak-drag limit the leading coefficient of $b$ is negative for
$\nuB>1/8$, consistently with Eq.~(38); on the stiff
branch $b$ tends to one for every $\nuB$. The smallest singular value of the Jacobian of
$\mathbf F$ is $5\times10^{-3}$, attained at $z=10^{-3}$, $\nuB=0.5$, in
agreement with the degeneracy of the resolved limit removed by the
rescaling of Section~6.3. In finite channels of $16$
and $64$ layers, in both orientations, the errors of \CoSR{} on the
transported flux (against the continuous and the discrete Brinkman
fluxes) and on the nodal velocity profile are at most $1.000006$
times the corresponding absolute errors of Guo's scheme. The largest
sampled modulus of the Fourier symbol at $\bm k\neq\bm 0$ is
approximately $0.9999993$.
\end{observation}

\begin{figure}[!htbp]
\centering
\includegraphics[width=0.95\textwidth]{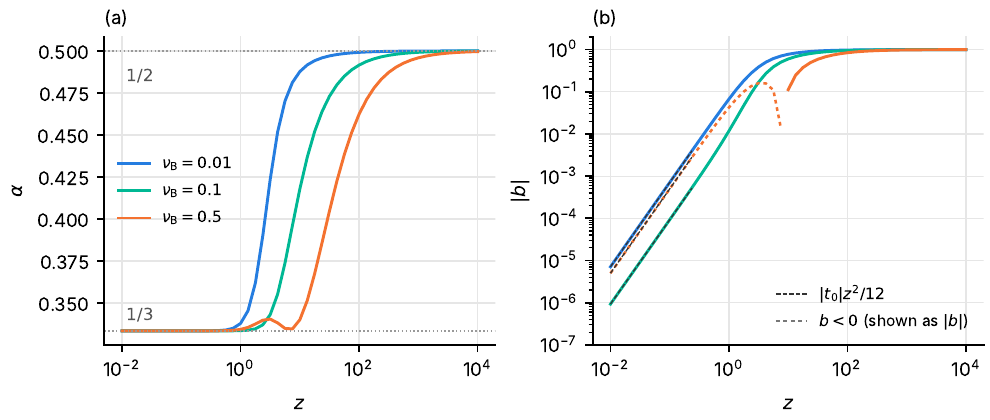}
\caption{Parameters of \CoSR{} v1.0 from the matching continuation:
(a) odd ratio $\alpha$; (b) $|b|$, dotted where $b<0$, with the
small-stiffness branch $|t_0|z^2/12$ (dashed).}
\label{fig:parameters}
\end{figure}

\section{Complete spectra at strong stiffness}
\label{supp:full_spectra}
\begin{figure}[!htbp]
\centering
\includegraphics[width=\textwidth]{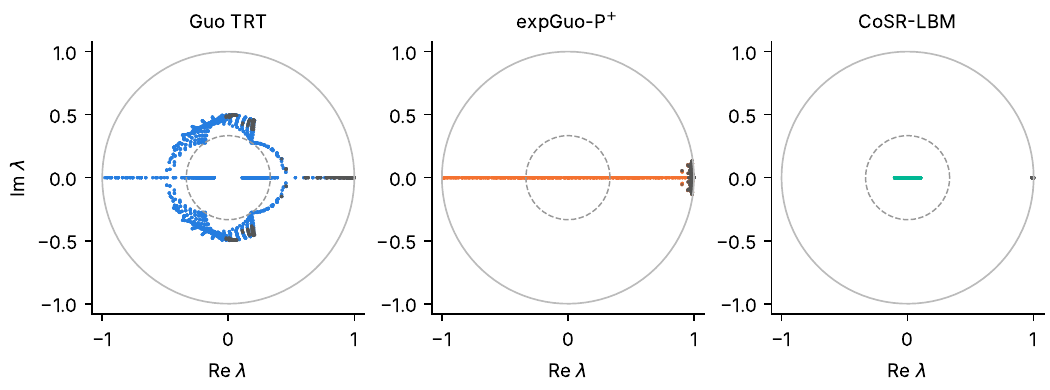}
\caption{Eigenvalues of the collision--streaming symbol $G(\bm k)$ over a
$32\times32$ grid of the Brillouin zone, $z=200$, $\nuB=0.1$. Grey: density
branch (for the comparators, the eigenvalue of largest density content,
a numerical criterion); coloured: kinetic eigenvalues. Solid circle:
$|\lambda|=1$; dashed circle: $|\lambda|=\tfrac13$.}
\label{fig:spectra}
\end{figure}

\section{Details of the validation tests}
\label{supp:validation}

\subsection{V0: verification of the implementation}
For each operator and for the four parameter pairs
$(z,\nuB)=(0.01,0.1)$, $(3,0.3)$, $(30,0.02)$ and $(3000,0.1)$:
the rest equilibrium is invariant under the nonlinear collision to
$2\times10^{-16}$; the finite-difference linearisation of the nonlinear
collision equals the matrix $C$ used in Sections~3
and~7 to $1.4\times10^{-9}$; and one Fourier step of the
code equals the symbol $G(\bm k)$ to $1.7\times10^{-10}$; the
linearised force injection equals the vector $\Gamma$ of the analyses to
$1.9\times10^{-10}$. These are verifications of the implementation, not
physical validations. The homogeneous
forced fixed point is $\rho\bm U=\bm g/z$ to round-off
(Lemma~2.1).

\subsection{V1b--V1c: Couette--Brinkman flow}
\label{supp:V1bc}
A channel of $H=32$ layers, with a fixed lower wall and an upper wall
moving at $U_w=10^{-5}$ (halfway bounce-back with the moving-wall
correction), is run at $\nuB=0.1$ for $z=10^{-3}$, $0.1$, $1$, $30$ and
$300$, i.e.\ $\delta=10$ to $0.018$ cell. The continuous solution is
$u(y)=U_w\sinh(y/\delta)/\sinh(H/\delta)$, with flux
$Q_C=U_w\delta\tanh\bigl(H/(2\delta)\bigr)$. Three fluxes are compared:
$Q_C$, the nodal quadrature $Q_{\rm nod}=\sum_n u(y_n)$ of the exact
profile at the nodes $y_n=n-\tfrac12$, and the macroscopic lattice flux
$J_{\rm macro}=\sum_n\rho_nU_n$ reconstructed from the centred velocity;
since the density stays equal to $\rho_0=1$ to $4\times10^{-14}$ in these
runs, $J_{\rm macro}$ is computed as $\sum_nU_n$.
In the steady state the three operators give the same $J_{\rm macro}$ to
three or four digits (Table~\ref{tab:V1c}). For $\delta\ge1$ the
deviation of $J_{\rm macro}$ from $Q_C$ is mostly a quadrature error
($Q_{\rm nod}/Q_C-1=-0.040$ against $J_{\rm macro}/Q_{\rm nod}-1=-0.017$
at $z=0.1$). For a sub-grid layer the nodal values of the exact profile
vanish ($Q_{\rm nod}/Q_C=3\times10^{-3}$ and $7\times10^{-11}$ at $z=30$
and $300$) and only fluxes are meaningful: $J_{\rm macro}$ is $16\%$ of
$Q_C$ at $z=30$ and $5\%$ at $z=300$, for all three operators.

The macroscopic flux is not the flux transported along the links. In the
steady state, the momentum balance of the wall layer gives, per column,
\begin{equation}
 J_{\rm link}=J_{\rm macro}-\tfrac12\alpha_w\rho_0U_w,
 \label{eq:link-flux}
\end{equation}
where $J_{\rm link}$ is the mass flux carried by the streamed populations
through a face normal to the wall and $\alpha_w$ is the odd ratio of the
moving-wall correction ($\alpha_w=\tfrac13$ for Guo's scheme and
\expGuoPp{}, $\alpha_w=\alpha$ for \CoSR{}); Eq.~\eqref{eq:link-flux} holds
in the runs to $3\times10^{-9}U_w$ or better. When the layer is sub-grid,
$J_{\rm macro}$ is small and the correction dominates:
$J_{\rm link}/Q_C=-2.73$ and $-9.08$ for Guo's scheme and \expGuoPp{},
against $-3.92$ and $-13.57$ for \CoSR{}, at $z=30$ and $300$. All three
operators reverse the transported flux of the moving layer, and since
$\alpha\to\tfrac12$ on the stiff branch, the ratio of the transported
fluxes of \CoSR{} and Guo's scheme tends to $3/2$. This is the main origin
of the larger interior error of \CoSR{} in the stiff cavity of V5b
(Section~9).

\begin{figure}[t]
\centering
\includegraphics[width=\textwidth]{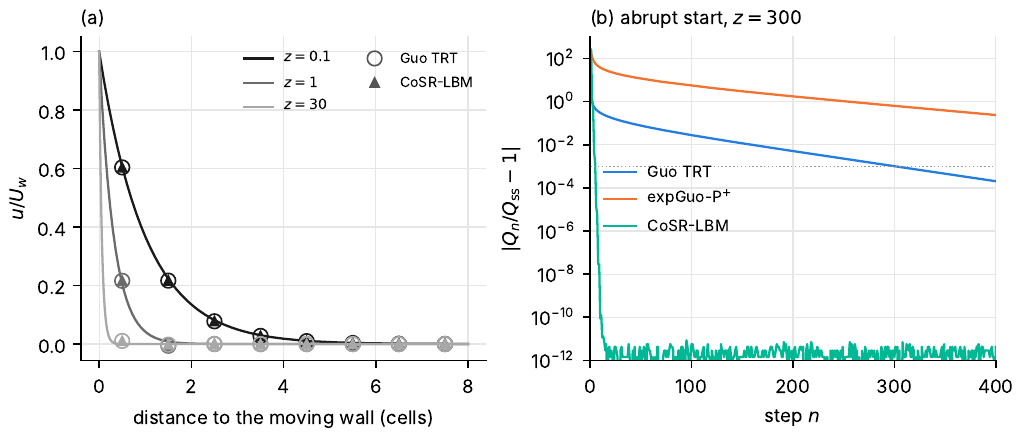}
\caption{V1b--V1c, Couette--Brinkman flow, $H=32$, $\nuB=0.1$. (a) Steady
velocity near the moving wall: exact profile (lines) and lattice values
of Guo's scheme (circles) and \CoSR{} (triangles); \expGuoPp{} coincides
with them. (b) Abrupt start of the wall at $z=300$: deviation of the
macroscopic flux from the steady flux of each scheme; dotted line:
$10^{-3}$.}
\label{fig:couette}
\end{figure}

For the abrupt start of the wall (V1c), the exact solution is
\[
 u(y,t)=u(y)+\frac{2U_w}H\sum_{m\ge1}\frac{(-1)^mk_m}{k_m^2+\delta^{-2}}
 \sin(k_my)\,e^{-(z+\nuB k_m^2)t},\qquad k_m=\frac{m\pi}H,
\]
compared with the lattice state after $n$ steps at $t=n$. \SuppBlock{s8_V1c_lowz}{At low and
moderate stiffness ($z\le1$) the three operators reproduce the physical
transient (Table~\ref{tab:V1c}).}
In the stiff regime the physical transient is shorter than one step and
the comparison measures the numerical start-up. From rest, the wall
correction injects the momentum $\alpha_w\rho_0U_w$ into the first layer,
and the reconstructed velocity of that layer after the first step is
exactly $U_x^1/U_w=\tfrac12(1+A)\alpha_w$: $0.021$ and $0.0022$ for Guo's
scheme at $z=30$ and $300$, $1/6$ for \expGuoPp{}, and $0.236$ and $0.249$
for \CoSR{}, which tends to $1/4$, whereas the exact solution at the first
node is exponentially small. Relative to the very small steady flux of the
sub-grid layer, the largest flux is $25$ and $264$ times the steady value
for \CoSR{} at $z=30$ and $300$ ($18$ and $177$ for \expGuoPp{}, $2.2$ and
$2.3$ for Guo's scheme). After this initial wall-induced overshoot,
\CoSR{} rapidly damps the remaining kinetic transient: from the second
step on the largest flux is $1.41$ and $1.44$ times the steady value
(Guo: $1.50$ and $1.69$; \expGuoPp{}: $8.2$ and $88$), and the flux stays
within $0.1\%$ of its own steady value after $7$ and $6$ steps, against
$39$ and $301$ steps for Guo's scheme and $90$ and more than $400$ for
\expGuoPp{}, whose wall layer oscillates with alternating sign as
predicted by its stress factor $s\to-1$ (Figure~\ref{fig:couette}). These
counts refer to the steady state of each scheme, which is not the
continuous solution of the sub-grid layer.

\SuppBlock{s8_tab_V1c}{}
% ---------------------------------------------------------------------

At low and
moderate stiffness ($z\le1$) the three operators reproduce the physical
transient: the flux is within $0.1\%$
of its steady value after $3331$, $55$ and $5$ steps at $z=10^{-3}$,
$0.1$ and $1$, against $3330$, $55$ and $6$ for the exact solution, and
the nodal error after the first ten steps is at most $1.4\times10^{-2}U_w$.

\begin{table}[t]
\centering
\small
\caption{V1b--V1c, Couette--Brinkman flow, $H=32$, $\nuB=0.1$: steady
macroscopic lattice flux relative to the continuous flux, and first step from which
the flux stays within $0.1\%$ of its steady value after an abrupt start
of the wall (exact solution: $t_{\rm ex}$). The steady fluxes of the
three operators agree to the digits shown.}
\label{tab:V1c}
\begin{tabular}{@{}rrrrrrr@{}}
\toprule
$z$ & $\delta$ & $J_{\rm macro}/Q_C-1$ & Guo & \expGuoPp{} & \CoSR{} & $t_{\rm ex}$\\
\midrule
$10^{-3}$ & $10$ & $-5.7\times10^{-4}$ & $3331$ & $3331$ & $3331$ & $3330$\\
$0.1$ & $1$ & $-0.057$ & $55$ & $55$ & $55$ & $55$\\
$1$ & $0.32$ & $-0.33$ & $5$ & $5$ & $5$ & $6$\\
$30$ & $0.058$ & $-0.84$ & $39$ & $90$ & $7$ & $1$\\
$300$ & $0.018$ & $-0.95$ & $301$ & $>400$ & $6$ & $1$\\
\bottomrule
\end{tabular}
\end{table}

\subsection{V2: pressure-driven start-up}
\label{subsec:V2}
% ---------------------------------------------------------------------

A homogeneous porous column of $L$ nodes between two pressure reservoirs
tests Requirement~R1. Two protocols must be distinguished.

\emph{P1: established pressure gradient.} The affine density profile is
imposed at local equilibrium. The first-step face flux, relative to the
Darcy flux $J_D$, is $\tanh(z/2)$ for \expGuoPp{} and \CoSR{}, and $z/2$
for Guo's scheme, as predicted in~\cite{Bettaibi2026expGuoP}: the
exponential update removes the initial flux overshoot. For $z\ge10$,
\CoSR{} and \expGuoPp{} stay within $1\%$ of their steady flux at every
step, whereas Guo's scheme needs $445$ to $9490$ steps for $z=10$ to
$200$ at $L=16$, and does not meet the tolerance within the cap of
$2\times10^4$ steps at $z=2000$.
The steady flux satisfies $J_{\rm ss}/J_D=(L+1)/(L+\Th(A))$ for the
linearised problem; with the exponential update $J_{\rm ss}/J_D-1$ is
below $5\times10^{-6}$ for $z\ge10$ at $L=16$, whereas Guo's scheme keeps
an error of $5$ to $6\%$.

\emph{P2: abrupt start from rest.} The reservoir densities are imposed
abruptly on a fluid at rest, and the pressure must diffuse physically
through the column. The mid-column flux is compared with the continuous
pressure diffusion with $D_p=\cs/z$; Table~\ref{tab:V2} gives the largest
deviation.

\begin{table}[t]
\centering
\small
\caption{V2 (P2): $\max_n|J^n/J_{\rm ss}-J_{\rm ref}^n/J_{\rm ss}|$ for
an abrupt pressure start, $L=16$; $J_{\rm ref}$ is the continuous
pressure diffusion with $D_p=\cs/z$.}
\label{tab:V2}
\begin{tabular}{@{}lrrr@{}}
\toprule
$z$ & Guo & \expGuoPp{} & \CoSR{}\\
\midrule
$3$ & $2.4\times10^{-2}$ & $1.9\times10^{-2}$ & $1.5\times10^{-2}$\\
$20$ & $1.1\times10^{-1}$ & $8.3\times10^{-2}$ & $3.1\times10^{-3}$\\
$200$ & $8.2$ & $1.4$ & $3.4\times10^{-3}$\\
$2000$ & $1.1\times10^{2}$ & $4.3$ & $3.8\times10^{-3}$\\
\bottomrule
\end{tabular}
\end{table}

Guo's scheme produces staggered oscillations of the flux whose amplitude
grows like $z$; \expGuoPp{} removes most of them but keeps a slowly
damped kinetic overshoot; \CoSR{} follows the continuous diffusion to a
few $10^{-3}$, with the flux confined to $[-4.4\times10^{-4},\,1]J_{\rm ss}$.
\CoSR{} does not reach the steady state faster in this protocol: the
last step outside $1\%$ of the steady flux is $23\,240$ against $20\,428$
for Guo's scheme at $z=200$, because the time scale is that of the
physical pressure diffusion, which all three operators reproduce. What
\CoSR{} changes is the fidelity of the transient, not its duration.

% ---------------------------------------------------------------------

\subsection{V3: forced Taylor--Green vortex}
\label{subsec:V3}
% ---------------------------------------------------------------------

A steady Taylor--Green vortex $\bm U=U_0(\sin kx\cos ky,-\cos kx\sin ky)$,
$k=2\pi/N$, $N=32$, is maintained by the force
$\bm g=\rho_0(z+2\nuB k^2)\bm U$; the convective term is balanced by the
pressure $p=p_0+\tfrac14\rho_0U_0^2(\cos2kx+\cos2ky)$. At $U_0=10^{-6}$
the measured amplitude equals the exact linear prediction of each
discrete operator to $10^{-11}$, and the three operators reproduce the
continuous amplitude to $3.1\times10^{-5}$ at $z=1$. \SuppBlock{s8_V3}{At finite amplitude,
$U_0=10^{-2}$, the relative pressure error isolates the convective
consistency (Proposition~5.2). Without the
scaling~(32), the exponential collision overestimates the
convective pressure by a factor close to $\Hz\simeq z/2$ (error $52.6$
at $z=100$); with it, \expGuoPp{} has the error of Guo's scheme
($0.38$), and the complete \CoSR{} architecture reduces it further to
$1.7\times10^{-2}$. The mechanism of this second reduction has not been
analysed and is reported as an observation; the velocity errors of
\CoSR{} and Guo's scheme are comparable. The complete table is given in
Section~\ref{supp:validation} of the Supplemental Material.
}
% ---------------------------------------------------------------------

At finite amplitude,
$U_0=10^{-2}$, the pressure error isolates the convective consistency
(Proposition~5.2):

\begin{center}
\small
\begin{tabular}{@{}lrrrr@{}}
\toprule
$z$ & Guo & exp.\ TRT, standard $\bm\Pi^{\rm eq}$ & \expGuoPp{} & \CoSR{}\\
\midrule
$10$ & $3.2\times10^{-2}$ & $4.0$ & $3.3\times10^{-2}$ & $8.0\times10^{-3}$\\
$100$ & $3.8\times10^{-1}$ & $52.6$ & $3.8\times10^{-1}$ & $1.7\times10^{-2}$\\
\bottomrule
\end{tabular}
\end{center}

\noindent(relative $L^2$ error of the physical pressure $p'=\cs\rho'$ over
the domain, normalised by the pressure amplitude $\rho_0U_0^2/4$; the third column is the exponential TRT with corrected
$\tau_+$ but the standard quadratic equilibrium). Without the
scaling~(32) the exponential
collision overestimates the convective pressure by a factor close to
$\Hz\simeq z/2$. Two contributions must be separated: the factor $1/\Hz$
of Eq.~(32) removes this inflation, as \expGuoPp{} shows;
the complete \CoSR{} architecture further reduces the residual pressure
error, by a factor 22 with respect to Guo's scheme at $z=100$. The
mechanism of this second reduction has not been analysed and is reported
as an observation. The velocity errors of \CoSR{} and Guo's scheme are
comparable ($5.3\times10^{-5}$ against $6.1\times10^{-5}$ at $z=100$).

\subsection{V4a: construction of the density projectors}
In V4a (Section~8.3) the density group is removed from the
initial noise mode by mode.
The removed group is defined by its Riesz projector, computed for each
$\bm k$ from an ordered Schur decomposition
$G=Z\bigl(\begin{smallmatrix}T_\rho&T_{12}\\0&T_{\rm kin}\end{smallmatrix}\bigr)Z^\dagger$
as $\Pi_\rho=Z\bigl(\begin{smallmatrix}I&X\\0&0\end{smallmatrix}\bigr)Z^\dagger$,
where $X$ solves the Sylvester equation $T_\rho X-XT_{\rm kin}=T_{12}$,
with the conjugate symmetry $\Pi_\rho(-\bm k)=\overline{\Pi_\rho(\bm k)}$
imposed before the inverse Fourier transform. For \CoSR{} the removed
group is the eigenvalue closest to one, which is justified by
Theorem~7.5; it has rank one at all $32\times32=1024$
wavenumbers, and its smallest distance to the rest of the spectrum over
these wavenumbers is $0.547$, $0.887$ and $0.967$ at $z=20$, $200$ and
$2000$, consistent with the separation $\gamma\ge\tfrac13$ of the theorem.
For the comparators no separation is proven, and the removed group is
defined by a numerical criterion. The main protocol (criterion A) removes
the eigenvalue of largest density content, together with its conjugate
when complex (rank one or two). Two variants are reported as a
sensitivity analysis: criterion B removes the eigenvalue closest to one
and its conjugate; criterion C removes every eigenvalue whose normalised
density content is at least one half, with the group closed under
conjugation (rank up to six). For \CoSR{} the three criteria select the
same group. In all runs the projectors are idempotent and commute with
$G$ to $10^{-12}$, and the initial leakage into the removed group is
below $10^{-14}$. The step counts are those of the first crossing of the
threshold.

\subsection{V4c: ghost-mode filtering}
\label{supp:V4c}
A natural alternative is to filter the non-hydrodynamic modes of a
single population, as in regularised
collisions~\cite{LattChopard2006,Coreixas2017Recursive}. Following the
ghost-mode removal of Yu et al.~\cite{YuEtAl2026PTRT}, which builds on
their TRT regularised model~\cite{YuEtAl2025TRTRLB}, we define a diagnostic variant
\expGuoPp{}-GF, inspired by but not identical to their P-TRT operator, in which, after the collision of \expGuoPp{}, the
component of the fourth-order mode $(c_x^2-\tfrac13)(c_y^2-\tfrac13)$ is
reset to its linear equilibrium; mass, momentum and deviatoric stresses
are unchanged. At $\bm k=\bm 0$ the deviatoric moments form an invariant
sector of the collision, so their factor $s$, with
$\Th(s)=6\nuB/\Hz$, remains an eigenvalue of the kinetic spectrum, and
$|s|\to1$ as $z\to\infty$ whatever the treatment of the scalar moments:
ghost filtering cannot remove the obstruction of
Theorem~3.6. On the $32\times32$ grid ($\nuB=0.1$) the
sampled kinetic radius of the filtered variant is $0.942$ and $0.997$ at
$z=20$ and $200$ (\expGuoPp{}: $0.942$ and $0.994$; \CoSR{}: $0.311$ and
$0.103$), and at $z=2000$ the filtered symbol is unstable, with spectral
radius $1.0097$ at $\bm k=(\pi,-7\pi/16)$. Along the V4a trajectory at
$z=200$, the filtered variant decays more slowly than \expGuoPp{} itself
and does not reach $10^{-6}$ within $1200$ steps
(Figure~6). Cancelling one collision
eigenvalue does not by itself reduce the spectral radius of the
collision--streaming symbol, because streaming couples the moment
sectors; this is why the analysis of Section~7 is
carried out on the complete symbol. The instability concerns this
diagnostic variant only and is not claimed for regularised collisions in
general.

\subsection{V5a: refinement at fixed stiffness}
In V5a (Section~8.4), without Eq.~(32), \CoSR{}
gives $\gamma=47.6$ at $z=100$, close to $\Hz=50$.
With it, $\gamma=0.957$ at $N=32$ and
$0.989$ at $N=64$, and $p_{\rm rms}/U_0^2$ decreases from $0.0098$ to
$0.0026$; this refinement is performed at fixed $z$, not at fixed Darcy
and Reynolds numbers, and two of the four \CoSR{} runs at $N=64$ (none
of the comparator runs) met the formal convergence criterion within
$1.2\times10^5$ steps. At $z=300$, \expGuoPp{} did not reach the criterion
within $1.2\times10^5$ steps.

\subsection{V5b: lid-driven porous cavity}
\label{subsec:V5b}
% ---------------------------------------------------------------------

A square cavity filled with a homogeneous porous medium is driven by the
regularised lid $U_w(x)=16U_{\max}(x/L)^2(1-x/L)^2$, at $\nuB=0.1$,
$z=\nuB/(\mathrm{Da}\,N^2)$ and $N=32$, $64$, $128$. At $\mathrm{Re}=10$
and $\mathrm{Da}=10^{-2}$ and $10^{-4}$ ($z\le1$), the drag is at most
weakly stiff; note that at $\mathrm{Da}=10^{-4}$, $N=32$, the Brinkman
layer is already sub-grid ($\delta=0.32$ cell) although the drag is not
stiff, which illustrates the distinction of Section~2.1.
The three operators
give the same vortex position and the same stream function minimum and
kinetic energy to three digits, with mass drift below $10^{-15}$; the cost per
step of \CoSR{} is $1.4$ to $2.3$ times that of Guo's scheme in our
(unoptimised, vectorised Python) implementation. At $\mathrm{Da}=10^{-6}$ ($z\simeq98$ at $N=32$), the
lid layer is sub-grid ($\delta=0.03$ cell). At $\mathrm{Re}=10$ the
weakly compressible solutions of all operators are dominated by
lid-induced density variations; we therefore use $\mathrm{Re}=0.01$ and
compare the interior with an asymptotic Darcy reference: for
$\mathrm{Da}\to0$ the lid layer of thickness $\delta=\sqrt{\mathrm{Da}}\,L$
carries the flux $q(x)=U_w(x)\delta$ and feeds the potential interior
flow through $v(x,L)=q'(x)$, so that, in units of $L$ and $U_{\max}$,
$v=\sum_nc_n\cos(n\pi x)\sinh(n\pi y)/\sinh(n\pi)$ and
$u=-\sum_nc_n\sin(n\pi x)\cosh(n\pi y)/\sinh(n\pi)$ with
$c_n=2\int_0^1\delta\,U_w'(x)\cos(n\pi x)\,\dd x$. This is an asymptotic
reference for the interior, not an exact solution of the problem at
$\mathrm{Da}=10^{-6}$. At $N=32$ and $64$, the
interior circulation of all three operators is reversed with respect to
the Darcy reference, with relative $L^2$ errors of $6.1$ and $3.4$ for
Guo's scheme and \expGuoPp{}, and $8.6$ and $4.5$ for \CoSR{}. The error
decreases with $N$ for all operators and originates in the sub-grid
moving wall, discussed in Section~9; \CoSR{} does not
improve this case and is somewhat less accurate.

% ---------------------------------------------------------------------

\section{Moving-wall diagnostics}
\label{supp:moving_walls}
\paragraph{Sub-grid moving walls}
At a moving halfway bounce-back wall, the momentum injected on the
reflected links is fixed by the odd equilibrium of the operator. For a
wall velocity $U_w$, the transported link flux of the first layer and
the macroscopic flux reconstructed from the centred velocity differ by
$J_{\rm link}=J_{\rm macro}-\tfrac12\alpha_w\rho_0U_w$, where $\alpha_w$
is the odd ratio used in the wall correction. With $\alpha_w=\alpha$, as
in \CoSR{} v1.0, the stationary flux carried by a sub-grid moving layer
differs from that of Guo's scheme: the normalised layer flux
$q/(U_w\delta)$ is $-7.59$ for \CoSR{} against $-5.12$ for Guo's scheme
at $\delta=0.03$ cell, and the difference decreases as the resolution
improves ($-1.14$ against $-0.96$ at $\delta=0.13$ cell, where the layer
is still sub-grid). This explains the
larger interior error of the stiff cavity of V5b. In that test, however,
the dominant error is common to all operators: the interior circulation
is reversed with respect to the Darcy reference for Guo's scheme,
\expGuoPp{} and \CoSR{} alike, because none of them resolves the lid
layer. A wall correction with $\alpha_w=1/3$ brings the moving-layer
flux of \CoSR{} close to that of Guo's scheme ($-5.15$, $-2.48$ and
$-1.00$ at $\delta=0.03$, $0.06$ and $0.13$ cell). Since the moving-wall
correction vanishes for $U_w=0$, this variant leaves the fixed-wall
matching of Section~6 unchanged; it does not, however, make
the sub-grid moving layer exact, nor does it remove the reversal of the
interior circulation. It is reported as a diagnostic and a direction for
future work, not as part of v1.0. The Couette flow of V1b isolates the
mechanism: the three operators give the same macroscopic flux
($16\%$ and $5\%$ of the continuous flux at $z=30$ and $300$), but the
flux transported along the links, Eq.~\eqref{eq:link-flux}, is reversed
for all of them and is larger in magnitude for \CoSR{} by a factor that
tends to $3/2$, the ratio of the odd ratios $\alpha\to\tfrac12$ and
$\tfrac13$. Sub-grid moving walls
therefore remain a limitation of \CoSR{} and of the other schemes
considered. Local reflection rules are known to create spurious
Knudsen-type layers that modify the effective transport near
walls~\cite{GinzburgRouxSilva2015}, and higher-order local boundary
schemes have been formulated within TRT~\cite{SilvaGinzburg2020}; extending
such schemes to the coupled populations of \CoSR{}, with the moving-wall
correction treated consistently with Eq.~\eqref{eq:link-flux}, is the
natural route to remove this limitation.

\section{Computational cost by regime}
\label{supp:cost}
\paragraph{Cost}
\CoSR{} stores two D2Q9 populations, doubling the memory per node, and
its collision is $1.4$ to $2.3$ times more expensive per step than Guo's
scheme in our (unoptimised) implementation; optimised implementations
should reduce this factor, since the additional work is local and of
fixed size. The relevant measure is the cost to reach a given accuracy,
and it depends on what governs the computing time:
\begin{itemize}
\item stiff kinetic transients and force-driven starts (V1, V4): the
 flux is within $0.1\%$ after two or three steps, and kinetic noise is
 reduced by $10^6$ in four steps at $z=2000$, against hundreds to
 thousands of steps for the local operators; the gain is large;
\item an established pressure gradient (V2, P1): the exponential update
 removes the initial overshoot, a gain shared with \expGuoPp{};
\item physical pressure diffusion (V2, P2): \CoSR{} reproduces the
 transient faithfully but does not shorten it;
\item steady states limited by slowly decaying density modes, as in the
 stiff cavity of V5b: \CoSR{} needs about as many steps as Guo's scheme
 ($395\,600$ against $383\,400$ at $N=32$), so its total cost is about
 $1.6$ times larger;
\item weak stiffness: no spectral advantage, only the extra cost.
\end{itemize}
\CoSR{} is therefore not a general-purpose acceleration technique for
stationary porous-flow computations; accelerating the convergence to a
steady state is a different objective, addressed for porous media for
instance by preconditioned MRT models~\cite{MengWangYangGuo2018}. Its principal advantage is the
rapid removal of stiff kinetic transients while retaining the prescribed
stationary Darcy--Brinkman response. When the computing time is governed
by physical pressure diffusion or by slowly decaying density modes, the
additional cost per step may outweigh this advantage.

% =====================================================================
\section{Reference implementation and reproducibility}
\label{app:reproducibility}
% =====================================================================

The reference calculations use the scripts in the Zenodo deposit
described in the main text (Python~3 with NumPy, SciPy, SymPy and
mpmath). We also describe below how to extend the V1 check at $z=300$
to a fixed observation window. The deposit contains the folder
\texttt{codes/}, from which every script
is run (the scripts load one another by file name), its sub-folder
\texttt{codes/verifications/}, whose scripts are also run from
\texttt{codes/} (e.g.\ \texttt{python verifications/verif\_deficits\_paroi.py}).
The figure scripts are in the folder \texttt{figures/} of the deposit. Most scripts print their results on the standard output; a
few also write their result file directly. The deposited result files,
with the suffix \texttt{\_resultats.txt} (\texttt{\_table.txt} for the
figure scripts), contain the values quoted in the text, and the
\texttt{README.md} of the deposit gives the command that reproduces each
of them. The TikZ sources of Figures~2,
3 and~4 are also in \texttt{figures/}.

{\raggedright
\begin{itemize}
\item \texttt{cosr\_lbm.py}: moment basis~(4), parameters
 of Guo TRT, \expGuoPp{} and \CoSR{} v1.0, nonlinear collision
 Eqs.~(33)--(37), streaming and halfway
 bounce-back; \texttt{cosr\_controle\_lineaire.py} checks that the
 linearised collision equals the matrix $C$ of the spectral analyses
 (V0).
\item \texttt{test10\_raccordement\_semi\_infini.py}: semi-infinite
 deficits, matching system~(49) and continuation
 (Section~6).
\item \texttt{T16\_*}: 60-digit regularity checks of Appendix~C
 and the Chapman--Enskog checks of \AppRefLit{S2}.
\item \texttt{test1\_mrt\_compatibilite\_directionnelle\_2026-11-25.py}:
 Observation~\ref{obs:transverse}.
\item \texttt{T16b\_verification.py}: the identity behind Proposition~4.2 (symbolic),
 Lemma~5.1 and Observation~\ref{obs:nu-stat};
 \texttt{verif\_viscosite\_dynamique.py}:
 Proposition~\ref{prop:nu-dyn}.
\item \texttt{verifications/\allowbreak verif\_densite\_viscosite\_transverse*}: Eq.~(A3).
\item \texttt{verifications/\allowbreak verif\_nyquist\_symbolique*} and \texttt{verifications/\allowbreak verif\_spectre\_raide*}: Proposition~7.3,
 Lemma~7.4, Theorem~7.6,
 Proposition~7.7 and Proposition~7.11.
\item \texttt{verifications/\allowbreak verif\_deficits\_paroi*} and
 \texttt{verifications/\allowbreak verif\_fermeture\_limite.txt}: Lemma~6.2,
 Corollary~6.3, Eqs.~(51)--(53)
 and the limit matrices of Appendix~C;
 \texttt{verifications/\allowbreak verif\_deficit\_Silva2017.py}: symbolic
 derivation of the axial target from the channel solution
 of~\cite{SilvaTalonGinzburg2017} (Section~6.1).
\item \texttt{cosr\_V1\_canal.py}, \texttt{cosr\_V1b\_couette.py},
 \texttt{cosr\_V2\_pression.py}, \texttt{cosr\_V3a\_taylor\_green\_force.py},
 \texttt{cosr\_V4a\_riesz.py}, \texttt{cosr\_V4\_amortissement.py} (V4b),
 \texttt{cosr\_V5a\_*.py} and \texttt{cosr\_V5b\_*.py}:
 Section~8. \texttt{cosr\_V4a\_riesz.py} takes the
 selection criterion of Table~5 as argument
 (\texttt{A}, \texttt{B} or \texttt{C}; default \texttt{A}).
 \texttt{cosr\_V1c\_couette.py} (V1b--V1c), \texttt{cosr\_V4c\_filtrage\_fantome.py}
 (V4c) and \texttt{cosr\_V5a\_raffinement\_diffusif.py} (refinement
 under diffusive scaling, run once per operator:
 \texttt{python cosr\_V5a\_raffinement\_diffusif.py cosr 16 32 64 128}).
\item \texttt{verifications/\allowbreak verif\_flux\_liens.py}:
 Eq.~\eqref{eq:link-flux} with the first-step values of V1c.
\item \texttt{figures/fig\_minimax.py}, \texttt{figures/fig\_kinetic\_radius.py},
 \texttt{figures/fig\_v5a\_amplitude.py}, \texttt{figures/fig\_v5a\_refinement.py},
 \texttt{figures/fig\_parameters.py}, \texttt{figures/fig\_spectra.py},
 \texttt{figures/fig\_couette.py}, \texttt{figures/fig\_v4\_decay.py}:
 Figures~1, 5, 7,
 8, \ref{fig:parameters}, \ref{fig:spectra},
 \ref{fig:couette} and~6, with their tables (the
 figure scripts are run from \texttt{codes/}, where they import the
 reference implementation).
\end{itemize}
\par}

\paragraph{Additional fixed-window check for V1}
For the axial channel at $z=300$, $\nuB=0.1$ and $N=16$,
use the same initial state, constant force $g=10^{-6}$ and
halfway bounce-back as in V1. For \CoSR{} use the archived
$(\alpha,b)$ from the matching campaign. Run all three schemes
for $20\,000$ steps without early stopping. With
$J_{\rm ss}/g=0.053327056304$ from the independent linear stationary
calculation, set $e_n=|J^n/J_{\rm ss}-1|$. The first step after
the last $e_n>10^{-3}$ is 2 for \CoSR{}, 70 for \expGuoPp{} and
278 for Guo's TRT. The maximum $e_n$ from those steps through the
end of the run is $1.5525\times10^{-4}$, $9.8432\times10^{-4}$ and
$9.9062\times10^{-4}$, respectively. The continuum value for
channel width $N$ is
$J_{\rm B}/g=[N-2\delta\tanh(N/(2\delta))]/z$ with
$\delta=\sqrt{\nuB/z}$.

\paragraph{Stopping criteria}
Unless stated otherwise, a steady state is declared when the populations
change by less than $10^{-15}$ over 50 steps. In the original V1 protocol the runs stop when
$|J/J_{\rm ss}-1|<10^{-9}$ over 50 steps, with a cap of $2\times10^4$
steps; the reported $n_{\rm last}$ is the last step with
$|J^n/J_{\rm ss}-1|>10^{-3}$. In V2 the protocol P1 is capped at
$2\times10^4$ steps; the protocol P2 runs until the continuous reference
reaches $99.9\%$ of its steady value (times $1.5$), with a cap of
$4\times10^5$ steps. In V4a
the reported counts are the first steps at which the norm of the
perturbation falls below $10^{-3}$ or $10^{-6}$ times its initial value,
with a cap of $3000$ steps. In V1b the steady state is declared when
the velocity changes by less than $10^{-11}U_w$ over 100 steps (cap
$4\times10^5$ steps), and the V1c transient is recorded over
$\max\bigl(400,10/(z+\nuB\pi^2/H^2)\bigr)$ steps. In V5a the steady-state criterion above is
used with a cap of $1.2\times10^5$ steps ($4\times10^5$ for the
refinement under diffusive scaling). In V5b the interior velocity
is compared every 200 steps and the run stops when its largest change is
below $10^{-11}U_{\max}$ (cap $4\times10^5$ steps, $2\times10^6$ at
$\mathrm{Da}=10^{-6}$, Re $=10$), or below $10^{-10}U_{\max}$ for the
stiff cavity at Re $=0.01$ (cap $3\times10^6$ steps). Runs that do not
meet their criterion within the cap are marked in the text.

\bibliographystyle{apsrev4-2}
\bibliography{references}